\documentclass[11pt]{article}

\usepackage[linesnumbered,ruled,vlined]{algorithm2e}

\usepackage{graphicx}
\usepackage{fancyhdr}
\usepackage{blindtext}
\usepackage{amsthm}
\usepackage{amsmath}
\usepackage{amssymb}
\usepackage{thmtools}
\usepackage{anyfontsize}
\usepackage{xstring}
\usepackage{xargs}
\usepackage{makeidx}
\usepackage{cancel}
\usepackage{chngcntr}
\usepackage{caption}
\usepackage{subcaption}
\usepackage{float}
\usepackage{pgf,tikz,pgfplots}
\usepackage{latexsym}
\usepackage{verbatim}
\usepackage{bookmark}
\usepackage[toc]{appendix}
\usepackage[a4paper,left=2cm,right=2cm,top=3cm,bottom=2.4cm]{geometry}

\usepackage{listings}
\usepackage{hyperref}

\usepackage{cleveref}

\hypersetup{
	colorlinks=true,
	linkcolor=blue,
	filecolor=magenta,      
	urlcolor=cyan,
}

\usepackage{algorithmicx}
\usepackage{algpseudocode}
\usepackage[dvipsnames]{xcolor}

\usepackage{bidicontour}

\newtheorem{theorem}{Theorem}[section]
\RenewCommandCopy{\theHtheorem}{\thetheorem}
\newtheorem{lemma}[theorem]{Lemma}

\newtheorem{corollary}[theorem]{Corollary}

\newtheorem{definition}[theorem]{Definition}
\newtheorem{invariant}[theorem]{Invariant}
\newtheorem{remark}[theorem]{Remark}
\newtheorem{assumption}[theorem]{Assumption}
\newtheorem{observation}[theorem]{Observation}
\newtheorem{claim}[theorem]{Claim}
\crefname{observation}{observation}{observations}
\crefname{claim}{claim}{claims}

\hypersetup{ colorlinks, citecolor=blue}

\PassOptionsToPackage{unicode}{hyperref}

\usepackage{framed}
\usepackage[framemethod=tikz]{mdframed}
\usepackage{tikz-cd}

\newcommand{\calS}[0]{\mathcal{S}}

\newcommand{\calF}[0]{\mathcal{F}}
\newcommand{\calB}[0]{\mathcal{B}}

\newcommand{\calC}[0]{\mathcal{C}}

\newcommand{\frz}[0]{\text{Fr}}
\newcommand{\unfrz}[0]{\neg\text{Fr}}
\newcommand{\cov}[0]{\mathrm{cov}}
\newcommand{\OPT}[0]{\mathrm{OPT}}
\newcommand{\poly}[0]{\mathrm{poly}}
\newcommand{\pell}[0]{\wp\ell}
\newcommand{\act}[0]{\textsc{Act}}
\newcommand{\pas}[0]{\textsc{Pass}}
\newcommand{\DSG}[0]{\texttt{DS[Greedy]}^B}
\newcommand{\DSA}[0]{\texttt{DS[Alive]}^F}
\newcommand{\DSL}[0]{\texttt{DS[Level]}^F}
\newcommand{\DSF}[0]{\texttt{DS[Frozen]}^B}
\newcommand{\DSS}[0]{\texttt{DS[Set]}}

\newcommand{\ADV}[0]{\textsc{ADV}}
\newcommand{\Len}{\operatorname{Len}}
\newcommand{\switch}[0]{\textsc{Switch}}

\newcommand{\dirt}[0]{\text{drt}}
\newcommand{\clean}[0]{\text{cln}}

\newcommand{\supp}[0]{\textsc{Supp}}

\newcommand{\old}[0]{\text{old}}
\newcommand{\new}[0]{\text{new}}

\newcommand{\init}[0]{\text{init}}
\newcommand{\len}[0]{\Len}

\newcommand{\alive}[0]{\textsc{Alive}}
\newcommand{\dead}[0]{\textsc{Dead}}

\newcommand{\uni}[0]{\text{uni}}

\newcommand{\cS}{{\cal S}}

\newcounter{mynote}[section]

\newcommand{\eps}{\varepsilon}

\newcommand{\cost}{{\textsf{cost}}}

\newcommand{\polylog}{\operatorname{polylog}}
\renewcommand{\emptyset}{\varnothing}

\newcommand{\calH}{{\mathcal H}}

\newcommand{\cT}{{\mathcal{T}}}

\newcommand{\junk}[1]{}
\newcommand{\eat}[1]{}

\newif\ifhideproofs

\ifhideproofs
\usepackage{environ}
\NewEnviron{hide}{}

\fi

\title{Fully Dynamic Weighted Set Cover: \\
Worst-Case Recourse and Update Time}

\author{Sayan Bhattacharya\thanks{University of Warwick, UK. \texttt{jucse.sayan@gmail.com}. Funded by the European Union (ERC grant, DYNALP, 101170133). Views and opinions expressed are however those of the author(s) only and do not necessarily reflect those of the European Union or the European Research Council Executive Agency. Neither the European Union nor the granting authority can be held responsible for them. } \and Ruoxu Cen\thanks{Max Planck Institute for Informatics, Germany. \texttt{ruoxucen@mpi-inf.mpg.de}.} \and Ermiya Farokhnejad\thanks{University of Warwick, UK. \texttt{ermiya.farokhnejad@warwick.ac.uk}. Supported by a Google PhD Fellowship.} \and Debmalya Panigrahi\thanks{Duke University, USA. \texttt{debmalya@cs.duke.edu}. Supported in part by NSF grant CCF-329230.}}
\date{}

\begin{document}

\maketitle

\begin{abstract}
We present the first dynamic algorithm for {\em weighted} set cover with non-trivial worst-case recourse. Our algorithm maintains an $O(\log n)$-approximate solution while incurring $O(\log^2 n)$ worst-case recourse and $O(f\polylog (fn))$ worst-case update time, where $f$ denotes the maximum frequency of any element. Recently, Bhattacharya, Cen, and Panigrahi (STOC 2026) and independently, Solomon and Uzrad (ICALP 2026) gave the first (polynomial-time) algorithms to obtain non-trivial worst-case recourse for {\em unweighted} set cover. However, their algorithms incur polynomial recourse when applied to the weighted setting. In contrast, our algorithm is based on a new framework for coordinating multiple hierarchical background computations, overcoming the main obstacle that prevents previous approaches from handling arbitrary set weights.
\end{abstract}

\pagenumbering{gobble}

\clearpage

\tableofcontents
\addtocontents{toc}{\protect\setcounter{tocdepth}{2}}

\clearpage

\pagenumbering{arabic}

\part{Extended Abstract}

\section{Introduction}

The {\em weighted set cover} problem is one of the cornerstones of approximation
algorithms and combinatorial optimization.
The input consists of a universe $U$ of $n$ elements and a collection
$\mathcal S\subseteq 2^U$ of $m$ sets, where every set
$S\in\mathcal S$ has a positive cost $c(S)$.\footnote{We assume 
throughout that the ratio $C$ of maximum to minimum set costs is bounded by $\poly(n)$. In general, our recourse and update time bounds depend on $\polylog C$, while our approximation factor bound does not depend on $C$.}
The objective is to compute a minimum-cost collection of sets whose union covers
all the elements.
This problem has been studied for more than fifty years, admits a classical
$O(\log n)$-approximation via the greedy algorithm, and has had a major influence across many subfields of algorithm design.

We study weighted set cover in the {\em fully dynamic} setting, where elements
are inserted into and deleted from the universe over time.
After every update, the algorithm must maintain an approximately minimum-cost
set cover of the current instance. The quality of a dynamic set cover algorithm is determined by its
\begin{itemize}
    \item[-] {\em approximation ratio}, measuring the quality of the maintained solution,
    \item[-] {\em recourse}, measuring the number of sets inserted into or removed from the maintained solution after each update; and
    \item[-] {\em update time}, measuring the time needed to process this update.
\end{itemize}
Dynamic set cover has been one of the central problems in dynamic algorithms,
with an extensive line of work spanning more than a decade
\cite{BhattacharyaHI15,BhattacharyaCH17,GuptaKKP17,
BhattacharyaHN19,AbboudAGPS19,AssadiS21,
BhattacharyaHNW21,SolomonU23,SolomonUZ24,BukovSZ25}.
This body of work has culminated in deterministic algorithms with
poly-logarithmic worst-case update time while matching the approximation
guarantees of the best static algorithms.

In striking contrast, progress on worst-case recourse has been far more limited.
Indeed, until very recently, \emph{every} dynamic set cover algorithm with
efficient update time could incur $\Omega(m)$ worst-case recourse, replacing
essentially the entire maintained solution after a single update.
Recently, two independent and concurrent works showed that this barrier can be overcome in the
{\em unweighted} setting, i.e., where every set has unit cost~\cite{BhattacharyaCP26,SolomonU25}. The main contribution of \cite{SolomonU25} is a novel reduction that converts a fully-dynamic $\alpha$-approximation set cover algorithm with $O(T)$ (amortized or worst-case) update time and arbitrary recourse into an $O(\alpha)$-approximation algorithm with $O(\alpha C)$ worst-case recourse and $O(T +\alpha C)$ (amortized or worst-case) update time. Here, $C$ is the ratio of maximum to minimum set costs. Leveraging previously known $O(\log n)$-approximation fully-dynamic set cover algorithms, this yields an $O(\log n)$-approximation algorithm with $O(\log n)$ worst-case recourse for the unweighted problem. However, for weighted set cover, the bounds on recourse and update time become linear in the ratio of maximum to minimum cost. The unweighted result was also obtained independently by \cite{BhattacharyaCP26} using a different algorithm, but their analysis is also restricted to the unweighted setting of the problem.

As a consequence, obtaining {\em any non-trivial worst-case recourse} bound, irrespective of the update time, has remained open for weighted set cover.
In this paper, we resolve this problem.

\subsection{Our Result}

\begin{restatable}{theorem}{MainTheorem}\label{thm:main}
There is a deterministic fully-dynamic algorithm for weighted set cover that
maintains an $O(\log n)$-approximate solution while incurring
$O(\log^2 n)$ worst-case recourse and $O(f \polylog (fn))$ worst-case update time, where $f$ is the maximum frequency of any element.
\end{restatable}

\subsection{Our Techniques}
To highlight the new ideas in our algorithm, we begin by revisiting the recent worst-case recourse algorithm for unweighted set cover due to \cite{SolomonU25}.\footnote{The algorithm of \cite{BhattacharyaCP26} is conceptually similar but technically more involved, so we use the framework of \cite{SolomonU25} for this discussion.}

For simplicity, suppose that the optimum value of the dynamic instance remains fixed at $\lambda$. Time is partitioned into intervals of length $\delta=\eps\lambda$, where $\eps>0$ is a sufficiently small constant. The algorithm maintains two types of solutions: a \emph{background} solution and a \emph{foreground} solution.
The background process repeatedly computes an $O(\log n)$-approximate solution using an offline algorithm.\footnote{The actual algorithm in \cite{SolomonU25} uses a dynamic algorithm in the background in order to obtain worst-case update time as well. Since we are only interested in worst-case recourse here, an offline algorithm suffices for the discussion.} Let $\cS(t)$ denote the solution completed at the end of the interval ending at time $t$. The foreground solution at the beginning of an interval $[t,t+\delta]$ consists of the two most recently completed background solutions, $\cS(t-\delta)$ and $\cS(t-2\delta)$, together with temporary solutions $\cT(t-\delta)$ and $\cT(t)$ that explicitly cover elements inserted during the previous two intervals using one dedicated set per element.

During the interval $[t,t+\delta]$, the algorithm gradually removes $\cS(t-2\delta)$ and $\cT(t-\delta)$ while simultaneously introducing $\cS(t)$ and $\cT(t+\delta)$. Since each background solution contains at most $O(\lambda\log n)$ sets and each temporary solution contains only $\delta=\eps\lambda$ sets, these changes can be spread evenly across the interval, yielding $O(\log n/\eps)$ worst-case recourse per update. Furthermore, each background solution was computed only $O(\delta)$ updates ago, so its approximation guarantee deteriorates by at most $O(\eps\lambda)$, while the temporary solutions ensure that every newly inserted element remains covered. Consequently, the foreground solution remains an $O(\log n)$ approximation throughout the execution. (The assumption that the optimum remains fixed can be removed by adapting the interval length to the current optimum.)

The above framework relies crucially on the fact that the number of sets in an $O(\log n)$-approximate solution is itself $O(\lambda\log n)$, since every selected set has unit weight. This property fails completely in the weighted setting. A solution of weight $O(\lambda\log n)$ may consist of arbitrarily many inexpensive sets, so the time required to swap the solution into the foreground is no longer controlled by its approximation guarantee. In particular, after only $\eps|\cS|$ element deletions, an adversary can already render the solution far from optimal, even though the algorithm has not yet finished introducing it.

This obstacle becomes particularly transparent from the primal-dual viewpoint. The background solution is constructed from a dual solution in which elements lie in geometrically separated \emph{levels} according to their dual values. During the swap-in process, an adversary can repeatedly delete elements from the lowest levels, where the dual values are largest, thereby creating a large primal-dual gap while leaving the higher levels essentially unchanged. Waiting until the current background solution is completely swapped in is therefore no longer an option: as soon as enough low-level elements disappear, the algorithm must immediately start recomputing a solution for those levels.

This observation leads to the main conceptual departure of our algorithm. Instead of maintaining a single background computation, we maintain multiple concurrent background computations, which we call \emph{threads}. Each thread is responsible for a suffix of the dual levels. Since several threads may be active simultaneously, care must be taken to prevent them from constructing overlapping solutions. We resolve this by allowing only the lowest-level active thread to swap its solution into the foreground; all higher-level threads remain suspended until every lower-level thread has finished. Moreover, once an element has been covered by a higher-level thread, it becomes invisible to all lower-level threads, thereby ensuring that the solutions computed by these threads do not overlap in a manner that affects the overall approximation bound.

The heart of the analysis is proving that suspended threads do not remain idle for too long; this property essentially follows from the insight that any given element can trigger the execution of at most $\tilde{O}(1)$ threads throughout the duration of the algorithm.\footnote{For the purpose of this statement, we assume that the same element can never get inserted twice during the sequence of updates. This is w.l.o.g.~since we can always create a new copy of the element before re-inserting it.}
The remaining challenge is to develop the machinery needed to synchronize the foreground solution with this hierarchy of background threads while ensuring that every thread remains fresh enough to preserve an overall $O(\log n)$ approximation at every update.

\subsection{Related Work}

Prior work on dynamic set cover can be broadly divided into the {\em low-frequency} and {\em high-frequency} regimes. In the former, the approximation ratio depends polynomially on the maximum element frequency $f$, whereas in the latter it is $O(\log n)$. Our result (\Cref{thm:main}) falls into the latter category. In the interest of space, we focus on prior work in the high-frequency regime below. We note, however, that prior to our work, no non-trivial worst-case recourse guarantee was known for dynamic algorithms for weighted set cover in either regime.

The high-frequency regime was first studied by \cite{GuptaKKP17}, who gave a deterministic $O(\log n)$-approximation algorithm with $O(1)$ amortized recourse and $O(f\log n)$ amortized update time. They also presented a dynamic algorithm for the unweighted problem with an $O(\log n)$ approximation ratio and $O(1)$ worst-case recourse, albeit with exponential update time. The approximation factor was improved to $(1+\eps)\ln n$ with $O(1/\eps^4)$ amortized recourse and $O(f\log n/\eps^5)$ amortized update time by \cite{SolomonU23}. More recently, \cite{SolomonUZ24} obtained the first dynamic set cover algorithm with $O(f \log n/\eps^2)$ worst-case update time while maintaining a $(1+\eps)\ln n$ approximation and $O(\log n/\eps^2)$ amortized recourse. However, all these algorithms incur $\Omega(m)$ worst-case recourse, which means that they might replace the entire solution in a single step.

For the unweighted problem, \cite{BhattacharyaCP26} and \cite{SolomonU25} concurrently and independently obtained the first polynomial-time algorithms with non-trivial worst-case recourse. Their algorithms maintain an $O(\log n)$ approximation while achieving $O(\log n)$ worst-case recourse and $O(f \log n)$ worst-case update time. However, both approaches are inherently tailored to the unweighted setting: when extended to weighted set cover, their worst-case recourse grows polynomially with the ratio between the largest and smallest set weights. In contrast, as stated in \Cref{thm:main}, our algorithm achieves $O(\polylog n)$ worst-case recourse for {\bf weighted} set cover while simultaneously maintaining an $O(\log n)$ approximation and $O(f\polylog n)$ worst-case update time.

\section{Preliminaries}\label{ex-ab:sec:preliminaries}

\textbf{Weighted Set Cover.}
In the weighted set-cover problem, we have a universe $U$ of elements and a collection $\calS \subseteq 2^U$ of sets, where each set $s \in \calS$ has a cost $c_s > 0$.
Each element in $U$ has a label \textbf{alive} or \textbf{dead}, which partitions $U$ into the set $\alive$ of alive and the set $\dead$ of dead elements.
The goal is to find a collection $\calC \subseteq \calS$ minimizing the cost function $\cost(\calC) := \sum_{s \in \calC} c_s$, that covers all the alive elements of $U$, i.e., $\bigcup_{s \in \calC} \, s \supseteq \alive$.
We denote the cost of such an optimal solution by $\OPT(\alive)$. In the dynamic setting, the sets $\alive$ and $\dead$ will change over time, as described in \Cref{sec:dynamic}.

\medskip
\noindent
\textbf{Parameters.}
Throughout this extended abstract, we use the following parameters: $n$ is the number of elements in $U$, $C$ is an integer bounded by $\poly(n)$ such that the cost of each set $s \in \calS$ lies in $[1/C, 1]$.
$f$ is the maximum frequency of any element, i.e., $f := \max_{e \in U} |\{s \in \calS \mid e \in s\}|$.
$0 < \varepsilon < 1/10$ is a sufficiently small constant, $L := 1 + \lceil \log_{1+\varepsilon}(C n) \rceil$ is an upper bound on the ``levels'' (defined later).
We use the $\tilde{O}$ notation to hide polylogarithmic factors in $nf$.

\subsection{Hierarchical Solution}

We now define the most critical object of the paper, called a \textbf{hierarchical solution}.
Each hierarchical solution $\calH$ consists of a collection of objects satisfying some specific properties, as described below.

There is a set $U_\calH \subseteq U$ called the \textbf{support} of $\calH$ that can intersect both alive and dead elements.
There is a \textbf{level} for each $e \in U_\calH$ denoted by $\ell_\calH(e)$ that is either defined as an integer in $[0, L]$ or is $\ell_\calH(e) = \bot$.
There is a collection $\calC_\calH \subseteq \calS$ called the \textbf{solution set} of $\calH$.
Each $s \in \calC_\calH$ has an associated set $\cov_\calH(s) \subseteq s \cap U_\calH$ called the \textbf{coverage} of $s$ in $\calH$.
The coverages of sets in $\calH$ must be mutually disjoint.
The union of coverages of sets does not necessarily cover all the elements in the support $U_\calH$.
We define the \textbf{level} of a set $s \in \calC_\calH$ in $\calH$ as $\ell_\calH(s) := \lfloor \log_{1+\varepsilon} (|\cov_\calH(s)|/c_s) \rfloor$.

Elements of the support $U_\calH$ whose levels are defined as an integer in $[0, L]$ are called the \textbf{frozen} elements of $\calH$, denoted by $\frz_\calH := \{e \in U_\calH \mid \ell_\calH(e) \neq \bot \}$.
The set of \textbf{unfrozen} elements of $\calH$ is then defined as $\unfrz_\calH := U_\calH - \frz_\calH$. 
So, the support $U_\calH$ is always partitioned into frozen and unfrozen elements.
We have the guarantee that $\ell_\calH(e) = \ell_\calH(s)$ for any $s \in \calC_\calH$ and any $e \in \frz_\calH \cap \cov_\calH(s)$.
Moreover, the coverages $\cov_\calH(s)$ of sets $s \in \calC_\calH$ are mutually disjoint.

Given a hierarchical solution $\calH$, we define $\alive_\calH = U_\calH \cap \alive$ as well as $\dead_\calH = U_\calH \cap \dead$.
Moreover, for each $k \in [0, L]$, we define $U_\calH(\leq\! k) := \{e \in U_\calH \mid \ell_\calH(e) \leq k\}$, $\alive_\calH(\leq\! k) := U_\calH(\leq\! k) \cap \alive_\calH$, and $\dead_\calH(\leq \! k) := U_\calH(\leq \!k) \cap \dead(\calH)$.

We now define two important notions on a hierarchical solution.

\begin{definition}[Stability]
    We refer to a hierarchical solution $\calH$ as {\bf $\varepsilon$-stable} w.r.t.~a level $k \in [0, L]$, if $|\alive_\calH(\leq \!k) \cap s| < (1+\varepsilon)^{k+1} \cdot c_s$ holds for every set $s \in \calS$.
    If $\calH$ is $\varepsilon$-stable w.r.t.~all levels $k \in [0, L]$, then we refer to $\calH$ as $\varepsilon$-stable.
\end{definition}

\begin{definition}[Tidiness]
    We refer to a hierarchical solution $\calH$ as {\bf $\delta$-tidy} (for some $\delta > 0$) w.r.t.~a level $k \in [0, L]$, if $|\dead_\calH(\leq \! k)| \leq \delta \cdot |\alive_\calH(\leq \! k)|$.
    If $\calH$ is $\delta$-tidy w.r.t.~all levels $k \in [0, L]$, then we refer to $\calH$ as $\delta$-tidy.
    If $\calH$ is not $\delta$-tidy (w.r.t.~level $k$), then we say that it is {\bf $\delta$-dirty} (w.r.t.~level $k$).
\end{definition}

We now illustrate how we use a hierarchical solution.

\begin{definition}\label{ex-ab:inv:level}
    We call a hierarchical solution $\calH$ \textbf{$\varepsilon$-reliable} if: (I) is $\varepsilon$-stable, (II) is $O(\varepsilon)$-tidy, and (III) $\bigcup_{s \in \calC_\calH} \cov_\calH(s) \subseteq \frz_\calH$.
\end{definition}

\begin{lemma}\label{ex-ab:lem:inv->approx}
    Any $\varepsilon$-reliable hierarchical solution $\calH$ for constant $\eps>0$ satisfies $\cost(\calC_\calH) \leq O(\log n)\cdot  \OPT(\alive_\calH)$.
\end{lemma}

The proof of this lemma follows from a relatively simple primal-dual analysis.
We omit the proof here and just note that it follows from the more general version (see \Cref{lem:inv->approx} in \Cref{part:full}).

\subsection{The Dynamic Setting}
\label{sec:dynamic}

In the fully dynamic weighted set-cover problem, we start from an initial $U[0] \subseteq U$.
An adversary repeatedly inserts an element $e \in U - U[i]$ into $U[i]$ or deletes an element $e \in U[i]$ from $U[i]$ (called an adversarial update) to give the next set $U[i+1]$.
For each $i \geq 0$, the set of alive elements $\alive[i]$ after the $i^\text{th}$ adversarial update is precisely defined as the current elements $U[i]$ (as described in the first paragraph of \Cref{ex-ab:sec:preliminaries}, $U$ is always partitioned into alive and dead elements).
The set of dead elements $\dead[i]$ is defined as $U - U[i]$.
The algorithm should maintain a solution $S[i] \subseteq \calS$ that covers all the alive elements, i.e., $U[i]$.
The approximation ratio of the algorithm is defined by $\max\{\cost(S[i])/\OPT[i]\}$ over all updates $i \geq 0$, where $\cost(S[i]) = \sum_{s \in S[i]} c_s$ is the cost of the output of the algorithm after the $i^\text{th}$ update, and $\OPT[i]$ is the cost of the minimum set-cover on $U[i]$.
We refer to the time interval between any two adversarial updates as an \textbf{update-step}.
The recourse of the algorithm at the $i^\text{th}$ update-step is defined by $|S[i-1] \oplus S[i]| = |S[i-1] \setminus S[i]| + |S[i] \setminus S[i-1]|$.
The update time of the algorithm at the $i^\text{th}$ update-step is the running time that the algorithm spends to compute its new solution $S[i]$ after the $i^\text{th}$ adversarial update.

\subsection{Showcase: Our Algorithm in the Decremental Setting}

In this extended abstract, we describe  and analyze our algorithm in a \textbf{decremental} setting, where the updates consists only of element-deletions.
Moreover, to showcase the key ideas and for ease of exposition, we only focus on explaining how to achieve an {\em amortized} update time of $\Tilde{O}(f)$ and a {\em worst-case} recourse of $O(\log^2 n)$, under a simplifying assumption 
 (see \Cref{assump:cov=frozen}).
In summary, our main goal in this extended abstract is to give an overview of the proof of the following theorem.

\begin{theorem}\label{thm:main-simple}
    There is a deterministic algorithm for  decremental weighted set-cover that maintains an $O(\log n)$-approximate solution with  $O(\log^2 n)$ worst-case recourse and $\tilde{O}(f)$ amortized update time.
\end{theorem}

The remainder of the extended abstract is organized as follows. In \Cref{sec:algo}, we describe our decremental algorithm (under \Cref{assump:cov=frozen}). In \Cref{sec:analysis}, we show how to derive \Cref{thm:main-simple} (under \Cref{assump:cov=frozen}). Finally, in \Cref{sec:towards-full}, we summarize how to get rid of  \Cref{assump:cov=frozen}, and describe the additional ideas needed to achieve our fully dynamic algorithm with worst-case guarantees.
The reader can find a comprehensive proof of our main result (see \Cref{thm:main}) in \Cref{part:full}.

\section{Description of Our (Decremental) Algorithm}
\label{sec:algo}

Our algorithm maintains a collection of hierarchical solutions.
This includes a hierarchical solution called the \textbf{foreground} solution denoted by $\calF$.
Moreover, for each index $k \in [0, L]$, we might have one hierarchical solution called the $k$-\textbf{background} solution denoted by $\calB_k$.
As a result, at any update-step, we have a collection $\{\calF, \calB_{k_1}, \calB_{k_2}, \ldots, \calB_{k_r}\}$ of hierarchical solutions for some $r \geq 0$ and $L \geq k_1 > k_2 > \cdots > k_r \geq 0$ ($r$ might be equal to zero, meaning that there is no background solution).
The {\bf output of the algorithm} is $\calC_\calF \cup (\bigcup_{i=1}^r \calC_{\calB_i})$ at each update-step.

Later in the analysis, we show how to combine all the $k$-background solutions in order to construct a single hierarchical solution $\calB$ called the {\bf extended background solution} (see \Cref{sec:ext-back}) such that $\calC_\calB = \bigcup_{i=1}^r \calC_{\calB_i}$.
We will ensure that both $\calF$ and $\calB$ are $\varepsilon$-reliable hierarchical solutions (see \Cref{ex-ab:inv:level}) at all update-steps, so that $\cost(\calC_\calF) + \cost(\calC_\calB)$ (i.e., the cost of the output of our algorithm) is bounded by $O(\log n) \cdot \OPT(\alive)$ (according to \Cref{ex-ab:lem:inv->approx}) at each update-step.

\medskip
\noindent
\textbf{Threads.}
Every $k$-background solution is associated with a \textbf{thread} $T_k$.
The goal of the thread $T_k$ is to complete the solution $\calB_k$ into a $\varepsilon$-reliable solution covering the entire support $U_{\calB_k}$.
More precisely, $T_k$ updates $\calB_k$ until all elements in the support $U_{\calB_k}$ become covered (as well as frozen).
The thread $T_k$ maintains the hierarchical solution $\calB_k$ in its memory together with an integer $g_k$ called the \textbf{greedy pointer} that helps updating $\calB_k$.
If $e \in \frz_{\calB_k}$, we say that $e$ is frozen by the thread $T_k$.

We refer to the set of existing threads $T_{k_1}, \ldots, T_{k_r}$ as the \textbf{thread pool}.
Each of these threads is called a \textbf{running} thread.
$T_{k_1}$ is called the \textbf{active} thread and the other running threads are called \textbf{suspended}.
We say that a thread $T_k$ is in its \textbf{tail} if $|\unfrz_{\calB_k}| \leq 10/\varepsilon$.
For each fixed index $k \in [0, L]$, when the algorithm activates a thread $T_k$ it becomes part of the thread pool until it is terminated and removed from the thread pool.
The algorithm can activate $T_k$ again in the future.
We refer to each procedure of $T_k$ from activation to termination as \textbf{a run of} $T_k$.
So, the algorithm can have multiple runs of $T_k$.
Given a running thread $T_k$ at any specific point in time, we use the phrase {\bf upper-level thread} to refer to running threads $T_i$ for $i > k$.
Similarly, the phrase {\bf lower-level threads} (w.r.t.~a running thread $T_k$) refers to all the currently running threads $T_i$ with $i < k$.

\medskip
\noindent
\textbf{Time-Units vs.~Update-Steps.}
We initialize a counter $\Gamma = 0$ at the beginning of the algorithm before any adversarial update.
This counter keeps increasing over time.
During each update-step (the time interval between two adversarial deletions), the value of $\Gamma$ might increase multiple times.
For $t\geq 0$, we use the phrase {\bf time-unit} $t$ to refer to the time interval during which $\Gamma = t$.
\textit{For the rest of this extended abstract, we use the \textbf{superscript} $t$ to denote the status of an object at the end of time-unit $t$.}

\medskip
Our algorithm ensures  the following key invariant.

\begin{invariant}\label{inv:start}
    Consider the thread pool $T_{k_1}, T_{k_2}, \ldots, T_{k_r}$ maintained by the algorithm at the end of a time-unit $t \geq 0$.
    We have the following. 
\begin{enumerate}
    \item The coverages $\cov_{\calB_k}(s)$ of sets $s \in \calC_{\calB_k}$ along $k$-background solutions for $k \in \{k_1, k_2, \ldots, k_r\}$ are mutually disjoint.
    Hence, the sets $\frz_{\calB_k}$ are also mutually disjoint for $k \in \{k_1, k_2, \ldots, k_r\}$.

    \item Any alive element belongs to the frozen set of at least one hierarchical solution.
    This concludes that $\calC_\calF \cup \calC_{\calB_{k_1}} \cup \cdots \cup \calC_{\calB_{k_r}}$ is a feasible set-cover for the set of alive elements.

    \item For each $k \in \{k_1, k_2, \ldots, k_r\}$, the unfrozen set $\unfrz_{\calB_k}$ of the $k$-background solution satisfies $\unfrz_{\calB_k} \subseteq \alive_\calF(\leq \! k)$.
    Moreover, these sets are nested, i.e., $\unfrz_{\calB_{k_r}} \subseteq \cdots \subseteq \unfrz_{\calB_{k_1}}$.
\end{enumerate}
Moreover, if the end of time-unit $t$ is also the end of an update-step, then we have that $|\unfrz_{\calB_{k_i}}| > 10/\varepsilon$ for all running threads $T_{k_i}$ (for $i \in [1, r]$).
\end{invariant}
This invariant shows how different objects maintained by our algorithm are related to each other.
It is straightforward from the description of the algorithm described in the next section that this invariant hold.

\subsection{Handling an Update}\label{sec:desc-alg}

In this section, we explain how our algorithm handles an adversarial deletion.
Specifically, after any given adversarial deletion, we implement the following three steps.

\medskip
\noindent
\textbf{Step 1.} We first call the subroutine described in \Cref{sec:adv-delete}, which updates the foreground solution and the running threads.

\medskip
\noindent
\textbf{Step 2.} We initialize a {\bf budget} $\sigma \gets \sigma_\init := 100L^2/\varepsilon$, and repeat the following steps until the budget is exhausted, i.e., until we have $\sigma = 0$.
\begin{enumerate}
    \item[I.] We activate necessary threads according to the subroutine described in \Cref{sec:activate-recursive}.
    
    \item[II.] If the thread pool is empty, we terminate the procedure and go to the next adversarial update.
    Otherwise, there is a unique active thread $T_{k}$.
        We execute one step of the procedure of $T_k$ as described in \Cref{sec:thread-rebuild}.
        Then we check if $\unfrz_{\calB_{k}} = \emptyset$ holds after that, and in that case, we terminate $T_{k}$ as described in \Cref{sec:terminate}.
        Then, we increase the counter $\Gamma$ by one and decreases the budget $\sigma$ by one.
\end{enumerate}
\textbf{Step 3.} When the budges is exhausted, i.e. $\sigma = 0$, we perform the following last operations that terminates the remaining threads in their tails.
As long as the current active thread $T_k$ is in its tail, i.e., $|\unfrz_{\calB_k}|\leq 10/\varepsilon$, we perform one step of $T_k$ as described in \Cref{sec:thread-rebuild} (which brings it to termination), terminate $T_k$ as described in \Cref{sec:terminate}, and increase the counter $\Gamma$ by one.

\medskip
\noindent
\textbf{Number of Time-Units Per Update-Step.}
According to the initial value of the budget $\sigma_\init := 100L^2/\varepsilon$, we conclude that if the thread pool remains non-empty throughout an update-step, then this update-step is divided into at least $ \sigma_\init$ and at most $\sigma_\init + (L+1)$ time-units.
The additive term $L+1$ is the maximum number of potential threads in their tails that are terminated in Step 3.

\subsubsection{Handling Adversarial Deletions}\label{sec:adv-delete}

Suppose that the adversary deletes the element $e$. The following is the subroutine for handling this adversarial deletion, i.e., for Step 1 of the algorithm described in \Cref{sec:desc-alg}.

\medskip
\noindent
\textbf{Updating Foreground.}
We update the foreground solution by simply moving $e$ from $\alive_\calF$ to $\dead_\calF$.
Moreover, we check whether there is a unique set $s \in \calC_\calF$ satisfying $\cov_\calF(s) \ni e$ (recall the definition of a hierarchical solution) such that all elements of $\cov_\calF(s)$ are either dead or are frozen by background, i.e., $\cov_\calF(s) \subseteq \dead \cup (\bigcup_{k} \frz_{\calB_k})$.
If such $s$ exists, we remove it from $\calC_\calF$.

\medskip
\noindent
\textbf{Updating Background.}
Either $e$ is not covered by any of the running threads, or there is a unique set $s \in \calC_{\calB_k}$ in a unique running thread $T_{k}$ satisfying $\cov_{\calB_k}(s) \ni e$ (see \Cref{inv:start}).

We then do the following: 1) we simply remove $e$ from the support $U_{\calB_i}$ of all running threads $T_i$ except for $T_{k}$, and 2) we update $T_{k}$ by freezing $e$, i.e., we move $e$ from $\unfrz_{\calB_k}$ to $\frz_{\calB_k}$ and assign $\ell_{\calB_k}(e) \gets \ell_{\calB_k}(s)$.
If $e$ was already frozen, this step does nothing.

We also check if all the elements of $\cov_{\calB_k}(s)$ are dead, and in that case, we remove $s$ from $\calC_{\calB_k}$.

\subsubsection{Activating New Threads}\label{sec:activate-recursive}

We now describe the subroutine for activating necessary threads.
We proceed with the following loop.

\noindent
{\bf Do}:
\begin{enumerate}
    \item 
Assume $T_j$ is the current active thread.
If $T_j$ is in its tail, we do not activate any lower-level thread below $T_j$.
Otherwise (if $|\unfrz_{\calB_j}| > 10/\varepsilon$), we find the largest integer $k^\star \in [0, j-1]$ such that the foreground solution is $\varepsilon$-dirty w.r.t.~level $k^\star$, i.e., $|\dead_\calF(\leq \! k^\star)| > \varepsilon \cdot |\alive_\calF(\leq \! k^\star)|$.
If $k^\star$ exists, we activate $T_{k^\star}$ by adding it to the thread pool and suspend $T_j$.
While activating $T_{k^\star}$, the hierarchical solution $\calB_{k^\star}$ is initialized as follows.
$U_{\calB_{k^\star}} \gets \alive_\calF(\leq \! {k^\star}) \cap \unfrz_{\calB_j}$, $\calC_{\calB_k} = \emptyset$, and $\ell_{\calB_{k^\star}}(e) = \bot$ for all elements $e \in U_{\calB_{k^\star}}$.
The greedy pointer is initialized as $g_k \gets \min\{k+1, g_j\}$.

\item
If the thread pool is empty, we define $j := L+1$, $\unfrz_{\calB_j} := U$, $g_j = L+1$, and repeat the same procedure described in item 1 above.
Note that there is no solution $\calB_{L+1}$ or thread $T_{L+1}$, and these definitions are only for consistency in notation.
So the condition that $T_{L+1}$ is in its tail does not apply, and we directly start by searching for the desired index $k^\star$.
\end{enumerate}
\textbf{While} (a new thread is activated in the loop)

\medskip
We repeat this while loop until no more threads are activated.
Hence, this subroutine can activate multiple threads after each other.
A thread $T_k$ that has just become activated might get suspended immediately because another lower-level thread $T_{k'}$ becomes activated for some $k' < k$.

\begin{assumption}\label{assump:cov=frozen}[Simplifying Assumption]
    Throughout the extended abstract, we assume that when a thread $T_k$ is activated, there is no element $e$ such that $e$ is covered by some thread $T_j$ with $j > k$ and is unfrozen by $T_j$.
\end{assumption}

Without this assumption, additional technical details are needed in both the description and the analysis of the algorithm.
In summary, just after activating the thread $T_k$, it first performs some preprocessing, in the sense that it scans through all the unfrozen but covered elements by upper-level threads and takes care of them.
We refer the reader to \Cref{part:full} of the paper to see a comprehensive algorithm and analysis without any assumptions.

\subsubsection{Procedure of a Thread}\label{sec:thread-rebuild}

The thread $T_k$ runs a procedure referred to as \textbf{catch-up greedy}, which works  in {\bf rounds}, as follows.
\begin{enumerate}
\item[] 
At each round, we choose a greedy set $s^\star \in \calS$ maximizing $|s^\star \cap \unfrz_{\calB_k}| / c_{s^\star}$, add $s^\star$ into $\calC_{\calB_k}$, assign $\cov_{\calB_k}(s^\star) \gets s^\star \cap \unfrz_{\calB_k}$, and let $g_k \gets \lfloor \log_{1+\varepsilon}(|\cov_{\calB_k}(s^\star)|/c_{s^\star})\rfloor$ and $\ell_{\calB_k}(s^\star) \gets g_k$.
Next, we continue by \textbf{freezing} elements by $T_k$ described below.
\end{enumerate}
When the entire $\cov_{\calB_k}(s^\star)$ becomes frozen, we continue by choosing the next greedy set, i.e., go to the next round of the catch-up greedy.
Each round can spread across multiple time-units and update-steps.

\medskip
\noindent
\textbf{Freezing an Element.}
To freeze $e$ by thread $T_k$, we let $\frz_{\calB_k} \gets \frz_{\calB_k} + e$, $\unfrz_{\calB_k} \gets \unfrz_{\calB_k} - e$, $\ell_{\calB_k}(e) \gets g_k$.
We further check if there is a set $s \in \calC_\calF$ in the foreground satisfying $\cov_\calF(s) \ni e$.
If such $s$ exists and all elements of $\cov_\calF(s)$ are either dead or frozen by other threads (possibly by different threads), we remove $s$ from $\calC_\calF$.

\medskip
\noindent
\textbf{Performing One Step of $T_k$.}
We now describe what we mean by performing one step of $T_k$.
If $T_k$ is not in its tail, i.e., $|\unfrz_{\calB_k}| > 10/\varepsilon$, we just freeze one element according to the catch-up greedy and call that we performed one step of $T_k$.
If $T_k$ is in its tail, i.e., $|\unfrz_{\calB_k}| \leq 10/\varepsilon$, we perform the catch-up greedy procedure until it freezes all the remaining elements and call that we performed one step of $T_k$.
As a result, in one step of $T_k$ at least one element and at most $10/\varepsilon$ elements get frozen.

\subsubsection{Terminating a Thread}\label{sec:terminate}

When a thread $T_k$ has frozen all elements of $U_{\calB_k}$, we perform a subroutine called terminating $T_k$ as follows.
The goal is to merge the hierarchical solution $\calB_k$ with the foreground $\calF$.
We perform the following two steps to terminate $T_k$.
\begin{enumerate}
    \item[] 
Step 1:
For all $e \in U_{\calF}(\leq\! k)$ that are frozen by an upper-level thread, we update $\ell_\calF(e) \gets k+1$.

\item[] Step 2:
We switch the remaining foreground elements in $U_{\calF}(\leq\! k)$ with $U_{\calB_k}$ as follows.
Each $e \in U_{\calF}(\leq\! k)$ is removed from $U_\calF$, and only if $e \in U_{\calB_k}$, we reinsert it to $U_\calF$ and assign $\ell_\calF(e) \gets \ell_{\calB_k}(e)$.
Then, each $s \in \calC_{\calB_k}$ is inserted into $\calC_\calF$, together with its associated level and coverage, i.e., $\calC_\calF \gets \calC_\calF + s$, $\cov_\calF(s) \gets \cov_{\calB_k}(s)$, and $\ell_\calF(s) \gets \ell_{\calB_k}(s)$.
\end{enumerate}
In this procedure, an element $e \in U_\calF({\leq\! k})$ is either completely removed from the support of the foreground solution because of step 2, or it receives a (possibly) new level between $0$ and $k+1$. 
Moreover, we show that before $T_k$ terminates, all sets $s \in \calC_\calF$ satisfying $\ell_\calF(s) \leq k$ have already been removed from $\calC_\calF$ while $T_k$ was running. 
Finally, we remove $T_k$ from the thread pool and mark the lowest-level running thread as active.

\section{Analysis: Proof-Sketch of \Cref{thm:main-simple}}
\label{sec:analysis}

In this section, we analyze our algorithm from \Cref{sec:algo} (under \Cref{assump:cov=frozen}).
First, in \Cref{sec:feas}, we show that our algorithm correctly returns a set-cover of the alive elements at each update-step (see \Cref{lem:feas}).
We bound the worst-case recourse of the algorithm in \Cref{sec:recourse-bound} (see \Cref{lem:recourse}).
We continue by showing a critical lemma in \Cref{sec:lem-key} that is crucially used in the approximation ratio analysis of the algorithm.
Recall from the first paragraph of \Cref{sec:algo} that the output of our algorithm is $\calC_\calF + \calC_\calB$.
We bound the cost of $\calC_\calF$ and $\calC_\calB$ in \Cref{sec:appx-fore,sec:appx-back} respectively (see \Cref{lem:approx-foreground,lem:approx-back}).
Finally, we analyze the amortized update time of our algorithm in \Cref{sec:amo-update} (see \Cref{lem:amo-time}).
Taking \Cref{lem:feas,lem:recourse,lem:approx-foreground,lem:approx-back,lem:amo-time} together, we conclude \Cref{thm:main-simple} under the simplifying \Cref{assump:cov=frozen}.

\medskip
\noindent
\textbf{Notation.}
As stated in the paragraph above \Cref{inv:start}, throughout the analysis, we use superscript $t$ to show the status of an object maintained by the algorithm at the end of time-unit $t$.
For instance, $\unfrz_{\calB_k}^t$ refers to the unfrozen set of $\calB_k$ just before the algorithm sets $\Gamma \gets t+1$.
We denote by $\ADV[a, b]$ the set of deleted elements by the adversary between time-units $a$ and $b$.
Since any update-step during which the thread pool remains non-empty would be divided into at least $\sigma_\init = 100L^2/\varepsilon$ time-units, the number of adversarial deletions during $[a, b]$ is bounded by $|\ADV[a, b]| \leq (b - a)/\sigma_\init + 1$ if the thread pool is non-empty throughout $[a,b]$.
We start with the following two observations that describe how threads update the elements in $\calF$.

\subsection{Feasibility of the Output}\label{sec:feas}

This section is devoted to proving the following \Cref{lem:feas}, which shows that the output of our algorithm is a feasible set-cover on the set of alive elements at each time-unit.
Recall that the output of our algorithm is $\calC^t_\calF + \calC^t_\calB$ at time-unit $t$, where $\calC^t_\calB := \cup_{k}\calC^t_{\calB_k}$ over running threads $T_k$ at time-unit $t$.

\begin{lemma}\label{lem:feas}
    The output $\calC^t_\calF + \calC^t_\calB$ of the algorithm at the end of any time-unit $t$ is feasible, i.e., any alive element $e$ at time-unit $t$ belongs to at least one set $s \in \calC^t_\calF+ \calC^t_\calB$.
\end{lemma}

\begin{proof}
    We prove this by induction on algorithmic events.
    Activation and termination of threads do not update $\calC_\calF + \calC_\calB$ as a collection of sets.
    
    If an element $e$ becomes frozen by a thread, $e$ must belong to $\cov_{\calB_k}(s)$ for some $s \in \calC_{\calB_k}$ for a running thread $T_k$.
    While freezing $e$, the algorithm might remove a set $s \in \calC_\calF$ from the output $\calC_\calF + \calC_\calB$.
    But this happens if all the elements in $\cov_\calF(s)$ are already frozen by some threads (which means they are currently covered by sets in $\calC_\calB$) or are dead (which means that we do not need to cover them).
    As a result, the feasibility does not break down after a freezing operation.

    When an element $e$ is deleted, the algorithm might delete a set $s \in \calC_\calF$ from the output, and feasibility does not break down with a similar argument.
    Moreover, a set $s \in \calC_{\calB_k}$ in a running thread $T_k$ might also be deleted from the output only if all elements in $\cov_{\calB_k}(s)$ are already dead.
    As a result, removing $s$ does not violate feasibility.
\end{proof}

\subsection{Worst-Case Recourse}\label{sec:recourse-bound}

We now bound the worst-case recourse of our algorithm in \Cref{lem:recourse} below.

\begin{lemma}\label{lem:recourse}
    The worst-case recourse of our algorithm is $O(\log^2 n)$ per update-step.
\end{lemma}

\noindent
\textbf{Proof of \Cref{lem:recourse}: Worst-Case Insertion Recourse.}
According to the description of the algorithm, there are at most $100L^2/\varepsilon + (L+1) = O(L^2/\varepsilon)$ time-units per update-step, and in each time-unit at most $10/\varepsilon$ freezing operations are performed by threads.
As a result, we perform at most $O(L^2/\varepsilon^2) = O(\log^2 n)$ freezing operations per update-step.
Freezing $e$ by $T_k$ is associated with a unique greedy choice $s \in \calS$ satisfying $\cov_{\calB_k}(s) \ni e$ that can be inserted into $\calC_{\calB_k}$ as part of the output.
Hence, the worst-case insertion recourse of the algorithm is $O(\log^2 n)$ per update-step.

\medskip
\noindent
\textbf{Proof of \Cref{lem:recourse}: Worst-Case Deletion Recourse.}
Since $\calF$ is a hierarchical solution, for every element $e \in U$, we have the following.
When $e$ is deleted or becomes frozen by some thread, there is at most one $s \in \calC_\calF$ satisfying $\cov_\calF(s) \ni e$ that can potentially become removed from $\calC_\calF$.
A similar argument holds for the background solutions since the coverages $\cov_{\calB_k}(s)$ of sets $s \in \calC_{\calB_k}$ are mutually disjoint over all running threads $T_k$ (see \Cref{inv:start}).
Hence, we remove at most one set from $\cup_{k: T_k \text{ is running}}\calC_{\calB_k}$ after each freezing operation.
There are at most $O(\log^2 n)$ freezing operations and only one adversarial deletion per update-step, concluding that the worst-case deletion recourse of the algorithm is bounded by $O(\log^2 n)$.

\subsection{A Key Lemma: Bounding the Length of Threads}\label{sec:lem-key}

This section is devoted towards proving \Cref{ex-ab:lem:key}, which bounds the remaining length of any thread w.r.t.~the number of its unfrozen elements.
This lemma will be used extensively in the approximation ratio analysis of the algorithm.

\begin{lemma}[Thread Length]\label{ex-ab:lem:key}
    If a thread $T_k$ is active at time-unit $t$, it will terminate no later than the time-unit $t + 5L|\unfrz_{\calB_k}^t|$.
\end{lemma}

For the rest of the analysis in this section, we fix parameters $t$ as the current time-unit that $T_k$ is active, and $h \geq t$ as an arbitrary time-unit at which $T_k$ is still running.
The goal is to bound $h-t \leq 5L|\unfrz_{\calB_k}^t|$.
We start with two key observations that are used in the proof of \Cref{ex-ab:lem:key}.

\begin{observation}\label{claim:key2}
    If $e \in \dead_\calF(\leq \! i)$ when activating $T_i$, we will have $e \notin U_\calF(\leq \! i)$, just after terminating $T_i$.
\end{observation}

\begin{proof}
    Note that $e$ does not become part of $U_{\calB_i}$ when $T_i$ is activated.
    Now, at the time of terminating $T_i$, two scenarios can happen: 1) the foreground level of $e$ increases to $i+1$ by step 1 of terminating $T_i$, which means $e$ is removed from $U_\calF(\leq \! i)$, and
    2) $e$ is removed from $U_\calF(\leq \! i)$ by step 2 of terminating $T_i$, and does not reenter $U_\calF$ because $e$ does not belong to $U_{\calB_i}$.
\end{proof}

\begin{observation}\label{claim:key3}
    Assume that $e$ is deleted at time-unit $t$. 
    Then the value of $\ell_\calF(e)$ can decrease at most once after time-unit $t$.
\end{observation}

\begin{proof}
    Consider the time $t_e$ at which $e$ is removed by the adversary.
    We have two cases:
    
    Case I: $e$ is covered by a thread $T_j$ at $t_e$.
    In this case, all the threads below $T_j$ can only increase the foreground level of $e$ (by handling $e$ according to step 1 of their termination).
    As a result, by the time $T_j$ terminates, the foreground level of $e$ can not decrease.
    When $T_j$ terminates, the foreground level of $e$ is changed to $\ell^\new_\calF(e) \gets \ell_{\calB_j}(e)$ by step 2 of terminating $T_j$, which can be potentially smaller than its current foreground level at that time.
    Moreover, $e$ does not belong to the frozen set of any upper-level thread since it was frozen by $T_j$ (see \Cref{assump:cov=frozen}).
    As a result, after the termination of $T_j$, the foreground level of $e$ is fixed until some thread $T_r$ for $r \geq \ell^\new_\calF(e)$ is activated and terminated, which removes $e$ from the foreground completely.

    Case II: $e$ is removed from the domain of each running thread, and hence it can not enter any future domain.
    As a result, the foreground level $\ell_\calF(e) = i$ remains unchanged until some thread $T_j$ for $j \geq i$ deletes $e$ from the foreground.
\end{proof}

\medskip
\noindent
\textbf{Active Length of Threads of a Fixed Index.}
We now continue by bounding the number of time-units spent on different runs of $T_i$ for a fixed $i \in [0, k]$.
Each time-unit during $[t,h]$ is spent on a freezing operations of an active thread $T_i$ for some $i \in [0, k]$.
For each thread $T_i$, denote by $\Len^\texttt{act}(T_i)$ the number of time-units during $[t, h]$ that $T_i$ is active.
Recall that for a fixed $i \in [0, k]$, we have multiple runs of $T_i$.
We denote all runs of $T_i$ during $[t, h]$ by $T_i^{(1)},\ldots, T_i^{(N_i)}$ for some $N_i \geq 0$ in chronological order of their activation.
Let $t_i^{(1)}, \ldots, t_i^{(N_i)}$ be the activation time-units of these threads respectively.
For the special case $i=k$, we only have one run of $T_k$ during $[t, h]$, and we let $t_i^{(1)} = t$ for consistency.

\begin{claim}\label{claim:bound1}
    For each $i \in [0, k]$, we have $|\Len^\texttt{act}(T_i^{(1)})| \leq |\unfrz_{\calB_{k}}^t|$.
\end{claim}

\begin{proof}
    We have that $\unfrz_{\calB_i}^{t_i^{(1)}} \subseteq \unfrz_{\calB_k}^{t_i^{(1)}} \subseteq \unfrz_{\calB_k}^t$ by \Cref{inv:start} and the fact that the unfrozen set of any thread remains decreasing.
    The claim now easily follows since at any time-unit that $T_i^{(1)}$ is active, it freezes at least one element.
    As a result, $\Len^\texttt{act}(T_i^{(1)}) \leq |\unfrz_{\calB_i}^{t_i^{(1)}}| \leq |\unfrz_{\calB_k}^{t}|$.
\end{proof}

\begin{claim}\label{claim:bound2}
    For each $i \in [0, k]$, we have $\sum_{q=2}^{N_i} |\Len^\texttt{act}(T_i^{(q)})| \leq  (2/\varepsilon) \cdot|\ADV[t, h]|$.
\end{claim}

\begin{proof}
    We use a charging argument as follows.
    When a run of a thread $T_i$ is activated, we have $|\dead_\calF(\leq \! i)| \geq \varepsilon \cdot |\alive_\calF(\leq \! i)| \geq \varepsilon  \cdot |U_{\calB_i}| = \varepsilon  \cdot |\unfrz_{\calB_i}|$ according to the criteria of activating $T_i$ and its initialization.
    Moreover, $\Len^\texttt{act}(T_i) \leq |\unfrz_{\calB_i}|$ since at any time-unit that $T_i$ is active, it freezes one element.
    We distribute $\Len^\texttt{act}(T_i)$ tokens equally over elements of $\dead_\calF(\leq \! i))$ at the time of activating $T_i$.
    Hence, $T_i$ charges a value of at most $1/\varepsilon$ to each element in $\dead_\calF(\leq \! i)$.
    
    According to \Cref{claim:key2}, any element $e \in \dead_\calF(\leq \! i)$ that was already dead at $t$, would leave $U_\calF(\leq \! i)$ after termination of $T_i^{(1)}$.
    We also have that $e$ can not become part of $U_\calF(\leq \! i) \supseteq \dead_\calF(\leq \! i)$ again after temination of $T_i^{(1)}$ until $h$ because $\ell_\calF(e)$ remains non-decreasing for the following reason: $e$ is dead and does not enter the domain $U_{\calB_i}$ of any lower-level thread $T_j$ (for $j \in [0, k]$) activated before time-unit $h$, and then either $e$ is removed from $U_\calF$ after termination of $T_j$ by Step 2 of terminating $T_j$, or $\ell_\calF(e)$ increases from $\leq j$ to $j+1$ by Step 1 of terminating $T_j$.
    This means that all elements $e$ that have been charged by the runs $T_i^{(2)}, \ldots, T_i^{({N_i})}$ of $T_i$ must become dead after $t$, i.e., $e \in \ADV[t, h]$.

    It remains to show that each element $e \in \ADV[t,h]$ is charged by at most two different runs of $T_i$ among $T_i^{(2)}, \ldots, T_i^{({N_i})}$.
    This is a direct corollary of Observations \ref{claim:key2} and \ref{claim:key3} because if $e \in \dead_\calF(\leq \! i)$ while activating a run of $T_i$, then $e$ leaves $U_\calF(\leq \! i)$ at the end of this run of $T_i$.
    After that $\ell_\calF(e)$ can decrease to $\leq i$ at most once.
    So, it can be part of $\dead_\calF(\leq \! i)$ at the time of activating at most one more run of $T_i$, concluding that it is charged by at most two runs of $T_i$.
\end{proof}

\medskip
\noindent
\textbf{Concluding the Proof of \Cref{ex-ab:lem:key}.}
According to Claims \ref{claim:bound1} and \ref{claim:bound2}, the total time-units during $[t, h]$ that is spent on threads $T_i$ for a fix $i \in [0, k]$ is bounded by $|\unfrz_{\calB_k}^t| + (2/\varepsilon) \cdot |\ADV[t,h]|$.
Summing up over all the potential indices $i \in [0, k]$ implies
$$ h-t \leq (k+1) \cdot \left( |\unfrz_{\calB_k}^t| + (2/\varepsilon) \cdot |\ADV[t,h]| \right) \leq 2L \cdot \left( |\unfrz_{\calB_k}^t| + (2/\varepsilon) \cdot ((h-t)/\sigma_\init + 1) \right). $$
The last inequality follows since during $[t, h]$ the thread pool is non-empty, and each update-step is divided into at least $\sigma_\init = 100L^2/\varepsilon$ time-units.
The coefficient $(4L/(\varepsilon \cdot \sigma_\init))$ of $(h-t)$ on the right-hand side is very small.
Hence, $h-t \leq 4L |\unfrz_{\calB_k}^t| + 8L/\varepsilon$.
Finally, we consider three cases; 1) if $|\unfrz_{\calB_k}^t| = 0$, the thread $T_k$ is terminated immediately without moving to the next time-unit, 2) if $1 \leq |\unfrz_{\calB_k}^t| \leq 10/\varepsilon$, the thread $T_k$ terminates in just one time-unit since it is in its tail that is at most $5L|\unfrz_{\calB_k}^t|$, and 3) if $|\unfrz_{\calB_k}^t| > 10/\varepsilon$, the value $h-t$ is bounded by $4L |\unfrz_{\calB_k}^t| + (8L/\varepsilon) \leq 5L |\unfrz_{\calB_k}^t|$ as well.

\subsection{Approximation Ratio of the Foreground Solution}\label{sec:appx-fore}

This section is devoted to proving the following lemma that bounds the cost of the foreground solution.

\begin{lemma}\label{lem:approx-foreground}
    For any time-unit $t \geq 0$, we have $\cost(\calC^t_{\calF}) \leq O(\log n) \cdot \OPT(\alive^t)$.
\end{lemma}

To prove this lemma, we show that $\calF$ is always a $\varepsilon$-reliable hierarchical solution (see \Cref{ex-ab:inv:level}).
The approximation guarantee then follows from \Cref{ex-ab:lem:inv->approx}.
Property (III) of \Cref{ex-ab:inv:level}, i.e., $\cup_{s \in \calC_\calF} \cov_\calF(s) \subseteq \frz_\calF$ holds since $\frz_\calF = U_\calF$ at all time-units.
We proceed by showing that $\calF$ is $\varepsilon$-stable in \Cref{claim:stability-fore} and $O(\varepsilon)$-tidy in \Cref{sec:fore-tidy}.
Taken together, this implies \Cref{lem:approx-foreground}.

\begin{lemma}[Stability of the Foreground Solution]\label{claim:stability-fore}
    For any time-unit $t\geq 0$, the solution $\calF^t$ is $\varepsilon$-stable.
\end{lemma}

\begin{proof}
Fix a set $s \in \calS$ and a level $k \in [0, L]$ throughout this proof. 
We must show $|\alive_\calF(\leq \! k) \cap s| < (1+\varepsilon)^{k+1} \cdot c_s$.
We prove this by induction on algorithmic events.
Each adversarial deletion can only decrease $\alive_\calF(\leq \! k)$ and can not directly violate the stability of $\calF$.
The only other algorithmic operation that updates the foreground solution is the termination of a thread $T_j$.

When $T_j$ terminates, the alive elements that already have a foreground level $\geq j+1$ are not updated.
Moreover, alive elements with foreground level $\leq j$ receive a new foreground level that is at most $j+1$.
As a result, if $k > j$, the stability of $\calF$ w.r.t.~level $k$ holds since $\alive_\calF(\leq \! k)$ does not change.
If $k \leq j$, we need the following.

\begin{claim}
    When a thread $T_j$ terminates, $ \calB_j$ is $\varepsilon$-stable.
\end{claim}

\begin{proof}
    This follows directly from the catch-up greedy procedure described in \Cref{sec:thread-rebuild}.
    Assume that $t_k$ is the time-unit at which the greedy pointer $g_j$ drops to $\leq k$.
    Before $t_k$, all elements $e \in U_{\calB_j}$ can potentially receive a level $\ell_{\calB_j}(e) > k$, but none of them can receive a level $\ell_{\calB_j}(e) \leq k$.
    After $t_k$, the remaining unfrozen elements $e \in \unfrz_{\calB_j}^{t_k}$ can receive a level $\ell_{\calB_j}(e) \leq k$,
    .
    Hence, $\alive_{\calB_j}^{t_\text{end}}({\leq\! k}) \subseteq \unfrz_{\calB_j}^{t_k}$, where ${t_\text{end}}$ is the time-unit that $T_k$ terminates.
    Finally, the choice of greedy at time-unit $t_k$ implies that there is no set $s \in \calS$ satisfying $|\unfrz_{\calB_j}^{t_k} \cap s| \geq (1+\varepsilon)^{k+1} \cdot c_s$.
    This concludes $|\alive_{\calB_j}^{t_\text{end}}({\leq\! k}) \cap s| \leq |\unfrz_{\calB_j}^{t_k} \cap s| < (1+\varepsilon)^{k+1} \cdot c_s$ implying that $\calB_j$ is $\varepsilon$-stable at $t_\text{end}$.
\end{proof}
Finally, if $k \leq j$, the stability of $\calF$ w.r.t.~level $k$ follows from the observation above and the fact that just after terminating $T_j$, we have $\alive_\calF(\leq \! k) = \alive_{\calB_j}({\leq\! k})$.
\end{proof}

\begin{lemma}[Tidiness of the Foreground Solution]\label{sec:fore-tidy}
    For any time-unit $t \geq 0$, the foreground solution $\calF^t$ is $3\varepsilon$-tidy.
\end{lemma}

\begin{proof}
First, we analyze why $\calF$ might not be $\varepsilon$-tidy w.r.t.~a level $k \in [0, L]$.
Only adversarial deletions and termination of threads can update $\alive_\calF$ and $\dead_\calF$.
We show that termination of threads can not violate the $\varepsilon$-tidiness of $\calF$ in the following.

\begin{restatable}{claim}{claimreasontidy}\label{claim:reason-dirty}
    If $\calF$ is $\varepsilon$-tidy w.r.t.~a level $k \in [0,L]$ just before terminating a thread $T_j$ for some $j \in [0, L]$, then $\calF$ remains $\varepsilon$-tidy w.r.t.~level $k$ just after terminating $T_j$.
\end{restatable}

We defer the proof of \Cref{claim:reason-dirty} to \Cref{sec:deferred-fore-tidy}.
Now, assume that the adversary deletes an element at some time-unit $t_\dirt$ that violates the $\varepsilon$-tidiness of $\calF$ w.r.t.~level $k$.
More precisely, $\calF^{t_\dirt-1}$ is $\varepsilon$-tidy but $(\calF^{t_\dirt})^-$ is not $\varepsilon$-tidy, where $(\calF^{t_\dirt})^-$ denotes the foreground solution just after performing Step 1 of the algorithm described in \Cref{sec:desc-alg} (that handles the adversarial deletion) within time-unit $t_\dirt$ but before performing Step 2.
Denote by $t_\clean \geq t_\dirt$ the time-unit that $\calF^{t_\clean}$ becomes $\varepsilon$-tidy but $\calF^{t'}$ is not $\varepsilon$-tidy for each $t_\dirt \leq t' < t_\clean$.

If $|\alive^{t_\dirt}_\calF(\leq \! k)| \leq 8/\varepsilon$, we show that $t_\clean = t_\dirt$.
The reason is that $t_\dirt$ is the beginning of a new update-step, and hence no thread is in its tail just before $t_\dirt$ according to \Cref{inv:start}.
This concludes that there can not be any running thread $T_i$ for $i \in [0, k]$ at the end of $t_\dirt-1$, as otherwise, $|\unfrz_{\calB_i}^{t_\dirt-1}| \leq |\alive^{t_\dirt-1}_\calF(\leq \! k)| \leq |\alive^{t_\dirt}_\calF(\leq \! k)| + 1 \leq 10/\varepsilon$ a contradiction with $T_i$ not being in its tail.
Hence, in the case that $|\alive^{t_\dirt}_\calF(\leq \! k)| \leq 8/\varepsilon$, no further arguments is needed and $\calF$ becomes $\varepsilon$-tidy again by the end of the current time-unit $t_\clean = t_\dirt$.
\textit{Throughout the rest of the proof, we define $A := |\alive_\calF^{t_\dirt}(\leq k)|$.
Moreover, we assume that $A > 8/\varepsilon$ for the rest of the proof.}
Next, we show that $t_\clean$ is shortly after $t_\dirt$ in the following.

\begin{restatable}{claim}{claimbecometidysoon}\label{claim:becomes-tidy-soon}
    The foreground solution $\calF$ becomes $\varepsilon$-tidy at time-unit $t_\clean \leq t_\dirt + 25L^2(A + 1/\varepsilon)$.
\end{restatable}

We defer the proof of \Cref{claim:becomes-tidy-soon} to \Cref{sec:deferred-fore-tidy}.
As a corollary of \Cref{claim:becomes-tidy-soon}, $\calF$ becomes $\varepsilon$-tidy again soon at time-unit $t_\clean$.
The only remaining part of the proof is now to show that during $[t_\dirt, t_\clean]$, the foreground solution $\calF$ remains $O(\varepsilon)$.
This is shown in the following.

\begin{restatable}{claim}{claimremainepstidy}\label{claim:remains-3eps-tidy}
    At each time-unit $t' \in [t_\dirt, t_\clean]$, the foreground solution $\calF^{t'}$ is $3\varepsilon$-tidy w.r.t.~level $k$.
\end{restatable}

The proof of \Cref{claim:remains-3eps-tidy} is deferred to \Cref{sec:deferred-fore-tidy}.
Taken together, we conclude that  $\calF$ always remains $3\varepsilon$-tidy, concluding the desired claim.
\end{proof}

\subsection{Approximation Ratio of the Background Solution}\label{sec:appx-back}

This section is devoted to proving the following lemma that bounds the cost of the $k$-background solutions over all running threads $T_k$.

\begin{lemma}\label{lem:approx-back}
    Consider a time-unit $t\geq 0$ such that $t$ is the last time-unit of an update-step as well.
    Assume that the running threads at the end of a time-unit $t$ are $T_{k_1},\ldots,T_{k_r}$.
    We then have $\sum_{i=1}^r\cost(\calC^t_{\calB_{k_i}})\leq O(\log n) \cdot \OPT(\alive^t)$.
\end{lemma}

Fix the time-unit $t$ and the running threads $T_{k_1}, \ldots, T_{k_r}$ for $0 \leq k_1 < k_2 < \ldots < k_r \leq L$ at the end of $t$ as in the statement of the lemma above.
We refer to this run of each $T_{k_i}$ as the \textbf{critical} run of $T_{k_i}$ and denote by $t_{k_i}$ the time-unit that this critical run of $T_{k_i}$ is activated for each $i \in [1,r]$.
We then have $t_{k_r} \geq \cdots \geq t_{k_1}$.
\textit{For the rest of this section, we fix the above parameters and use them extensively throughout the proof.}

The goal is to show \Cref{lem:approx-back} for this specific time-unit.
We deliberately construct a hierarchical solution $\calB$ called the \textbf{extended background solution} that combines all $k$-background solutions for $k \in \{k_1,\ldots,k_r\}$ at time-unit $t$ such that $\calC^t_{\calB} = \cup_{i=1}^r \calC^t_{\calB_{k_i}}$.
Then, we show that $\calB$ is a $\varepsilon$-reliable hierarchical solution.
Finally, \Cref{lem:approx-back} follows from \Cref{ex-ab:lem:inv->approx} and $\cost(\calC_{\calB}^t) = \sum_{i=1}^r\cost(\calC^t_{\calB_{k_i}})$.

\medskip
Note that the approximation ratio of the algorithm is only measured at the end of update-steps not at the end of arbitrary time-units.
This aligns with the assumption that the end of time-unit $t$ is also the end of an update-step.

Let us note that our construction of $\calB$ is specific to the time-unit $t$, and it varies in different time-units.
Moreover, $\calB$ is defined only for the sake of analysis, and the algorithm does not keep track of $\calB$ dynamically.
The rest of this section is devoted to constructing the desired $\calB$.

\medskip
\noindent
\textbf{A Naive Approach.}
A simple approach is to define $U_\calB := \cup_{i=1}^r \frz_{\calB_{k_i}}$, and if $e \in U_\calB$ is frozen by $T_{k_i}$ for some $i \in [1, r]$, the level $\ell_\calB(e)$ is defined as $\ell_{\calB_{k_i}}(e)$.
There is a technical issue with this naive approach.
Consider a scenario where a run of  $T_k$ freezes a small number of elements, then gets suspended by a run of $T_j$ for some $j < k$.
Now, while $T_j$ is running, the adversary deletes a large chunk of the frozen elements by $T_k$.
Now assume that $T_j$ terminates at $t$.
There is no solution $\calB_{j}$ anymore at $t$ since it is merged with $\calF$ after terminating $T_j$.
Hence, at time-unit $t$ that $\calB$ is defined with the naive approach, we have $U_\calB(\leq \! k) = \frz_{\calB_k}$.
But a large fraction of $\frz_{\calB_k}$ are dead elements, which means that $\calB$ is not $O(\varepsilon)$-tidy w.r.t.~level $k$.

\medskip
\noindent
\textbf{Fixing the Issue.}
To avoid the above issue, we will use the unfrozen set of threads as well and add them to $U_\calB$ with a deliberate choice of $\ell^B$.
This helps us restore the tidiness property.
In \Cref{sec:ext-back}, we define $\calB$ precisely.
Then, we continue by showing the properties of \Cref{ex-ab:inv:level} for $\calB$.

\subsubsection{Defining the Extended Background Solution}\label{sec:ext-back}

We define $\calB$ according to the status of critical threads during $[t_{k_r}, t]$.
$T_{k_r}$ activates at time-unit $t_{k_r}$ and the rest of the critical threads activate throughout $[t_{k_r}, t]$ and remain active until time-unit $t$.

\medskip
\noindent
\textbf{Universal Greedy Pointer.}
At each time-unit $t' \in [t_{k_r}, t]$, there is a unique index $i \in [1, r]$ such that $T_{k_i}$ is the lowest-level critical thread $T_{k_i}$ running at time-unit $t'$.
Note that there might be other running threads at $t'$ of index less than $k_i$, but they are not critical threads, i.e., they terminate before $t$.
We now define a \textbf{universal greedy pointer} at time-unit $t'$ by $g^{t'}_\uni := g_{k_i}^{t'}$.

According to the catch-up greedy procedure, we know that the greedy pointers $g_{k_i}$ of the critical run of $T_{k_i}$ is monotonically non-increasing and also when the critical run of $T_{k_{i-1}}$ is activated, we have $g_{k_{i-1}} \leq g_{k_i}$.
As a result, the value of the universal greedy pointer remains non-decreasing throughout $[t_{k_r}, t]$, i.e., $g_\uni^a \leq g_\uni^b$ for each two time-units $a,b \in [t_{k_r}, t]$ with $b \leq a$.

\medskip
\noindent
\textbf{Extended Background Solution.}
Define $X := \cup_{i=1}^r \frz_{\calB_{k_i}}^t$, and $Y := \unfrz_{\calB_{k_r}}^t - X$.
The support of the extended background solution $\calB$ is defined as
$U_\calB := X \cup Y$.
For each $e \in X$ that is frozen by a critical thread $T_{k_i}$, define $\ell_\calB(e) := \ell_{\calB_{k_i}}^t(e)$.
For the rest of the elements $e \in Y$ that are not frozen by any thread, consider the unique critical thread $T_{k_i}$ of smallest index $k_i$ that satisfies $\unfrz_{\calB_{k_i}}^t \ni e$, and define $\ell_\calB(e) := g_{k_i}^t$.
Finally, define $\calC_\calB := \cup_{i=1}^r \calC_{\calB_{k_i}}^t$ and the coverage of each set $s \in \calC_{\calB_{k_i}}$ is defined as $\cov_\calB(s) := \cov_{\calB_{k_i}}(s)$.

\medskip
\noindent
\textbf{Critical Times and Indices.}
For each $q \in [0, k_r+1]$, denote by $t^\star_q$ the first time during $[t_{k_r}, t]$ just after the universal greedy pointer $g_\uni$ drops to $\leq q$.
This value $t^\star_q$ refers to a specific point in time that can be an intermediate state of the algorithm within a time-unit.
We use superscript $t^\star_q$ to denote the status of an object in the algorithm at this time.
For instance, if the catch-up greedy procedure of $T_{k_i}$ selects a set that causes $g_{k_i}$ to become $\leq q$ for the first time, then   $\unfrz_{\calB_{k_i}}^{t^\star_{q}}$ refers to the set of unfrozen elements by $T_{k_i}$ just after assigning the new value of $g_{k_i}$ and before any freezing operation happens.
So, in this example, $t^\star_q$ refers to a state of the algorithm that can lie inside a time-unit.

Moreover, we define $j^\star_q$ to be the index of the corresponding critical thread $T_{j^\star_q}$ that causes $g_\uni$ to drop to $\leq q$.
More precisely, this can happen because of a greedy choice when $T_{j^\star_q}$ is active, or because of the initialization at the time of activating $T_{j^\star_q}$.
We refer to the first case as a \textbf{greedy drop} and to the second case as an \textbf{activation drop}.
At an activation drop, we have $j^\star_q + 1 = g^{t^\star_q}_\uni \leq q$, and at a greedy drop, we have $g_{j^\star_q}^{t^\star_q} = g_\uni^{t^\star_q} \leq q$.

\medskip
\noindent
\textbf{A Useful Claim.}
We proceed with the following \Cref{obs:critical-k}, which is crucially used to prove the tidiness and stability of $\calB$.
This claim provides information about the elements of $U_\calB(\leq \! q)$, as well as $\alive_\calB(\leq \! q)$ and $\dead_\calB(\leq \! q)$, for any appropriate level $q \in [0, L]$.
We can then analyze the stability and tidiness properties using the information.

\begin{claim}\label{obs:critical-k}
    Let $q \in [0, L]$ such that $t^\star_q$ and $j^\star_q$ are well-defined.
    We have $U_\calB(\leq \! q) \subseteq \unfrz_{\calB_{j^\star_q}}^{t^\star_q}$, and $\unfrz_{\calB_{j^\star_q}}^{t^\star_q} - \ADV[t^\star_q, t] \subseteq U_\calB(\leq \! q)$.
\end{claim}

\begin{proof}
    Consider a critical thread $T_{k_i}$ of index $k_i > j^\star_q$.
    According to the definition of $j^\star_q$, we have $g_{k_i}^{t^\star_q} \geq q+1$ and $g_{k_i}$ remains $\geq q+1$ until $t$ since it became suspended before $t^\star_q$.
    So, all the elements $e$ whose level $\ell_\calB(e)$ is defined by $T_{k_i}$ (i.e., either $e$ is frozen by $T_{k_i}$, or $T_{k_i}$ is the smallest indexed critical thread containing $e$ as unfrozen) satisfy $\ell_\calB(e) \geq q+1$. 
    Moreover, for $T_{j^\star_q}$ itself, the elements $e \in U_{\calB_{j^\star_q}}$ that become frozen at a time-unit $t' < t^\star_q$ receive a level $\ell_\calB(e) = \ell_{\calB_{j_q^\star}}(e)=g_{j^\star_q}^{t'} \geq q+1$.
    Only after $t^\star_q$ that $g_{j^\star_q}$ drops to $\leq q$, the remaining elements in $e \in \unfrz_{\calB_{j^\star_q}}^{t^\star_q}$ can ever receive a level $\ell_\calB(e) \leq q$.

    For the second part, note that any critical thread $T_{k_i}$ of index $k_i \leq j^\star_q$ has $g_{k_i} \leq q$ after $t^\star_q$.
    Any element $e \in \unfrz_{\calB_{j^\star_q}}^{t^\star_q}$ that is not deleted by the adversary either get frozen by a critical thread $T_{k_i}$ for some $k_i \leq j^\star_q$ after $t^\star_q$, or remains unfrozen.
    In the first case, $\ell_\calB(e)$ is defined by $g_{k_i}$ at the time of freezing $e$, which is at most $q$.
    In the second case, $\ell_\calB(e)$ is defined as $g_{k_i}^t$, where $T_{k_i}$ is the smallest indexed critical thread containing $e$ as unfrozen.
    This is also at most $q$.
\end{proof}

\subsubsection{The Extended Background Solution is $\varepsilon$-reliable}

According to the definition of the extended background solution $\calB$ at time-unit $t$, we have $\frz_\calB = U_\calB$.
As a result, Property (III) of \Cref{ex-ab:inv:level}, i.e., $\cup_{s \in \calC_\calB}\cov_\calB(s) \subseteq \frz_\calB$ is trivial.
We continue by showing that $\calB$ is $\varepsilon$-stable and $O(\varepsilon)$-tidy. Taken together $\calB$ is $\varepsilon$-reliable, completing the proof of \Cref{lem:approx-back}.

\begin{claim}\label{sec:back-stable}
    The extended background solution $\calB$ is $\varepsilon$-stable.
\end{claim}

\begin{proof}
Fix a set $s \in \calS$ and a level $q \in [0, L]$ throughout the proof.
We show that $|\alive_\calB(\leq \!q) \cap s| < (1+\varepsilon)^{q+1} \cdot c_s$.
If $q > k_r+1$, we have $\alive_\calB(\leq \! q) = \alive_\calB(\leq \! k_r+1)$.
Moreover, if the universal greedy pointer $g_\uni$ never drops to at most $q$, the greedy pointers of all critical threads are larger than $q$ at time-unit $t$, and no element $e \in U_\calB$ receives a level $\ell_\calB(e) \leq q$, and hence $\alive_\calB(\leq \! q) = \emptyset$.
As a result, we can only focus on a level $q \in [0, k_r+1]$, where the values of $j^\star_q$ and $t^\star_q$ are well-defined.
We have two cases at $t^\star_q$.
\begin{enumerate}
    \item If we have a greedy drop at $t^\star_q$, then by \Cref{obs:critical-k}, and by the choice $s^\star$ of the catch-up greedy at $t^\star_q$ that updates $g_{j^\star_q}$ as well as $g_\uni$, we simply have:
    $$ |\alive_\calB(\leq \! q) \cap s|/c_s \leq |\unfrz_{\calB_{j^\star_q}}^{t^\star_q} \cap s|/c_{s} \leq |\unfrz_{\calB_{j^\star_q}}^{t^\star_q} \cap s^\star|/c_{s^\star} < (1 + \varepsilon)^{q+1}. $$

    \item If we have an activation drop at $t^\star_q$, the following holds.
    $$ |\alive_\calB(\leq \! q) \cap s|/c_s \leq |\unfrz_{\calB_{j^\star_q}}^{t^\star_q} \cap s|/c_s \leq |\alive_\calF^{t^\star_q}(\leq j^\star_q) \cap s|/c_s < (1 + \varepsilon)^{j^\star_q +1} \leq (1 + \varepsilon)^{q+1}. $$
    The first inequality follows from \Cref{obs:critical-k}, the second inequality follows from the initialization while activating $T_{j^\star_q}$, the third inequality follows from the stability of the foreground solution proved in \Cref{claim:stability-fore}, and the last inequality follows from $j^\star_q + 1 \leq q$ at an activation drop.
\end{enumerate}
\end{proof}

\begin{claim}\label{sec:back-tidy}
    The extended background solution $\calB$ is $O(\varepsilon)$-tidy.
\end{claim}

\begin{proof}
Fix a level $q \in [0, L]$ throughout the proof.
We show that $|\dead_\calB(\leq \!q)| \leq 2\varepsilon \cdot |\alive_\calB(\leq \!q)|$.
If $q > k_r+1$, we have $\alive_\calB(\leq \! q) = \alive_\calB(\leq \! k_r+1)$, and $\dead_\calB(\leq \! q) = \dead_\calB(\leq \! k_r+1)$.
So, the tidiness w.r.t.~level $q$ follows from the tidiness w.r.t.~level $k_r+1$.
Moreover, if the universal greedy pointer $g_\uni$ never drops to at most $q$, the greedy pointers of all critical threads are larger than $q$ at time-unit $t$, and no element $e \in U_\calB$ receives a level $\ell_\calB(e) \leq q$, and hence $\alive_\calB(\leq \! q) = \dead_\calB(\leq \! q) = \emptyset$.
As a result, we can only focus on a level $q \in [0, k_r+1]$, where the values of $j^\star_q$ and $t^\star_q$ are well-defined.

According to \Cref{obs:critical-k}, we have that $\dead_\calB(\leq \! q) \subseteq \ADV[t^\star_q, t]$ and $\alive_\calB(\leq \! q) \supseteq \unfrz^{t^\star(k)}_{\calB_{j^\star_q}} - \ADV[t^\star_q, t]$.
As a result,
$$ \frac{|\dead_\calB(\leq \! q)|}{|\alive_\calB(\leq \! q)|} \leq \frac{|\ADV[t^\star_q, t]|}{|\unfrz_{\calB_{j^\star_q}}^{t^\star_q}| - |\ADV[t^\star_q, t]|} \leq 2\varepsilon. $$
Here, we used 
$ |\ADV[t^\star_q, t]| \leq (t-t^\star_q)/\sigma_\init + 1 \leq (5L/\sigma_\init) \cdot |\unfrz_{\calB_{j^\star_q}}^{t^\star_q}| + 1 \leq \varepsilon \cdot |\unfrz_{\calB_{j^\star_q}}^{t^\star_q}| $.
The first inequality follows from the fact that throughout $[t^\star_q,t]$ the thread pool is non-empty and each update-step is divided into at least $\sigma_\init$ time-units.
The second inequality follows from \Cref{ex-ab:lem:key}.
The third inequality follows from the definition of $\sigma_\init =  100L^2/\varepsilon$ and the fact that $|\unfrz_{\calB_{j^\star_q}}^{t^\star_q}| > 10/\varepsilon$ is large for the following reason: if $|\unfrz_{\calB_{j^\star_q}}^{t^\star_q}| \leq 10/\varepsilon$, the algorithm would have terminated $T_{j^\star_q}$ in one time-unit before $t$ because $t$ is the end of an update-step (see \Cref{inv:start}).\footnote{In other words, Step 3 of our algorithm as described in \Cref{sec:desc-alg} terminates all remaining threads in their tails before the next update-step.}
This is a contradiction with $T_{j^\star_q}$ being a running thread at $t$.
\end{proof}

\subsection{Amortized Update Time Analysis}\label{sec:amo-update}

This section is devoted to proving the following lemma.

\begin{lemma}\label{lem:amo-time}
    The amortized update time of the algorithm is bounded by $\tilde{O}(f)$.
\end{lemma}

It is straightforward to see that by maintaining simple data structures for sets, the update time of the thread scheduler is just $\tilde{O}(1)$.
The direct updates of an adversarial deletion $e$ on the foreground solution and threads also take only $\tilde{O}(f)$ time.
It remains to bound the total time spent on threads.

\begin{claim}\label{claim:time-Tk}
    The total running time of a thread $T_k$ activated at $t$ is at most $\tilde{O}(f \cdot |U_\calF^t(\leq \! k)|)$.
\end{claim}

\begin{proof}[Proof sketch]
    At activation, we only need to scan elements of $U_\calF(\leq \! k)$ and initialize appropriate sets.
    We maintain a simple data structure to keep track of sets $G_{\calB_k}(s) := \unfrz_{\calB_k} \cap s$ and sorted values $|G_{\calB_k}(s)|/c_s$.
    Catch-up greedy can choose the set $s^\star$ maximizing this value in $\tilde{O}(1)$ time.
    After each adversarial deletion $e$ or freezing operation on $e$, we can iterate over all $s \ni e$ and update this data structure in $\tilde{O}(f)$ time.
    Hence, the rebuild phase of $T_k$ takes $\tilde{O}(f \cdot |U_\calF^t(\leq \! k)|)$ time.
    Finally, at termination, we need to iterate over the $U_\calF(\leq \! k)$ (which is a subset of the initial $U_\calF^t(\leq \! k)$) and update the foreground solution.
\end{proof}

\medskip
\noindent
\textbf{Charging Scheme.}
Recall from the description of the thread activator that when a thread $T_k$ is activated at $t$, we have $|(\dead_\calF^t(\leq \! k)| > \varepsilon \cdot |\alive_\calF^t(\leq \! k)|$.
According to \Cref{claim:time-Tk}, the total time needed to perform $T_k$ is $\tilde{O}(f \cdot |U_\calF^t(\leq \! k)|) = \tilde{O}(f \cdot |\dead_\calF^t(\leq \! k)|/\varepsilon)$.
The equality follows from the partition $U_\calF^t(\leq \! k) = \dead_\calF^t(\leq \! k) \cup \alive^t_\calF(\leq \! k)$ and $|\dead_\calF^t(\leq \! k)| > \varepsilon \cdot |\alive^t_\calF(\leq \! k)|$.
We charge the running time of $T_k$ to the elements of $\dead_\calF^t(\leq \! k)$.
Each element gets a charge of $\tilde{O}(f/\varepsilon) = \tilde{O}(f)$ for constant $\varepsilon$.

\medskip
\noindent
\textbf{Concluding the Proof of \Cref{lem:amo-time}.}
We only need to show that each adversarial deletion $e$ becomes charged by at most $\tilde{O}(1)$ different threads in the charging scheme.
This follows from Observations \ref{claim:key2} and \ref{claim:key3}.
For each index $i \in [0, L]$, if $e \in \dead_\calF(\leq \! i)$ at the time of activating $T_i$, then $e$ will be removed from $U_\calF(\leq \! i)$ after $T_i$ terminates.
The foreground level of $e$ can become $\leq i$ at most one more time, and then $e$ can belong to $\dead_\calF(\leq \! i)$ at the time of activating at most one more thread $T_i$.
This concludes that for each fixed $i \in [0, L]$, the dead element $e$ can be charged by at most two threads of index $i$.
As a result, $e$ is charged by at most $2(L+1) = \tilde{O}(1)$ different threads.

\section{From Decremental to Fully Dynamic Algorithm}\label{sec:towards-full}

In this section, we explain the main challenges in the fully dynamic setting and how we deal with them.
In \Cref{sec:new-invariants}, we describe how a hierarchical solution in the fully dynamic setting differs from the decremental setting and how it helps to handle insertions.
We then introduce a new catch-up greedy procedure for constructing such a hierarchical solution in the fully dynamic setting. 
Next, in \Cref{sec:put-together}, we describe how we can combine these ideas to achieve a fully dynamic algorithm with worst-case recourse guarantees.
Finally, in \Cref{sec:no-assumption}, we describe how to remove \Cref{assump:cov=frozen}.

\subsection{A Fully Dynamic Notion of Catch-Up Greedy and $\varepsilon$-Reliable Solution}\label{sec:new-invariants}

In this section, we define a new notion of $\varepsilon$-reliable hierarchical solution that is sufficient to achieve strong approximation guarantees in the fully dynamic setting.
First, we start by describing a simpler version of the fully dynamic setting where we have a universe $U$ undergoing insertions and deletions, and the goal is to construct a hierarchical solution whose approximation ratio is only measured at the end of the process.
We then show how we can modify the catch-up greedy that works in this setting.
Later in \Cref{sec:put-together}, we will use these new notions to design our final algorithm for the fully dynamic setting, and explain the remaining challenges in the analysis.

\medskip
\noindent
\textbf{A Catch-Up Setting.}
Consider the following setting~\cite{BhattacharyaCP26}.
We wish to run a static algorithm for the set cover problem on an input $X \subseteq U$ with the following small difference.
While the algorithm is running, the input $X$ might change via insertions/deletions.
The algorithm has a speed faster than the speed of $X$ being updated, and we want the following guarantee: when the algorithm terminates, its solution is an $O(\log n)$ approximation w.r.t.~the optimal set cover for the final input at that moment.
Precisely, $X^0 = X$, and at update-step $i \geq 1$, the input $X^{i-1}$ changes to $X^{i}$, where $|X^i \oplus X^{i-1}| \leq 1$.
For some $i_\text{end} \geq 0$, the algorithm returns a solution $S$ that must be a feasible set cover for $X^{i_\text{end}}$ and $\cost(S) \leq O(\log n) \cdot \OPT(X^{i_\text{end}})$.
In the following, we describe our catch-up greedy algorithm for this setting.

\medskip
\noindent
\textbf{A Catch-Up Greedy for the Catch-Up Setting.}
To handle insertions, we consider the notion of a \textbf{passive level}.
For each $e \in U_\calH$, in addition to $\ell_\calH(e)$, we consider a passive level denoted by $\pell_\calH(e)$ that is an integer in $[0, L+1]$.
Intuitively, in the catch-up greedy that we describe below, if $e$ receives $\pell_\calH(e) = k$, it means that by the time that $e$ was inserted into the instance, we had already selected all possible greedy sets $s$ that could cover $(1+\varepsilon)^{k+1}c_s$ uncovered elements.
Now, the insertion of $e$ can introduce a new set $s'$ that covers that many elements.
We could choose $s'$ previously as a greedy selection if we knew $e$ was going to be inserted.
But many other elements that $s'$ could potentially cover might have been already covered by other sets, and $s'$ is not a greedy choice at the current moment anymore.

We now describe the changes to the catch-up greedy procedure that handles insertions and deletions.
Initially, we define $\pell_\calH(e) = L+1$ for each $e \in X^0$.
The procedure of the new catch-up greedy is similar to the description in \Cref{sec:thread-rebuild}, with the following change: we force the value of the greedy pointer $g$ to remain non-increasing since it might not be non-increasing on its own.
So, after each greedy choice $s^\star$ in each round, we update $g \gets \min\{g, \lfloor \log_{1+\varepsilon}(|\cov_\calH(s^\star)|/c_{s^\star}) \rfloor\}$ before assigning levels according to $g$.
It remains to show how we handle insertions and deletions.
When an element $e$ is deleted, if it is not yet covered by any set $s \in \calC_\calH$, i.e., $e \notin \cup_{s \in \calC_\calH} \cov_\calH(s)$, we remove it from the instance completely and will not consider it in future greedy choices.
If it is already covered by a set $s \in \calC_\calH$, i.e., $e \in \cov_\calH(s)$, we update its passive level as $\pell_\calH(e) \gets \ell_\calH(s)$.
When an element $e$ is inserted, we first find the cheapest set $s_e$ that contains $e$ and define $i(e) = \lfloor \log_{1+\varepsilon}(1/c_{s_e}) \rfloor$, as if we were trying to cover $e$ with a singleton set.
Then if $i(e)$ is larger than the current value of the greedy pointer $g$, we just add $s_e$ to the solution with a singleton coverage $\cov_\calH(s_e) = \{e\}$ and define $\pell_\calH(e) = \ell_\calH(e) = i(e)$.
Otherwise, we add $e$ to the unfrozen set and define $\pell_\calH(e) = g$.

\medskip
\noindent
\textbf{Analysis.}
The analysis of the approximation ratio now changes as follows.
We define the set of $k$-active elements as $\act_\calH(\leq \! k) = \{e \mid \ell_\calH(e) \leq k < \pell_\calH(e)\}$, and $k$-passive elements as $\pas_\calH(\leq \! k) = \{e \mid \pell_\calH(e) \leq k\}$.
The stability is then defined w.r.t.~$\act_{\calH}(\leq \! k)$ instead of $\alive_\calH(\leq \! k)$, and the tidiness is defined w.r.t.~$\frac{|\pas_\calH(\leq  k)|}{|\act_\calH(\leq  k)|}$ instead of $\frac{|\dead_\calH(\leq  k)|}{|\alive_\calH(\leq  k)|}$.
A similar primal-dual argument shows that these properties suffice to guarantee an $O(\log n)$ approximation ratio.
Moreover, the solution of the new catch-up greedy at the end of the procedure satisfies the new definition of stability and tidiness.

\subsection{Putting Everything Together and Remaining Challenges}\label{sec:put-together}

In this section, we describe briefly how we use the new catch-up greedy to modify our algorithm for the fully dynamic setting.
In each paragraph below, we provide the changes that we made to the specified parts of the algorithm.

\medskip
\noindent
\textbf{Procedure of Threads.}
We run the new catch-up greedy procedure inside each thread $T_k$.
When $T_k$ is started, we define the greedy pointer $g_k = k+1$ (we do not take into account the value of the greedy pointer $g_j$ of the current active thread $T_j$ before activating $T_k$).
Moreover, the initial passive level $\pell_{\calB_k}(e)$ of elements $e \in U_{\calB_k}$ are defined as $\max\{k+1, \pell_\calF(e)\}$, and at the termination of $T_k$, we update $\pell_\calF(e) \gets \pell_{\calB_k}(e)$.
This is aligned with the purpose of the passive level.
If $\ell_\calF(e) \leq k$ when activating $T_k$, it means that in the current foreground solution that was constructed and updated based on previous threads, we might have missed a set $s$ containing $e$ that could have covered lots of elements at a level $\geq k+1$.
But now that we increase the passive level to $k+1$, it means that we considered such choices of sets $s$ up to level $k+1$ during the reconstruction of $\calB_k$ in the thread $T_k$.

\medskip
\noindent
\textbf{Handling Adversarial Updates.}
Now, we explain how we handle insertions and deletions.
Handling adversarial deletions is quite similar to handling them in the catch-up greedy procedure of the running threads.
Basically, we need to delete it separately from each $\calB_k$ for each running thread $T_k$, and that follows the same principles as described in handling deletions in the catch-up greedy.

For an adversarial insertion $e$, we need to decide either to cover $e$ with a unique running thread or with the foreground.
Similar to the procedure of handling insertions in the catch-up greedy, we find the cheapest set $s_e$ containing $e$ and define $i(e) := \lfloor \log_{1+\varepsilon} (1/c_{s_e}) \rfloor$.
Then, we add $e$ to the foreground and let $\pell_\calF(e) \gets \ell_\calF(e) \gets i(e)$, but we do not necessarily cover $e$ by foreground.
We then iterate over the running threads from the \textit{highest} index and try to cover $e$ with a thread if possible.
\begin{enumerate}
    \item[]
For a running thread $T_k$, if $i(e) > k$, the element $e$ is irrelevant to $T_k$, and we do nothing.
Otherwise, we follow the same principle that we described for handling insertion within the catch-up greedy procedure of $T_k$.
If $e$ becomes covered by $T_k$, we ignore the rest of the lower-level threads in this iteration.
\end{enumerate}
At the end of the above iteration over all running threads, if $e$ is still not covered by any of those threads, we just cover it by the foreground by adding $s_e$ to $\calC_\calF$ with a singleton coverage $\cov_\calF(s_e) = \{e\}$.

\medskip
\noindent
\textbf{Additional Complications.}
Recall that we forced the catch-up greedy procedure of a thread $T_k$ to satisfy the property that $g_k$ remains non-increasing while $T_k$ is running.
Unfortunately, we do not necessarily have this monotonicity over different greedy pointers of different running threads.
In other words, if we have running threads $T_{k_1}, \ldots, T_{k_r}$ at a moment, there is no relation between the greedy pointers $g_{k_1}, \ldots, g_{k_r}$.
This breaks down some parts of the analysis significantly, especially the approximation ratio of the background solution.
There are some complications with the implementation to achieve worst-case update time guarantees as well. 
For instance, we should handle step 1 of the termination of a thread $T_k$ (as described in \Cref{sec:terminate}) instantly since we do not want to spend time on $T_k$ only proportional to the number of elements that are frozen by $T_k$, not by upper-level threads.
We omit the way to handle these complications here and refer the reader to \Cref{part:full} of the paper to see a comprehensive description and analysis.

\subsection{Getting Rid of \Cref{assump:cov=frozen}}\label{sec:no-assumption}

In this section, we describe the challenge of removing \Cref{assump:cov=frozen}.
We first, describe the issue if we do not have this assumption. 
There is a natural approach to fix this issue even if we accept amortized update time instead of worst-case.
We explain that approach and show that it can actually incur a large worst-case recourse.
Finally, we describe how to fix the issue.

\medskip
\noindent
\textbf{What Breaks Down Without \Cref{assump:cov=frozen}.}
With the current description of the algorithm in \Cref{sec:desc-alg}, an obvious issue arises as follows if we do not have \Cref{assump:cov=frozen}.

Assume that a thread $T_k$ has already selected a greedy set $s_1$ but has not frozen all the elements in $\cov_{\calB_k}(s_1)$, and then a lower-level thread $T_i$ for $i < k$ becomes activated.
Since some elements of $\cov_{\calB_k}(s_1)$ are not frozen by $T_k$ yet, they might enter the support $U_{\calB_i}$.
So, the catch-up greedy procedure of the thread $T_i$ counts those elements in its consideration, and might choose a greedy set $s_2$ that covers some elements of $\cov_{\calB_k}(s_1)$.

This clearly contradicts the property that the coverages of the sets throughout all $k$-background solution over running threads $T_k$ are mutually disjoint.
This disjointness is crucial to achieve strong approximation guarantee as stated in \Cref{lem:approx-back}.
Without disjointness, the only guarantee is that each individual $k$-background solution satisfies $\cost(\calC_{\calB_k}) \leq O(\log n) \cdot \OPT(\alive)$.
But, we can not argue that the total cost of all $k$-background solution together is only a $O(\log n)$ factor larger than $\OPT(\alive)$.
This potentially increases the approximation ratio by another factor $O(\log n)$.

\medskip
\noindent
\textbf{A Natural Approach.}
If we ignore achieving worst-case update time for a moment, there is a natural idea that seems to fix the issue.
Assume that $s_1$ is selected by $T_k$ but not all the element of $\cov_{\calB_k}(s_1)$ are frozen by $T_k$ yet, and $T_i$ just becomes activated.

A natural idea is that we can ignore all the elements of $\cov_{\calB_k}(s_1)$ while we are constructing $\calB_i$, and when $T_i$ terminates, we let $\ell_\calF(e) \gets i+1$ for each $e \in \cov_{\calB_k}(s_1)$ according to Step 1 of the termination of $T_i$.
In this approach, we might have some sets $s \in \calC_\calF$ of level $\ell_\calF(s) \leq i$ when $T_i$ is activated such that $\cov_\calF(s) \cap \cov_{\calB_k}(s_1) \neq \emptyset$.
Now, we have two options.
\begin{enumerate}
    \item If we do not remove $s$ from $\calF$ when terminating $T_i$, we have violated the property of a hierarchical solution since an element $e \in \cov_\calF(s) \cap \cov_{\calB_k}(s_1)$ now has $\ell_\calF(s) = i+1$ although $e \in \cov_\calF(s)$ and $\ell_\calF(s) \leq i$.
    Hence, we can not guarantee the approximation ratio of $\calF$ since these sets might incur a high cost.

    \item If we remove all such $s$ from $\calF$ when terminating $T_i$, then we might incur a large deletion recourse since there might be lots of such sets with the specified property.
\end{enumerate}
As a result, even if we are happy with amortized update time guarantees instead of worst-case, either the approximation ratio or the worst-case recourse guarantee becomes violated with this approach.

\medskip
\noindent
\textbf{Fixing the Issue.}
We will introduce a preprocessing phase for threads.
During the preprocessing of $T_i$, we scan $U_{\calB_i}$ and identify those elements that are already covered by an upper-level thread $T_k$ for $k > i$ but not frozen by $T_k$ yet.
Then, we mark them frozen for $T_i$ although they are not actually covered by any set in $\calC_{\calB_i}$.
Each of these freezing operations can delete a set $s \in \calC_\calF$ from the foreground solution.
The important thing here is that we should do these freezing operations at a slow pace to ensure that we do not incur a large worst-case deletion recourse.
At the end, when $T_i$ terminates, we increase the foreground level $\ell_\calF(e)$ of each element $e \in U_{\calB_i}$ frozen at the preprocessing to $i+1$.
With this approach, we can rewrite the analysis of the algorithm without  \Cref{assump:cov=frozen}.

\newcounter{savedsection}
\newcounter{savedappendix}

\setcounter{savedsection}{\value{section}}

\setcounter{savedsection}{\value{section}}
\begingroup
  \setcounter{section}{\value{savedappendix}}
  \renewcommand{\thesection}{\Alph{section}}
  \ifdefined\theHsection
    \renewcommand{\theHsection}{appendix.\Alph{section}}
  \fi

  \section{Deferred Proofs from \Cref{sec:appx-fore}}\label{sec:deferred-fore-tidy}

This section is devoted to providing the missing proofs of the following claims from \Cref{sec:appx-fore}, where we analyzed the approximation ratio of the foreground solution.

\claimreasontidy*

\claimbecometidysoon*

\claimremainepstidy*

We begin by giving a two observations that are needed in the proof of all these claim. Then we provide the proof of each the claims above.

\begin{observation}\label{claim:make-eps4-tidy}
    When a thread $T_j$ terminates, $\calF$ becomes $(\varepsilon/4)$-tidy w.r.t.~all levels $k \in [0, j]$.
\end{observation}

\begin{proof}[Proof sketch.]
    This follows from the procedure of the catch-up greedy described at \Cref{sec:thread-rebuild}, and the key \Cref{ex-ab:lem:key}.
    Let $t_k$ be the time-unit at which $g_j$ drops to $\leq k$.
    We have $\unfrz_{\calB_j}^{t_k} \subseteq \alive^{t_k}$.
    The only elements $e \in U_{\calB_j}^{t_k}$ that can potentially receive a level $\ell_{\calB_j}(e) \leq k$ must belong to $\unfrz_{\calB_j}^{t_k}$, since the greedy pointer $g_j$ was strictly larger than $k$ before time-unit $t_k$.
    Starting from $t_k$ until $T_j$ terminates (which is short by the key \Cref{ex-ab:lem:key}), the adversary can delete only a small fraction of elements in $\unfrz_{\calB_j}^{t_k}$.
    As a result, a large chunk of $\unfrz_{\calB_j}^{t_k}$ that receive a level $\ell_{\calB_j}$ at most $k$, remain alive. 
\end{proof}

\begin{observation}\label{obs:change-of-termination}
    The set $\alive_\calF(\leq \! k)$ remains the same just before and just after terminating a thread $T_j$ for $j < k$.
    The set $\dead_\calF(\leq \! k)$ can only shrink after terminating $T_j$ for $j < k$.
\end{observation}

\begin{proof}
If $e \in \alive_\calF(\leq \! k)$ has a foreground level $\ell^\old_\calF(e)$ just before terminating $T_j$, then $e$ receives a foreground level $\ell^\new_\calF(e)$ just after terminating $T_j$ that satisfies $\ell^\new_\calF(e) \leq j+1 \leq k$.
So, $e$ still remains in $\alive_\calF(\leq \! k)$.
Moreover, if $e \in \dead_\calF(\leq \! k)$ has a foreground level $\ell^\old_\calF(e)$ just before terminating $T_j$, then either $e$ receives a foreground level $\ell^\new_\calF(e)$ just after terminating $T_j$ that satisfies $\ell^\new_\calF(e) \leq j+1 \leq k$ (by Step 1 or 2 of terminating $T_j$), or $e$ become removed from $U_\calF$ by Step 2 of terminating $T_j$.
So, $\dead_\calF(\leq \! k)$ can only shrink.
\end{proof}

\subsection{Proof of \Cref{claim:reason-dirty}}

We now show that the $\varepsilon$-tidiness of $\calF$ can not become violated after termination of a thread.
The reason is \Cref{claim:make-eps4-tidy}, which we show below.
More precisely, assume that $T_j$ is terminated at time-unit $t$.
The reason is that if $k \leq j$, the then just after terminating $T_j$, we have $\alive_\calF(\leq \! k) = \alive_{\calB_j}(\leq \! k)$ and $\dead_\calF(\leq \! k) = \dead_{\calB_j}(\leq \! k)$, which concludes $\frac{|\dead_\calF(\leq \! k)|}{|\alive_\calF(\leq \! k)|} \leq \frac{|\dead_{\calB_j}(\leq \! k)|}{|\alive_{\calB_j}(\leq \! k)|} \leq \varepsilon/4$ by \Cref{claim:make-eps4-tidy}.
If $k > j$, by \Cref{obs:change-of-termination}, the termination of $T_j$ can only decrease $\dead_\calF(\leq \! k)$ and does not change $\alive_\calF(\leq \! k)$.
So, $\frac{|\dead_\calF(\leq \! k)|}{|\alive_\calF(\leq \! k)|}$ can only decrease concluding the claim.

\subsection{Proof of \Cref{claim:becomes-tidy-soon}}

First, we show that if there are any thread $T_i$ for $i \in [0, k]$ running at $t_\dirt$, they terminate at or before $t_\dirt + 20L^2 \cdot (A + 1/\varepsilon)$.
Assume $T_{i_1},\ldots,T_{i_r}$ are the running threads at time-unit $t_\dirt$ for $0 \leq i_1 < \ldots < i_r \leq k$, and let $t_1 \leq \cdots \leq t_r$ be the time-units of termination of these threads, respectively, that reactivated their upper-level thread.
\Cref{ex-ab:lem:key} for the active thread $T_{i_q}$ at time-unit $t_{q-1}$ (we let $t_0 := t_\dirt$) shows that it terminates at time-unit $t_q \leq t_{q-1} + 10L \cdot (|\unfrz^{t_{q-1}}_{\calB_{i_q}}| + 1/\varepsilon)$.
Now, by the fact that the unfrozen elements of running threads are alive and only decrease, we have that $|\unfrz^{t_{q-1}}_{\calB_{i_q}}| \leq |\alive^{t_{q-1}}_\calF({\leq\! i_q})| \leq |\alive^{{t_\dirt}}_\calF({\leq\! i_q})| \leq |\alive^{t_\dirt}_\calF(\leq \! k)| = A$.
Finally, summing over all $i \in [1, r]$, we conclude that all of the running threads at $t_\dirt$ of index $\leq k$ would terminate at or before time-unit $t_\dirt + q \cdot 10L \cdot (A + 1/\varepsilon) \leq {t_\dirt} + 20L^2 \cdot (A + 1/\varepsilon)$ as $q \leq L+1$.

Now, consider the status of $\calF^{t_r}$ just after termination of all these threads.
If $\calF^{t_r}$ is $\varepsilon$-tidy w.r.t.~level $k$, then we have $t_\clean \leq t_r \leq t_\dirt + 20L^2 \cdot (A + 1/\varepsilon)$.
This includes the case that $i_r = k$ and $T_k$ terminates at $t_r$ that concludes $\calF^{t_r}$ is  $(\varepsilon/4)$-tidy w.r.t.~level $k$ according to \Cref{claim:make-eps4-tidy}.

For the rest of the proof, assume that $\calF^{t_r}$ is not $\varepsilon$-tidy w.r.t.~level $k$.
If there is a running thread $T_j$ for some $j > k$ that is in its tail at $t_r$, it will terminate in just one time-unit and $\calF$ becomes $(\varepsilon/4)$-tidy w.r.t.~level $k$ according to \Cref{claim:make-eps4-tidy}.
Otherwise, since $\calF^{t_r}$ is not $\varepsilon$-tidy w.r.t.~level $k$, the algorithm activates some potentially nested threads that must contain $T_k$ at time-unit $t_r+1$.
Finally, according to \Cref{ex-ab:lem:key}, $T_k$ terminates no later than $t_r+1 + 5L|\unfrz_{\calB_k}^{t_r+1}| \leq t_r+1 + 5L|\alive_{\calF}^{t_r+1}(\leq \! k)| \leq t_r+1 + 5LA $.
The first inequality follows from the initialization while activating $T_k$, and the second inequality follows from: 1) $\alive$ remains decreasing throughout adversarial deletions, 2) during $[t_\dirt, t_r]$, no thread of level $\geq k$ is terminated and $\alive_{\calF}(\leq \! k)$ can not decrease according to \Cref{obs:change-of-termination}.
When $T_k$ terminates, we have that $\calF$ becomes $(\varepsilon/4)$-tidy according to \Cref{claim:make-eps4-tidy}.
This concludes that
$t_\clean \leq t_r + 1 + 5LA \leq t_\dirt + 25L^2 \cdot (A + 1/\varepsilon)$.

\subsection{Proof of \Cref{claim:remains-3eps-tidy}}

This is obvious for $t' = t_\clean$ according to the definition of $t_\clean$.
During $[t_\dirt, t_\clean - 1]$, no thread $T_j$ for $j \leq k$ is terminated, as otherwise, $\calF$ becomes $(\varepsilon/4)$-tidy w.r.t.~level $k$ just after terminating $T_j$ (according to \Cref{claim:make-eps4-tidy}) that contradicts the definition of $t_\clean$.
As a result, throughout $[t_\dirt, t_\clean - 1]$, only adversarial deletions can increase $\dead_\calF(\leq \! k)$ and decrease $\alive_\calF(\leq \! k)$ according to \Cref{obs:change-of-termination}.
We conclude that for each $t' \in [t_\dirt, t_\clean-1]$, we have
\begin{align*}
    \frac{|\dead^{t'}_\calF(\leq \! k)|}{|\alive^{t'}_\calF(\leq \! k)|} &\leq \frac{|\dead^{t_\dirt}_\calF(\leq \! k)| + |\ADV[t_\dirt,t']|}{|\alive^{t_\dirt}_\calF(\leq \! k)| - |\ADV[t_\dirt,t']|} 
    \leq \frac{2\varepsilon \cdot |\alive^{t_\dirt}_\calF(\leq \! k)| + |\ADV[t_\dirt,t']|}{|\alive^{t_\dirt}_\calF(\leq \! k)| - |\ADV[t_\dirt,t']|} \\
    &\leq \frac{2\varepsilon A +25L^2(A + 1/\varepsilon)/\sigma_\init + 1}{A - 25L^2(A + 1/\varepsilon)/\sigma_\init - 1}
    \leq 3\varepsilon.
\end{align*}
The first inequality follows from the fact that during $[t_\dirt, t']$, only adversarial deletions can increase $\dead_\calF(\leq \! k)$ and decrease $\alive_\calF(\leq \! k)$.
The second inequality follows from $|\dead^{t_\dirt}_\calF(\leq \! k)| \leq |\alive^{t_\dirt-1}_\calF(\leq \! k)| + 1 \leq \varepsilon \cdot |\alive^{t_\dirt-1 }_\calF(\leq \! k)| + 1 \leq \varepsilon \cdot (|\alive^{t_\dirt}_\calF(\leq \! k)| + 1) + 1 \leq 2\varepsilon \cdot |\alive^{t_\dirt}_\calF(\leq \! k)| = 2\varepsilon A$ since $A \geq 8/\varepsilon$ by the assumption.
The third inequality follows from the fact that there are at most $(t' - t_\dirt)/\sigma_\init + 1 \leq (t_\clean-t_\dirt)/\sigma_\init + 1 \leq 25L^2(A + 1/\varepsilon)/\sigma_\init + 1$ adversarial deletions during $[t_\dirt, t']$.
The last inequality follows from $\sigma_\init = 100L^2/\varepsilon$ and $A > 8/\varepsilon$.

  \setcounter{savedappendix}{\value{section}}
\endgroup
\setcounter{section}{\value{savedsection}}

\newpage
\part{Full Version}\label{part:full}

In this part of the paper, we provide our algorithm for \Cref{thm:main}, together with its implementation details and analysis without any simplifying assumptions. We note that this part of the paper is fully self-contained. In particular, we redefine any notation that we use in this part, instead of reusing notation from the extended abstract.
This part is organized as follows.

In \Cref{sec:preliminaries}, we define the problem formally and introduce our main solution concept, which we call a \emph{hierarchical partial covering}.
We also state the desired invariants of such a solution, which imply a bounded approximation ratio by a standard primal dual argument.

In \Cref{sec:alg}, we provide a full description of our algorithm. In particular, we introduce the idea of a thread, which is the main tool used in our algorithm to update the maintained hierarchical solution. At the end of this section, we establish the feasibility of the solution output by the algorithm, i.e., at all times, it covers all elements that are alive at that time.

\Cref{sec:properties,sec:worst-case-recourse,sec:key-lemma,sec:approximation-foreground,sec:background-approximation} are devoted to the analysis of the algorithm. These sections establish bounds on the worst-case recourse and approximation ratio of the algorithm.
Eventually, in \Cref{sec:implement}, we provide the implementation details,  a worst-case update time analysis.

\section{Preliminaries}\label{sec:preliminaries}

In this section, we first define the fully dynamic set-cover problem formally in \Cref{sec:problem-def}.
Then in \Cref{sec:partial-cov}, we describe an object called a hierarchical partial covering. We show that if a hierarchical partial covering satisfies the properties described in \Cref{inv:level}, then the cost of its sets is bounded by an $O(\log n)$-approximation of the optimal weighted set-cover solution (see \Cref{lem:inv->approx}).

\subsection{Problem Setting}\label{sec:problem-def}

\medskip
\noindent
\textbf{Problem Definition.}
In the fully dynamic weighted set-cover problem, we have a universe $U$ and a collection $\calS \subseteq 2^U$, where each $s \in \calS$ has a cost $c_s > 0$.
Starting from an initial $U^0 \subseteq U$, an adversary repeatedly inserts an element $e \in U - U^i$ into $U^i$ or deletes an element $e \in U^i$ from $U^i$ (called an adversarial update) to give the next set $U^{i+1}$.
The algorithm maintains a solution $S^i \subseteq \calS$ that must be a set-cover of $U^i$ for each $i$.
The approximation ratio of the algorithm is defined by $\max\{\cost(S^i)/\OPT^i\}$ over all updates $i \geq 1$, where $\cost(S^i) := \sum_{s \in S^i} c_s$ is the cost of the output of the algorithm after the $i^\text{th}$ update, and $\OPT^i$ is the cost of the minimum set-cover solution on the instance $(U^i, \calS)$.
The recourse of the algorithm after the $i^\text{th}$ update is defined by $|S^{i-1} \oplus S^{i}| = |S^{i-1} \setminus S^{i}| + |S^{i} \setminus S^{i-1}|$.
The update time of the algorithm after the $i^\text{th}$ update is the running time that the algorithm spends to compute its solution $S^i$ after the $i^\text{th}$ adversarial update.

\medskip
\noindent
\textbf{Adversarial Updates.}
We treat each adversarial insertion of an element $e \in U$ as a brand new element.
It means that if the adversary removes element $e$ and later reinserts $e$ again, our algorithm treats these two elements as two different versions of $e$ and considers the set $U$ as a multiset of different versions of elements.
So, it can happen that our algorithm keeps a set $s$ containing the old version of $e$ and also inserts a new set $s'$ into the solution that covers the new version of $e$.\footnote{This does not break down \Cref{lem:inv->approx}, because at each point in time at most one version of an element is alive, and the value of the optimum set cover on the set of alive elements is equal to that when we consider $U$ not as a multiset. As a result, \Cref{lem:inv->approx} which is the core of the approximation ratio analysis, remains correct.}

\medskip
\noindent
\textbf{Solution Are Multisets.}
We also consider our solution set as a multiset.
It can happen that we insert the same set $s$ into the output of the algorithm several times, but each of those sets will cover a specific subset of the elements.
Again, \Cref{lem:inv->approx} remains correct as stated, because we pay for the cost of all different sets with different elements.

\medskip
\noindent
\textbf{Frequently Used Parameters.}
Throughout the paper, we use the following parameters: $n$ is the number of elements in the universe $U$, $0 < \varepsilon < 1/10$ is a sufficiently small constant, $C$ is an integer bounded by $\poly(n)$ such that the cost of each set in $\calS$ lies on $[1/C,1]$, $L := \max\{1, \lceil \log_{1+\varepsilon}(C n) \rceil\}$ is an upper bound on the levels (defined below), and $\sigma = c_\sigma L^2/\varepsilon$ is a speed parameter with $c_\sigma = 1000$ that is a sufficiently large constant.

\subsection{Hierarchical Partial Covering}\label{sec:partial-cov}

We now define the notion of a hierarchical partial covering and related objects.
The main goal of these objects is to guarantee important properties that lead to a good approximation ratio, formalized in \Cref{inv:level}.

\medskip
\noindent
\textbf{Hierarchical Partial Covering.}
Consider a universe $U$ of elements.
We refer to $(\ell, \pell, \calC, \cov)$ as a hierarchical partial covering of $U$, if 1) $\ell(e) \in [0, L]$ is an integer called the \emph{level} of $e$ for each $e \in U$, 2) similarly, $\pell(e) \in [0, L+1]$ is an integer called the \emph{passive level} of $e$ for each $e \in U$, 3) $\calC \subseteq \calS$ is a collection of sets such that each $s \in \calC$ is assigned a \emph{coverage} denoted by $\cov(s) \subseteq s \cap U$, 4) each set $s \in \calC$ is also assigned a level $\ell(s)$.
The reason that we use the word partial covering here is that the sets in $\calC$ do not necessarily cover all the elements in $U$.

\medskip
\noindent
\textbf{Active vs Passive Elements.}
We need to define the notion of active and passive elements as follows.
For each level $k \in [0, L]$, we define $\act_{\leq k} := \{e \mid \ell(e) \leq k, \text{ and } \pell(e) > k\}$, and refer to this set as the set of \emph{$k$-active} elements.
The set of \emph{$k$-passive} elements is defined as $\pas_{\leq k} := U_{\leq k} - \act_{\leq k}$.

\medskip
\noindent
\textbf{Alive vs Dead Elements.}
We denote by $\alive$ and $\dead$ the set of \emph{alive} and \emph{dead} elements.
When the adversary removes an element $e$, it becomes dead, but it is possible that $e$ affects the algorithm while it is dead.
Later, when the algorithm decides to completely remove $e$ from its consideration, we remove it from $\dead$ as well, and $e$ does not effect the procedure of the rest of the algorithm.
With the similar notation, we have $\dead_{\leq k} = \{e \in \dead \mid \ell(e) \leq k\}$ and $\alive_{\leq k} = \{e \in \alive \mid \ell(e) \leq k\}$.
So, $\alive_{\leq k}$ and $ \dead_{\leq k}$ always partition  $U_{\leq k}$.
The goal of the algorithm is to maintain a covering of $\alive$.

We now provide the following invariant that contains the key important properties of a hierarchical partial covering that lead to a good approximation ratio.
The goal of our algorithm is to maintain such a hierarchical partial covering with the specified properties.

\begin{invariant}\label{inv:level}
    Assume that $U$ is a universe of elements, and $(\ell, \pell, \calC, \cov)$ is a hierarchical partial covering of $U$.
    Let $\varepsilon>0$ and $\delta>0$ be two constants.
    We want to ensure the following invariants:
    \begin{enumerate}
        \item\label{prop1}
        Level Consistency:
        For each element $e \in U$, we have that $\pell(e) \geq \ell(e)$, and if $e$ is dead, we must have $\pell(e) = \ell(e)$.

        \item\label{prop2} Stability:
        Let $k \in [0, L]$.
        If for every set $s \in \calS$, we have
        $|\act_{=k} \cap s| < (1+\varepsilon)^{k+1} \cdot c_s$, we say $(\ell, \pell)$ is weakly $\varepsilon$-stable at level $k$.
        If for every $s \in \calS$, we have
        $|\act_{\leq k} \cap s| < (1+\varepsilon)^{k+1} \cdot c_s$, we say $(\ell, \pell)$ is strongly $\varepsilon$-stable at level $k$.

        If $(\ell, \pell)$ is weakly/strongly $\varepsilon$-stable at all levels $k \in [0, L]$, we say that $(\ell, \pell)$ is weakly/strongly $\varepsilon$-stable.

        \item\label{prop3} Tidiness: 
        For each level $k \in [0, L]$, we must have 
        $|\pas_{\leq k}| \leq \delta \cdot |\act_{\leq k}|$, and if this happens, we refer to $(\ell, \pell)$ as $\delta$-tidy at level $k$.
        If it holds for all levels $k \in [0, L]$, we refer to $(\ell, \pell)$ as $\delta$-tidy.
        If $(\ell, \pell)$ is not $\delta$-tidy, we refer to it as $\delta$-dirty.

        \item\label{prop4}
        Coverage Size:
        For all $s \in \calC$, we have $\ell(s) \leq \lfloor \log_{1+\varepsilon} (|\cov(s)|/c_s) \rfloor$, and every $e \in \cov(s)$ satisfies $\ell(e) \leq \ell(s)$.
        Moreover, the coverages of different sets are mutually disjoint.
    \end{enumerate}
\end{invariant}

\begin{lemma}\label{lem:inv->approx}
    If $(U, \ell, \pell, \calC, \cov)$ satisfies \Cref{inv:level} (for the stability, both weakly and strongly $\varepsilon$-stable suffice), then the cost of the sets in $\calC$ is an $O(\log n)$-approximation of the minimum weighted set cover on the alive elements $\alive \subseteq U$.
\end{lemma}

The proof of this lemma follows from a primal-dual argument that appeared in previous works. 
For the sake of completeness, we provide a comprehensive proof in \Cref{sec:proof-inv->approx}.

\section{Description of the Dynamic Weighted Set Cover Algorithm}\label{sec:alg}

In \Cref{sec:two-main-sols}, we provide the main hierarchical partial covering maintained by our algorithm that aims to cover the alive elements.
To make sure that this hierarchical partial covering is cheap, we try to keep  \Cref{inv:level}.
For this reason, we need to update the solution frequently.
This is achieved by introducing some threads in \Cref{sec:threads} whose main goal is to update the solution.
We might have multiple threads that interact with each other and update the solution appropriately.
A full description of how a thread works and how it interacts with other threads is provided in \Cref{sec:thread-procedure}.

Next, in \Cref{sec:feed}, we describe how the adversarial updates directly affect our solution and the threads of the algorithm.

Eventually, in \Cref{sec:thread-scheduler}, we show how the algorithm handles different threads and explain all the operations performed by the algorithm after each adversarial update.

\subsection{Foreground and Background Solutions}\label{sec:two-main-sols}

Our algorithm maintains two solutions, a foreground solution $\calC^F \subseteq \calS$ and a background solution $\calC^B \subseteq \calS$.
The final output of our algorithm is therefore the set $\calC^F \cup \calC^B$ at any time step.
We make sure that $\calC^F \cup \calC^B$ covers all the currently alive elements (see \Cref{lem:feasibility}).

\medskip
\noindent
\textbf{Foreground Solution.}
The foreground solution is a hierarchical partial covering as introduced in \Cref{sec:preliminaries}. It consists of the following objects.
\begin{itemize}
    \item A set $U^F \subseteq U$ called the \emph{foreground universe}.
    It can contain both dead and alive elements denoted by $\dead^F$ and $\alive^F$ respectively.

    \item 
    A collection of sets $\calC^F \subseteq \calS$.
    Each set $s \in \calC^F$ is assigned a \emph{coverage} $\cov^F(s) \subseteq s \cap U^F$, and we make sure that the coverages of sets $s \in \calC^F$ are mutually disjoint.
    We remark that the sets in $\calC^F$ do not necessarily cover all the elements in $U^F$.
    Moreover, we consider $\calC^F$ as a multiset, meaning that a fixed $s \in \calS$ can appear multiple times in $\calC^F$, but with disjoint coverages.
    
    \item \emph{Levels} $\ell^F(e), \ell^F(s) \in [0, L]$ defined for each $e \in U^F$ and $s \in \calC^F$.
    
    \item \emph{Passive level} $\pell^F(e) \in[0, L+1]$ defined for each element $e \in U^F$.
\end{itemize}

\medskip
\noindent
\textbf{Background Solution.}
In order to describe the background solution $\calC^B$, we need to introduce the \emph{threads} maintained by our algorithm first.
These threads deliberately update the background and foreground solutions and interact with each other.
For any given $k \in [0, L]$, at any time, we can have at most one thread $T_k$ indexed at $k$ that is running in our algorithm.
This thread $T_k$ has a collection of sets $\calC^B_k \subseteq \calS$ that is covering some elements in the universe.
The background solution of our algorithm $\calC^B$ consists of the union of all these solutions $\calC^B_k$ over all existing threads $T_k$.

\subsection{Threads}\label{sec:threads}

In this section, we introduce the threads maintained by our algorithm.
We describe the main goal of the threads, what the set of existing threads at each time looks like, and what the main objects maintained by threads are.
The algorithmic procedure of threads is described in the next \Cref{sec:thread-procedure}.

\subsubsection{Goal of a Thread}
The main goal of the thread $T_k$ is to update the part of the foreground solution associated with levels at most $k$.
The sets $\calC^B_k \subseteq \calS$ that are added to the set cover instance of $T_k$ are part of the output of the algorithm as well.
We refer to $\calC^B_k$ as the buffer solution of $T_k$.
Eventually, when $T_k$ terminates, it updates the foreground solution associated with levels $\ell^F \leq k$.

\subsubsection{Thread Pool}
We refer to the set of all existing threads at any time as the \emph{thread pool} of our algorithm.
At any time $t$ in the algorithm, the thread pool consists of $T_{k_1},T_{k_2},\ldots,T_{k_r}$ for some $0 \leq k_1 < k_2 < \cdots < k_r \leq L$ (we can have $r=0$, i.e., the thread pool is empty).
We refer to $T_{k_1}$ as \emph{active} at $t$, and refer to all other threads $T_{k_2},\ldots,T_{k_r}$ as \emph{suspended} at $t$.
So, at any time, either the thread pool is empty, or there is a unique active thread.
Moreover, we refer to each suspended or active thread at $t$ as a \emph{running} thread at $t$.
We refer to the interval of time steps that $T_k$ is running as the \emph{lifetime} of $T_k$.
When some thread $T_k$ is active, a new thread $T_i$ can be activated, but only for lower levels $i \in [0, k-1]$.
If that happens, we add $T_i$ to the thread pool, suspend $T_k$, and mark $T_i$ as the new active thread.

For each thread $T_k$, when we say upper-level threads, we refer to $T_i$ for $i \in [k+1, L]$, and when we say lower-level threads, we refer to $T_i$ for $i \in [0, k-1]$.
If it is not obvious from the context what the reference thread $ T_k$ is, we specify it precisely.

\subsubsection{Objects Maintained by a Thread}
Throughout the lifetime of a thread $T_k$, it maintains the following dynamic objects.
Later, we precisely describe how they are initialized and being updated while $T_k$ is running.
\begin{itemize}
    \item A set $U^B_k \subseteq U$ referred to as the \emph{domain} of $T_k$ that is the set of elements on which we want to reconstruct a hierarchical solution.
    $U^B_k$ is partitioned into $\frz^B_k \dot{\cup} \unfrz^B_k$ at any time.
    We refer to elements of $\frz^B_k$ as \emph{frozen} and to elements of $\unfrz^B_k$ as \emph{unfrozen}.

    \item 
    A collection of sets $\calC^B_k \subseteq \calS$, and coverage $\cov^B_k(s) \subseteq s \cap U^B_k$ for each $s \in \calC^B_k$.
    Similar to the foreground, we make sure that the coverages of sets in $\calC^B_k$ are mutually disjoint, and we treat $\calC^B_k$ as a multiset.
    Moreover, the coverages of sets along all running threads are also mutually disjoint.

    \item
    A set $\supp^B_k \subseteq U$ referred to as the \emph{supported} elements of $T_k$.
    This set helps us identify which elements are already covered by upper-level threads, and hence must not be recovered by a new set-cover solution.
    Properties of supported elements are given in \Cref{sec:support-properties}.
    
    \item Levels $\ell^B_k(e), \ell^B_k(s) \in [0, L]$ that is defined for frozen elements $e \in \frz_k^B$ and sets $s \in \calC^B_k$. 
    
    \item Passive levels $\pell^B_k(e) \in [0, L+1]$ for each element $e \in U^B_k$.

    \item An integer $p_k \in [0, k+1]$ called the \emph{synchronization pointer} of $T_k$.
    The synchronization pointer remains non-increasing throughout the lifetime of $T_k$ and helps update $\ell^B_k$ and $\pell^B_k$ according to the interaction of $T_k$ with upper-level threads.
    
    \item An integer $g_k \in [0, k+1]$ called the \emph{greedy pointer} of $T_k$.
    The greedy pointer is also non-increasing and helps us define $\ell^B_k$ and $\pell^B_k$, by choosing greedy sets covering specific elements.
\end{itemize}
We refer to all these objects maintained by $T_k$ as the \emph{buffer} of $T_k$.
Let us note that $\calC^B_k$ is part of the output of the algorithm at any time.

\subsection{Procedure of the Threads}\label{sec:thread-procedure}

We now describe the algorithm for each thread.
Each thread $T_k$ has four phases in the following order; activation, preprocessing, rebuild, and termination.
We start with describing the activation of $T_k$ in \Cref{sec:activation} that initializes the objects of $T_k$.
Then, we describe the preprocessing of $T_k$ in \Cref{sec:preprocessing} that prepares the objects for the rebuild phase of $T_k$.
After the preprocessing, $T_k$ starts the rebuild phase that we describe in \Cref{sec:main-body}. The rebuild phase constructs a new set cover for the element in $U^B_k$. 
Finally, when the rebuild phase is over, $T_k$ executes a termination phase that we describe in \Cref{sec:termination}.

\subsubsection{Activation Phase}\label{sec:activation}

We describe the activation phase of a thread $T_{k}$.
Assume that the algorithm has already decided to activate $T_{k}$ (this decision is made by our thread scheduler that will be described later in \Cref{sec:thread-scheduler}).
At the time of this decision, either the thread pool is empty, or there is an active thread.
First, assume that $T_j$ is active when the algorithm decides to activate $T_{k}$, for some $j > k$.
We call $T_j$ the \emph{parent thread} of $T_k$.
The activation phase of $T_{k}$ initializes the following objects:
\begin{itemize}
    \item $U^B_{k} \gets \alive^F_{\leq {k}} \cap \unfrz^B_j$, $\frz^B_{k} \gets \emptyset$, $\unfrz^B_{k} \gets U^B_{k}$, and $\calC^B_{k} = \emptyset$.

    \item $\supp^B_k$ is initialized to be the set of all elements $e \in U^F_{\leq k}$ that are frozen by threads above $T_k$, i.e., $e \in \frz^B_i$ for some $i > k$. It can contain both alive and dead elements.
    
    \item The levels $\ell^B_{k}(e)$ and passive levels $\pell^B_{k}(e)$ of the elements $e \in U^B_{k}$ are not defined initially.
    They will be defined in other phases of $T_{k}$.
    
    \item The synchronization pointer $p_{k}$ gets a value of $\min\{k+1, p_{j}\}$ initially.
    The greedy pointer $g_k$ gets the value $k+1$ initially.
\end{itemize}
Now, assume that the thread pool is empty when the algorithm decides to activate $T_{k}$. 
In order to avoid repetition, we only define $j := L+1$, $\unfrz^B_j := U$, and $p_j := L+1$, and the activation phase of $T_{k}$ does the exact same initialization as above with these notations.
Note that there is no thread $T_{L+1}$ in the thread pool, and these definitions are only for notational purposes.

\begin{algorithm}[h!]
  \DontPrintSemicolon
        Assume $T_j$ is the unique active thread, and if the thread pool is empty, let $j:=L+1$, $\unfrz^B_j := U$, and $p_j := L+1$ for consistency.

        Let $U^B_{k} \gets \alive^F_{\leq {k}} \cap \unfrz^B_j$, $\frz^B_{k} \gets \emptyset$, $\unfrz^B_{k} \gets U^B_{k}$, and $\calC^B_{k} \gets \emptyset$.

        Let $\supp^B_k \gets \{e \in U^F_{\leq k} \mid \exists \text{ an upper-level thread $T_i$ for $i > k$ s.t.~$e \in \frz^B_i$}\}$.
        
        Let $p_{k} \gets \min\{{k}+1, p_j\}$ and $g_k \gets k+1$.

  \caption{Activation Phase of Thread $T_{k}$.}\label{alg:activate}
\end{algorithm}

\subsubsection{Preprocessing Phase}\label{sec:preprocessing}

\textbf{Goal of Preprocessing.}
The goal of the preprocessing phase of a thread $T_k$ is to identify the elements $e \in U^B_k$ that are already covered by upper-level threads, and elements for which we need to find a new set cover solution.

\medskip
\noindent
\textbf{Procedure of Preprocessing.}
We scan the elements of $U^B_k$.
Scanning one element of $U^B_k$ is called a \textbf{critical operation} in the preprocessing phase of $T_k$.
While scanning $e \in U^B_k$, we let $\pell^B_{k}(e) \gets \max\{\pell^F(e), {k}+1\}$.
Then, we check if $e$ already belongs to the coverage of a set $s$ coming from upper-level threads.
If that is the case, we move $e$ from $\unfrz_k^B$ to $\frz_k^B$ (referred to as \textbf{freezing} $e$), assign $\ell^B_k(e) \gets g_k$ (that equals $k+1$),\footnote{In this situation, $e$ remains unfrozen by the upper-level thread, but it becomes frozen by $T_k$.
$e$ is not covered by any set $s$ in $\calC^B_k$, but it is covered by a solution set in the upper-level thread.} and add $e$ to $\supp^B_k$ as well.
Otherwise, we keep $e$ in $\unfrz^B_k$ and do nothing.

As a result, at the end of the preprocessing, $\unfrz^B_k \subseteq U^B_k$ is the set of elements for which we need to find a new set cover solution.\footnote{Although it seems that we can easily scan only the elements covered by upper-level threads instead of scanning all elements in $U^B_{k}$ during the preprocessing, we still consider scanning all the elements in $U^B_k$.
The main reason is to make sure that our implementation of the algorithm (described in \Cref{sec:implement}) that needs to spend time proportional to the size of $U^B_k$ in order to initialize some necessary data structures does not introduce any non-trivial complication.}

\medskip
\noindent
\textbf{Updating the Foreground Solution.}
When $e$ becomes frozen by $T_k$, we also update the foreground solution $\calC^F$ as follows: if there is a set $s \in \calC^F$ such that $e \in \cov^F(s)$ and all elements of $\cov^F(s)$ are either dead or frozen (possibly by different threads in the thread pool), we remove $s$ from $\calC^F$.

\begin{algorithm}[h!]
  \DontPrintSemicolon

    \For{$e \in U^B_k$}{
        Let $\pell^B_k(e) \gets \max\{\pell^F(e), k+1\}$.

        \If{$e \in \cov^B_i(s)$ for some upper-level thread $T_i$ ($i> k$) and some $s \in \calC^B_i$}{
            Let $\frz^B_k \gets \frz^B_k + e$, $\unfrz^B_k \gets \unfrz^B_k - e$, $\supp^B_k \gets \supp^B_k + e$, and $\ell^B_k(e) \gets g_k$.
            
            \If{there is $s \in \calC^F$ such that $e \in \cov^F(s)$}{
                \If{all elements in $\cov^F(s)$ are either dead or frozen by some threads}{
                    Let $\calC^F \gets \calC^F - s$.
                }
            }
        }
    }
  \caption{Preprocessing Phase of Thread $T_k$.}\label{alg:preprocessing}
\end{algorithm}

\subsubsection{Rebuild Phase}\label{sec:main-body}

At the end of the preprocessing phase of $T_k$, we have the set $\unfrz^B_k \subseteq U^B_k$ that consists of the elements that we need to cover with new sets.
The goal of the rebuild phase of $T_k$ is to reconstruct a hierarchical solution to cover such elements.
We run a procedure called the \textbf{catch-up greedy} as follows.

\medskip
\noindent
\textbf{Catch-up Greedy.}
At each iteration, we choose a greedy set $s^\star \in \calS$ maximizing $|s^\star \cap \unfrz^B_k| / c_{s^\star}$, and let $g_k \gets \min \{ g_k, \lfloor \log_{1+\varepsilon}(|\cov^B_k(s^\star)|/c_{s^\star})\rfloor\}$.
Then, we insert $s^\star$ into the solution $\calC^B_k$, assign the coverage $\cov^B_k(s^\star) \gets s^\star \cap \unfrz^B_k$, and let $\ell^B_{k}(s^\star) \gets g_k$.
We also update the synchronization pointer $p_k$ as $p_k \gets \min\{p_k, g_k\}$.
Next, $T_k$ starts freezing elements of $\cov^B_k(s^\star)$, i.e., moving those elements from $\unfrz^B_k$ to $\frz^B_k$.
Freezing an element $e \in \cov^B_k(s^\star)$ is called a \textbf{critical operation} in the rebuild phase of $T_k$.
To freeze $e$, we let $\frz^B_k \gets \frz^B_k + e$, $\unfrz^B_k \gets \unfrz^B_k - e$, $\ell^B_k(e) \gets g_k$ (that is equal to $\ell^B_k(s^\star)$ as well).

\begin{algorithm}[h!]
  \DontPrintSemicolon

    \While{$\unfrz^B_k \neq \emptyset$}{
    
    Select a set $s^\star \in \calS$ maximizing $|s^\star \cap \unfrz^B_k| / c_{s^\star}$. 

    Let $\cov^B_k(s^\star) \gets s^\star \cap \unfrz^B_k$, $\calC^B_k \gets \calC^B_k + s^\star$, $g_k \gets \min \{g_k, \lfloor \log_{1+\varepsilon}(|\cov^B_k(s^\star)|/c_{s^\star})\rfloor\}$, $\ell^B_{k}(s^\star) \gets g_k$, and $p_k \gets \min\{p_k, g_k\}$.

    \For{$e \in \cov^B_k(s^\star) \cap \unfrz^B_{k}$}{
        Let $\frz^B_k \gets \frz^B_k + e$, $\unfrz^B_k \gets \unfrz^B_k - e$, and $\ell^B_k(e) \gets g_k$.

        \If{there is $s \in \calC^F$ such that $e \in \cov^F(s)$}{
        \If{all elements in $\cov^F(s)$ are either dead or frozen by some threads}{
            Let $\calC^F \gets \calC^F - s$.
        }
    }
    }
    }
  \caption{Rebuild Phase of Thread $T_k$.}\label{alg:main-body}
\end{algorithm}

\medskip
\noindent
\textbf{Updating the Foreground Solution.}
Similar to the preprocessing, whenever an element $e$ becomes frozen, we check if there is a set $s \in \calC^F$ in the foreground solution such that $e \in \cov^F(s)$ and all the element of $\cov^F(s)$ are either dead or frozen (possibly by different threads in the thread pool).
If that is the case, we remove $s$ from $\calC^F$.

\subsubsection{Termination Phase}\label{sec:termination}

When the thread $T_k$ has frozen all the elements in $U^B_k$, it will perform its termination phase.
The goal is to switch the buffer solution of the thread $T_k$ with the foreground universe associated with levels at most $k$.
We now perform the following two steps to terminate $T_k$.

\medskip
\noindent
\textbf{Step 1. Handling Supported Elements.}
First, for all elements $e \in \supp^B_k$ that are supported by upper-level threads above $T_k$, we update their foreground level and passive level as $\ell^F(e) \gets k+1$ and $\pell^F(e) \gets \max\{\pell^F(e), k+1\}$.
This operation removes supported elements $e$ from the set $U^F_{\leq k}$ automatically, so they are excluded from step 2 below.

\medskip
\noindent
\textbf{Step 2. Switching the Greedy Solution of $T_k$ with the Foreground.}
We consider the remaining foreground elements in $U^F_{\leq k}$.
We switch these elements with the greedy solution in $T_k$.
In other words, we do the following;
\begin{enumerate}
    \item[] Updating Elements: each $e \in U^F_{\leq k}$ is removed from the foreground universe $U^F$ (as well as from the corresponding $\alive^F$ or $\dead^F$), and only if $e \in U^B_k$, we reinsert it to $U^F$ and assign $\ell^F(e) \gets \ell^B_k(e)$ and $\pell^F(e) \gets \pell^B_k(e)$.
    
    \item[] Updating Sets: each $s \in \calC^B_k$ is inserted into the foreground solution $\calC^F$, together with its associated level and coverage, i.e., $\calC^F \gets \calC^F + \calC^B_k$, and for all $s \in \calC^B_k$, $\cov^F(s) \gets \cov^B_k(s)$ and $\ell^F(s) \gets \ell^B_k(s)$.
\end{enumerate}
In this procedure, an element $e \in U^F_{\leq k}$ is either completely removed from the foreground, or it receives a (possibly) new level between $0$ and $k+1$. 
Moreover, at the time of terminating $T_k$, there would be no set $s \in \calC^F$ satisfying $\ell^F(s) \leq k$, i.e., all of such sets have already been removed from $\calC^F$ while $T_k$ was running.

\begin{remark}\label{remark:step1=step2}
Let us note that although we process an element $e \in U^B_k \cap \supp^B_k$ by Step 1, it does not change anything if we update it by Step 2.
This is because $\ell^B_k(e)$ is defined during the preprocessing as $g_k$, which equals $k+1$ throughout the preprocessing.
Hence, by switching $\ell^F(e)$ with $\ell^B_k(e)$ is equivalent to assigning $\ell^F(e) \gets k+1$.
We will use this fact in the implementation details in \Cref{sec:implement}.
\end{remark}

\begin{algorithm}[h!]
  \DontPrintSemicolon

    \For{$e \in \supp^B_k$}{
        Let $\pell^F(e) \gets \max\{\pell^F(e), k+1\}$, and $\ell^F(e) \gets k+1$. \Comment{this removes $e$ from $U^F_{\leq k}$}
    }

    \For{$e \in U^F_{\leq k}$}{
        \If{$e \in U^B_k$}{
            $\ell^F(e) \gets \ell^B_k(e)$ and $\pell^F(e) \gets \pell^B_k(e)$.
        }\Else{
            $U^F \gets U^F - e$, $\alive^F \gets \alive^F - e$, and $\dead^F \gets \dead^F - e$.
        }
    }

    Let $\calC^F \gets \calC^F + \calC^B_k$.

    \For{$s \in \calC^B_k$}{
    
        $\cov^F(s) \gets \cov^B_k(s)$ and $\ell^F(s) \gets \ell^B_k(s)$.
    }

  \caption{Termination Phase of Thread $T_k$.}\label{alg:terminate}
\end{algorithm}

\subsection{Adversarial Updates}\label{sec:feed}

In this section, we show how to handle an insertion/deletion of an element $e$ by the adversary.
More precisely, we describe how an adversarial update affects the threads and objects maintained by the algorithm directly.
In \Cref{sec:adversary-insert}, we describe our algorithm for handling adversarial insertions and show how it affects the foreground and background solutions.
In \Cref{sec:adversary-delete}, we do the same for adversarial deletions.

\medskip
\noindent
\textbf{Assumption.}
Throughout this section, we assume that the current existing threads in the thread pool are $T_{k_1}, T_{k_2}, \ldots, T_{k_r}$, where $0 \leq k_1 < k_2 < \cdots < k_r \leq L$.
Consider the synchronization pointers $p_{k_1}, p_{k_2}, \ldots, p_{k_r}$ as well as greedy pointers $g_{k_1}, g_{k_2}, \ldots, g_{k_r}$ of these threads accordingly.
We continue by describing the effect of adversarial updates on these threads.

\subsubsection{Adversarial Insertion}\label{sec:adversary-insert}

Assume that the adversary inserts an element $e$.
We first find the cheapest set $s_e \in \calS$ that contains $e$ and let $i_e \gets \lfloor \log_{1+\varepsilon} (1/c_{s_e}) \rfloor$.
Then, we insert $e$ into the alive part $\alive^F$ of the foreground universe $U^F$, and let $\pell^F(e) = \ell^F(e) \gets i_e$.
As mentioned before, we treat this insertion as a brand new version of $e$, i.e., if $e$ was deleted before, the status of its previous version in the objects maintained by the algorithm does not change.

\medskip
\noindent
\textbf{Updating Running Threads.}
We consider a temporary label `covered' or `uncovered' for $e$.
Initially, $e$ is marked uncovered, and the goal is to decide whether we need to cover it with the buffer solution of some thread or with the foreground.
We go over the running threads $T_{k_j}$ from the highest level to the lowest level in order, i.e., for $j=r$ going down to $1$.
First, we compare $i_e$ and $k_j$.
If $i_e > k_j$, we terminate our for loop.
If $i_e \leq k_j$, we check if $e$ is already marked covered (and hence frozen by upper-level threads), and in that case, we only add $e$ to $\supp^B_{k_j}$.
Now, assume that $i_e \leq k_j$ and $e$ is not marked covered yet.
The thread $T_{k_j}$ is either in its preprocessing or rebuild phase.
\begin{enumerate}
    \item If $T_{k_j}$ is in its preprocessing phase, we simply add it to the unfrozen set of $U^B_{k_j}$, i.e., $U^B_{k_j} \gets U^B_{k_j} + e$, $\unfrz^B_{k_j} \gets \unfrz^B_{k_j} + e$, and $\pell^B_{k_j}(e) \gets k_j + 1$.\footnote{For this new element it does not matter if we scan it in the preprocessing of $T_{k_j}$ or not, because a newly inserted element is considered a brand new version and it definitely does not belong to any coverage of upper-level threads. In \Cref{sec:implement}, while describing data structures, we show how to scan this element in the for loop of \Cref{alg:preprocessing}.}

    \item If $T_{k_j}$ is in its rebuild phase, we compare $i_e$ with the greedy pointer $g_{k_j}$ of $T_{k_j}$.
    There are two cases as follows:
    \begin{enumerate}
        \item If $i_e \geq g_{k_j}$, we cover $e$ by $s_e$ in $T_{k_j}$.
        So, we add $s_e$ to $\calC^B_{k_{j}}$ with coverage $\cov^B_{k_{j}}(s_e) = \{e\}$ and level $\ell^B_{k_{j}}(s_e) \gets i_e$.
        We also add $e$ to the frozen part $\frz^B_{k_{j}}$ of $U^B_{k_j}$ and assign $\pell^B_{k_{j}}(e) = \ell^B_{k_{j}}(e) \gets i_e$.
        Then, we mark $e$ as covered.
        
        \item If $i_e < g_{k_j}$, we add $e$ to the unfrozen part $\unfrz^B_{k_j}$ of $T_{k_j}$ as follows and assign $\pell^B_{k_j}(e) \gets g_{k_j}$.
        The level $\ell^B_{k_j}(e)$ remains undefined (catch-up greedy will define it when freezing $e$).
    \end{enumerate}
\end{enumerate}
After this iteration over all running threads, we check if $e$ is still marked uncovered.
If that is the case, we just cover $e$ by $s_e$ in the foreground.
So, we add $s_e$ to $\calC^F$ with coverage $\cov^F(s_e) = \{e\}$ and level $\ell^F(s_e) \gets i_e$.

\begin{algorithm}[h!]
  \DontPrintSemicolon
    Find the cheapest set $s_e \in \calS$ containing $e$.
    
    Let $i_e \gets \lfloor \log_{1+\varepsilon}(1/c_{s_e}) \rfloor$, $U^F \gets U^F + e$, $\alive^F \gets \alive^F + e$, and $\pell^F(e) \gets \ell^F(e) \gets i_e$.

    Mark $e$ `uncovered'.

    Let $T_{k_1},T_{k_2},\ldots, T_{k_r}$ be all running threads with $0 \leq k_1 < \cdots < k_r \leq L$.

    \For{$j=r$ down to $1$\label{for-loop}}{
        \If{$i_e > k_j$}{
            break the for loop.
        }\ElseIf{$e$ is marked covered}{
            $\supp^B_{k_j} \gets \supp^B_{k_j} + e$.
        }\Else{
        \If{$T_{k_j}$ is in its preprocessing phase}{
            Let $U^B_{k_j} \gets U^B_{k_j} + e$, $\unfrz^B_{k_j} \gets \unfrz^B_{k_j} + e$, and $\pell^B_{k_j}(e) \gets k_j + 1$.
        }\Else{

            \If{$i_e \geq g_{k_j}$}{
                Let $\calC^B_{k_j} \gets \calC^B_{k_j} + s_e$, $\cov^B_{k_j}(s_e) \gets \{e\}$, $\ell^B_{k_j}(s_e) \gets i_e$, $U^B_{k_j} \gets U^B_{k_j} + e$, $\frz^B_{k_j} \gets \frz^B_{k_j} + e$, and $\pell^B_{k_j}(e) \gets \ell^B_{k_j}(e) \gets i_e$.
                
                Mark $e$ `covered'.
            }\Else{
                $U^B_{k_j} \gets U^B_{k_j} + e$, $\unfrz^B_{k_j} \gets \unfrz^B_{k_j} + e$, and $\pell^B_{k_j}(e) \gets g_{k_j}$.
            }
        }
        }
    }

    \If{$e$ is marked `uncovered'}{
        $\calC^F \gets \calC^F + s_e$ with $\cov^F(s_e) = \{e\}$ and $\ell^F(s_e) \gets i_e$.
    }

  \caption{Updates After Adversarial Insertion of $e$}\label{alg:insertion}
\end{algorithm}

\subsubsection{Adversarial Deletion}\label{sec:adversary-delete}

Assume that the adversary deletes an element $e$.
First, we update the foreground solution by letting $\pell^F(e) \gets \ell^F(e)$ and moving $e$ from $\alive^F$ to $\dead^F$.
Moreover, we check whether there is a set $s \in \calC^F$ such that $e \in \cov^F(s)$ and all elements of $\cov^F(s)$ are either dead or frozen by some threads.
If that is the case, we remove $s$ from $\calC^F$.

\medskip
\noindent
\textbf{Updating Running Threads.}
Either $e$ is not covered by any of the running threads, or it is covered by a unique set in a unique running thread, i.e., there is a unique $j \in [1, r]$ and a unique $s \in \calC^B_{k_{j}}$ such that $e \in \cov^B_{k_{j}}(s)$.
We simply remove $e$ from the instance of all the running threads altogether except for the potential unique thread $T_{k_j}$ (if it exists).

We now explain how to update $T_{k_j}$ if it exists.
If $e$ is not frozen by $T_{k_j}$ yet, we do the job of freezing $e$ for $T_{k_j}$ as follows;

\begin{enumerate}
    \item  We move $e$ from $\unfrz^B_{k_{j}}$ to $\frz^B_{k_{j}}$ and assign $\ell^B_{k_{j}}(e) \gets \ell^B_{k_{j}}(s)$.
    This specific freezing operation is \textbf{not} considered a critical operation.

    \item 
    We should also add $e$ to the set of supported elements of lower-level threads appropriately.
    So, for any lower-level thread $T_{k_i}$ below $T_{k_j}$, if $\ell^F(e) \leq k_i$, we add $e$ to $\supp^B_{k_i}$. 
\end{enumerate}
Then, we let $\pell^B_{k_{j}}(e) \gets \ell^B_{k_{j}}(e)$ regardless of whether $e$ was frozen before or just got frozen now.
Next, we check if all the elements of $\cov^B_{k_{j}}(s)$ are dead, and if that is the case, we remove $s$ from the buffer solution $\calC^B_{k_{j}}$.

\begin{algorithm}[h!]
  \DontPrintSemicolon

    $\pell^F(e) \gets \ell^F(e)$, $\dead^F \gets \dead^F + e$, $\alive^F \gets \alive^F - e$.

    \If{there is $s \in \calC^F$ such that $e \in \cov^F(s)$}{
        \If{all elements in $\cov^F(s)$ are either dead or frozen by some threads}{
            Let $\calC^F \gets \calC^F - s$.
        }
    }

    Let $T_{k_1},T_{k_2},\ldots, T_{k_r}$ be all running threads with $0 \leq k_1 < \cdots < k_r \leq L$.

    \label{line6j}\If{there exist $j \in [1, r]$ and $s \in \calC^B_{k_j}$ such that $e \in \cov^B_{k_j}(s)$}{

        \If{$e \in \unfrz^B_{k_j}$}{
            $\frz^B_{k_j} \gets \frz^B_{k_j} + e$, $\unfrz^B_{k_j} \gets \unfrz^B_{k_j} - e$, and $ \ell^B_{k_j}(e) \gets \ell^B_{k_j}(s)$.

            \For{$i \in [1, j-1]$}{
                \If{$\ell^F(e) \leq k_i$}{
                    $\supp^B_{k_i} \gets \supp^B_{k_i} + e$.
                }
            }
        }
        
        $\pell^B_{k_j}(e) \gets \ell^B_{k_j}(e)$.

        \If{all elements of $\cov^B_{k_j}(s)$ are dead}{
            $\calC^B_{k_j} \gets \calC^B_{k_j} - s$.
        }

    }

    \For{each $i \in [1,r]$ except the potential $j$ (if it exists) in \Cref{line6j}}{
            $U^B_{k_i} \gets U^B_{k_i} - e$, $\unfrz^B_{k_i} \gets \unfrz^B_{k_i} - e$, and $\frz^B_{k_i} \gets \frz^B_{k_i} - e$.
        }

  \caption{Updates After Adversarial Deletion of $e$}\label{alg:deletion}
\end{algorithm}

\subsection{Description of Our Algorithm}\label{sec:thread-scheduler}

In this section, we describe how our algorithm handles threads and what the specific steps are after each adversarial update.
In \Cref{sec:activator}, we describe when we need to activate a new thread.
In \Cref{sec:speed-thread}, we explain an important notion called a time unit that is a subset of time spent on the operations of a thread.
Finally, in \Cref{sec:final-desc-alg}, we describe how we split the time between any two adversarial updates into multiple time units, and eventually how the algorithm proceeds by running threads during these time units.

\subsubsection{Thread Activator}\label{sec:activator}

In this section, we describe when the algorithm decides to activate a new thread.
If a thread $T_j$ satisfies $ |\unfrz^B_{j}| \leq 10/\varepsilon$, we say that $T_j$ is in its \textbf{tail} (it can be in any of its four phases).
The procedure of activating new threads is as follows:
\begin{enumerate}
    \item If $T_j$ is currently active.
    If $T_j$ is in its tail, we do not activate any lower-level thread below $T_j$.\footnote{this condition is to make sure that we do not activate an unnecessary thread, because $T_j$ will finish its job immediately.}
    Otherwise, we search for an integer $k \in [0, j-1]$ such that either the foreground solution at levels $\leq k$ is $\varepsilon$-dirty, i.e., $|\pas^F_{\leq k}| > \varepsilon \cdot |\act^F_{\leq k}|$, or the unfrozen part of the foreground solution at level $k$ is $\varepsilon$-dirty, i.e., $|\unfrz^B_{j} \cap \pas^F_{\leq k}| > \varepsilon \cdot |\unfrz^B_{j} \cap \act^F_{\leq k}|$.
    If such $k$ exists, we select the maximum such $k^\star$, activate $T_{k^\star}$ by calling \Cref{alg:activate}, and suspend $T_j$.

    \item If thread pool is empty.
    We define $j = L+1$ and $\unfrz^B_j = U$ for consistency, and repeat the exact same steps above.
    In this case, the inequalities $|\pas^F_{\leq k}| > \varepsilon \cdot |\act^F_{\leq k}|$ and $|\unfrz^B_{j} \cap \pas^F_{\leq k}| > \varepsilon \cdot |\unfrz^B_{j} \cap \act^F_{\leq k}|$ become equivalent.
\end{enumerate}
In the above procedure, it can happen that we activate multiple threads after each other.
A thread $T_k$ that has just become activated, might get suspended immediately because another lower-level thread $T_{k'}$ becomes activated for some $k' < k$.
We do the above procedure until there is no more activation.

\begin{algorithm}[h!]
  \DontPrintSemicolon

    \While{true}{
        Let $T_j$ be the active thread in the thread pool, and if the thread pool is empty let $j=L+1$ and $\unfrz^B_{j} = U$.

        \If{$j \leq L$ and $|\unfrz^B_{j}| \leq 10/\varepsilon$}{
            \Return
        }

        Let $k^\star \in [0, j-1]$ be the largest integer such that ${|\pas^F_{\leq k^\star}|} > \varepsilon \cdot {|\act^F_{\leq k^\star}|}$ or $|\unfrz^B_{j} \cap \pas^F_{\leq k^\star}| > \varepsilon \cdot |\unfrz^B_{j} \cap \act^F_{\leq {k^\star}}|$.

        \If{$k^\star$ does not exist}{
            \Return
        }\Else{
            Call \Cref{alg:activate} to activate $T_{k^\star}$.

            Add $T_{k^\star}$ to the thread pool, mark it active, and mark the previously active thread (if exists) suspended.
        }
        
    }
  \caption{Activating Necessary Threads}\label{alg:add-new-threads}
\end{algorithm}

\subsubsection{Speed of Threads}\label{sec:speed-thread}

\medskip
\noindent
\textbf{Notion of Time Unit.}
If the active thread $T_k$ is not in its tail and it performs a critical operation, we say that $T_k$ has spent one time unit.
Moreover, if we have an active thread $T_k$ that satisfies $1 \leq |\unfrz^B_k| \leq 10/\varepsilon$, we do all the remaining critical operations of $T_k$ and say that $T_k$ has spent one time unit.
Activating and terminating threads are immediate and does not consume a time unit.
But critical operations consume time unit.

\begin{observation}
    At each time unit, the algorithm performs at least one critical operation and at most $20/\varepsilon$ critical operations.
\end{observation}

\begin{algorithm}[h!]
  \DontPrintSemicolon

    \If{$1 \leq |\unfrz^B_k| \leq 10/\varepsilon$}{
        Run the procedure of $T_k$, including both preprocessing phase (\Cref{alg:preprocessing}) and rebuild phase (\Cref{alg:main-body}), until $\unfrz^B_k$ becomes empty.
    }\ElseIf{$|\unfrz^B_k| > 10/\varepsilon$}{
        Run the procedure of $T_k$ until one critical operation (either in the preprocessing phase (\Cref{alg:preprocessing}) or rebuild phase (\Cref{alg:main-body})) is performed.
    }

  \caption{Performing One Time Unit on $T_k$.}\label{alg:time-unit}
\end{algorithm}

\subsubsection{Thread Scheduler}\label{sec:final-desc-alg}

\textbf{Our Algorithm After Each Adversarial Update.}
We now describe how our algorithm proceeds after each adversarial update.
We first update the foreground solution and the running threads according to \Cref{alg:insertion,alg:deletion}.
Then, we repeatedly do the following;
\begin{itemize}
    \item[] 
    We call \Cref{alg:add-new-threads} to activating new potential necessary threads.
    Then, we consider the unique active thread $T_k$ in the thread pool (if exists) and perform one time unit on this thread if $|\unfrz^B_k| \geq 1$ by calling \Cref{alg:time-unit}.
    Next, we check whether $\unfrz^B_k = \emptyset$ (this could be empty previously or just become empty after calling \Cref{alg:time-unit}).
    If that is the case, we terminate $T_k$ by calling \Cref{alg:terminate}, and update the thread pool accordingly.
\end{itemize}
Recall the speed parameter $\sigma = O(L^2/\varepsilon)$ from \Cref{sec:preliminaries}.
We repeatedly perform the above step, until $\sigma$ time units has been performed in total (possibly throughout multiple threads), or we end up in a situation that the thread pool is empty and \Cref{alg:add-new-threads} does not activate any new threads.
So, we might activate and terminate multiple threads and perform critical operations across multiple threads.

\medskip
\noindent
\textbf{Terminating Remaining Tails.}
Eventually, if there are any threads left that are in their tails, we perform one time unit on each of them and terminate them immediately.
With this last operation, we make sure that at the beginning of the next adversarial update, no remaining thread is in its tail.

In the following pseudocode, we account for this last step by the condition (the current active thread is in its tail) in Line \ref{while-count}.
In that case, Line \ref{line-new-threads} does not add new threads according to the conditions in \Cref{alg:add-new-threads}.

\begin{algorithm}[h!]
  \DontPrintSemicolon

    Call \Cref{alg:insertion} or \Cref{alg:deletion} according to the type of the adversarial update.

    count $=\sigma$.
    
    \While{count $> 0$ or the current active thread (if it exists) is in its tail}{
        \label{while-count}
        Call \Cref{alg:add-new-threads} to activate potential new threads.\label{line-new-threads}

        \If{thread pool is empty}{
            \Return
        } 

        Let $T_k$ be the active thread.

        \If{$|\unfrz^B_k| \geq 1$}{
            Run one time unit on $T_k$ by calling \Cref{alg:time-unit}.

            count $\gets$ count $-1$.
        }

        \If{$\unfrz^B_k = \emptyset$}{
            Terminate $T_k$ by calling \Cref{alg:terminate}.

            Remove $T_k$ from the thread pool and mark the lowest running thread in the thread pool (if it exists) as active.
        }
    }

  \caption{Procedure of Our Algorithm After Each Adversarial Update}\label{alg:update}
\end{algorithm}

\subsection{Output of the Algorithm and Feasibility}

In this section, we show the correctness of the algorithm, i.e., why the output covers all the alive elements after each adversarial update.
We then show the roadmap for the analysis that we pursue in the rest of the paper.

\medskip
\noindent
\textbf{Feasibility of the Output.}
Recall that the output of the algorithm is $\calC^F + \calC^B$, where $\calC^F$ is the foreground solution maintained by the algorithm and $\calC^B := \cup_{k} \calC^B_k$ over all the currently running threads $T_k$.
We have the following.

\begin{lemma}\label{lem:feasibility}
    The output $\calC^F + \calC^B$ of the algorithm at the end of any time unit $t$ is feasible, i.e., any alive element $e$ at $t$ belongs to at least one set $s \in \calC^F + \calC^B$.
\end{lemma}

\begin{proof}
    We prove this by induction on algorithmic events.
    Activating threads do not violate feasibility.
    Termination of threads also moves some sets from the background to the foreground, which means that the output $\calC^F + \calB^F$ does not change, and so the feasibility still holds.
    If an element $e$ becomes frozen by a thread, then $e$ must definitely belong to the coverage of some set in $\calC^B$.
    More precisely, either $e$ is frozen in the preprocessing, which means it belongs to the coverage of some upper-level thread, or it becomes frozen in the rebuild phase, which means it belongs to the coverage of some set in the current thread.
    After this freezing operation, the algorithm might remove a set $s \in \calC^F$ from the foreground.
    But this happens if all the elements in $\cov^F(s)$ are already frozen by some thread (which means they are currently covered by $\calC^B$) or are dead (which means that we do not cover them).
    As a result, the feasibility does not break down after a freezing operation.

    When we have an adversarial insertion $e$, it is straightforward to see that our algorithm for handling insertions would cover $e$ by a singleton set either in the background or foreground.
    
    When an element is deleted, it shrinks the set of alive elements and the algorithm might delete a set $s \in \calC^F$ from the foreground only if all elements of $\cov^F(s)$ are already frozen by some thread (which means they are currently covered by $\calC^B$) or are dead (which means that we do not cover them).
    Moreover, a set $s \in \calC^B$ might be deleted by the algorithm only if all elements in $\cov^B(s)$ are already dead.
    As a result, if a set $s \in \calC^F + \calC^B$ is deleted after an adversarial deletion, it does not violate feasibility.
\end{proof}

\noindent
\textbf{Organization of the Rest of the Paper.}
For the rest of the paper, we analyze our algorithm as follows.
In \Cref{sec:properties}, we provide some main properties that hold throughout the algorithm.
In \Cref{sec:worst-case-recourse}, we analyze the worst-case recourse bound of the algorithm.
In \Cref{sec:key-lemma}, we introduce a key lemma that is crucially used for the approximation ratio analysis.
In \Cref{sec:approximation-foreground,sec:background-approximation}, we bound the cost of the sets in $\calC^F$ and $\calC^B$ respectively.
Taken together, we have the desired bound on the final output $\calC^F + \calC^B$ of the algorithm.
Eventually, in \Cref{sec:implement}, we provide the implementation details of our algorithm and prove that it has a worst-case update time of $\tilde{O}(f)$.
This completes the proof of \Cref{thm:main}.

\section{Key Properties of the Algorithm}\label{sec:properties}

In this section, we provide the main properties and relations between different objects maintained in the algorithm.
These properties will be used throughout the rest of the analysis in later sections.
The observations in this section help to better understand the algorithm as well, since it reveals the connection between different objects.

\medskip
\noindent
\textbf{Notation.}
Throughout the entire analysis, we use the superscript $t$ to denote the status of some object \textit{at the end of time unit} $t$.
For instance, $(\pas^F_{\leq k})^t$ refers to the set of $k$-passive elements in the foreground after the critical operations at the end of time unit $t$, and $(\unfrz^B_k)^{t'}$ refers to the set of unfrozen elements in the buffer of the thread $T_k$ at the end of time unit $t'$.

We denote by $\frz^B_{> j}$ the set of all frozen elements by all running threads whose indices are $>j$, i.e.,
$$ \frz^B_{>j} := \bigcup_{\substack{i > j \\ T_i \text{ is running}}} \frz^B_{i}. $$ 
$\frz^B_{\geq j} = \frz^B_{> j-1}$ is defined accordingly.

\subsection{Structure of Supported Elements}\label{sec:support-properties}
In this section, we characterize the supported elements $\supp^B_k$ by relating them to several structures of the solutions.

\begin{observation}\label{obs:frozen-sub-supp}
    Throughout the lifetime of a thread $T_k$, we have
    $$ U^F_{\leq k} \cap \frz^B_{> k} \subseteq \supp^B_k \subseteq U^F_{\leq k} \cap \frz^B_{\geq k}. $$
\end{observation}

\begin{proof}
    The observation follows by a simple induction on algorithmic events.
    When $T_k$ is activated, the observation follows the initialization of $\supp^B_k$ in \Cref{alg:activate}.
    During the preprocessing, the scanned elements $e \in U^B_k$ that can possibly enter $\supp^B_k$ belongs to $U^F_{\leq k}$ and become frozen by $T_k$ itself.
    No element is removed from $\supp^F_{k}$ as well.
    
    After an adversarial insertion $e$, this element enters $\supp^B_k$  only if $e$ is placed at foreground level $\le k$ and is frozen by an upper-level thread.
    After an adversarial deletion $e$, our algorithm adds $e$ to $\supp^B_k$ only if $\ell^F(e) \leq k$ and an upper-level thread just froze $e$.

    Supported elements are not modified by rebuild phase or termination phase.
\end{proof}

\begin{observation}\label{obs:alive-sub-U+frozen}
    Throughout the lifetime of a thread $T_k$, we have
    \begin{equation}\label{eq:alive-sub-U+frozen}
        \alive^F_{\leq k} \subseteq U^B_k \cup \supp^B_k.
    \end{equation}
\end{observation}

\begin{proof}
    We prove the statement by induction on thread index $k$ from $L+1$ to 0. As a base case, for index $L+1$ we define $U^B_{L+1}=\unfrz^B_{L+1}=U$, and the statement is trivial.

    For the inductive step, consider any thread $T_k$.
    When $T_k$ is activated, \Cref{alg:activate} initializes $U^B_k = \alive^F_{\leq k} \cap \unfrz^B_j$, where $j>k$ is the parent thread of $T_k$ or $L+1$ when the thread pool is empty.
    An element $e \in \alive^F_{\leq k} \subseteq \alive^F_{\leq j}$ satisfies $e \in U^B_j \cup \supp^B_j$ according to induction hypothesis.
    Note that $U^B_j = \frz^B_j \cup \unfrz^B_j$, and we have three cases:
    \begin{enumerate}
        \item If $e \in \unfrz^B_j$, then it enters $U^B_k$.
        \item If $e \in \frz^B_j$, then it enters $\supp^B_k$ according to \Cref{alg:activate}.
        \item If $e\in \supp^B_j$, \Cref{obs:frozen-sub-supp} implies that $e\in \frz^B_{\ge j}$. So, $e$ is frozen by a thread higher than $k$, and enters $\supp^B_k$ according to \Cref{alg:activate}.
    \end{enumerate}
    In all cases, property~(\ref{eq:alive-sub-U+frozen}) holds when $T_k$ is activated.
    
    Subsequent insertions while $T_k$ is running preserve \Cref{eq:alive-sub-U+frozen} since an inserted element $e$ satisfying $\ell^F(e) \leq k$ is either added into $U^B_k$, or is covered and frozen in an upper thread (and enters $\supp^B_k$).
    Adversarial deletions only remove elements from the alive universe.
    Any lower-level thread $T_i$ only changes elements that have foreground level $\leq i$, which implies that the termination of $T_i$ can not introduce new elements into $\alive^F_{\leq k}$. 
    Thus property~(\ref{eq:alive-sub-U+frozen}) is preserved throughout the lifetime of $T_k$.
\end{proof}

\subsection{Structure of Unfrozen Elements}
In this section, we show the nested structure of unfrozen elements of different threads, which is crucial for defining the extended background solution.

\begin{claim}\label{claim:parent-thread-structure}
    If a thread $T_k$ is running at time unit $t$ and $T_j$ is the parent thread of $T_k$, then $T_j$ is also running at $t$, and there is no intermediate thread $T_{r}, k<r<j$ running at $t$.

    If a thread $T_k$ is running at time unit $t$, then there is a higher thread running at $t$ if and only if $T_k$ is activated with a parent thread. In other words, there is no higher thread running at $t$ if and only if $T_k$ is activated from an empty thread pool.
\end{claim}
\begin{proof}
    For the first part of the claim, by definition of parent thread, $T_j$ is the lowest running thread just before $T_k$ is activated, so the statement is true at the activation of $T_k$. While $T_k$ is running, $T_j$ is suspended, and no thread can be activated above $T_k$ by \Cref{alg:add-new-threads}. So, the statement continue to hold until time unit $t$.

    We have shown that if $T_k$ has a parent thread, then there is a higher thread running at $t$. If $T_k$ is activated from an empty thread pool, then no thread can be activated above $T_k$ while $T_k$ is running, so there is no higher thread running at $t$. This concludes the second part of the claim.
\end{proof}

\begin{observation}\label{eq:nested-unfrozen}
    At each time unit $t$ and for any two threads  $T_i$ and $T_j, 0\leq i < j \leq L$  running at time unit $t$, we have $\unfrz^B_i \subseteq \unfrz^B_j$.
\end{observation}

\begin{proof}
Instead of the general statement, we will prove a restricted statement with an additional condition: $T_j$ is the parent thread of $T_i$. The general statement follows by applying the restricted statement on all running thread at time $t$ between $T_i$ and $T_j$. By \Cref{claim:parent-thread-structure}, they form a nested chain of parent threads.

When $T_i$ is activated, \Cref{alg:activate} initializes $\unfrz^B_i=U^B_i\subseteq \unfrz^B_j$.
It suffices to show the following during the lifetime of $T_i$: (i) When an element is added to $\unfrz^B_i$, it is also added to $\unfrz^B_j$; (ii) When an element is removed from $\unfrz^B_j$, it is also removed from $\unfrz^B_i$.

For case (i), we observe that all phases of $T_i$ cannot unfreeze a frozen element, and the event can only be caused by adversarial insertion. For an insertion of element $e$, \Cref{alg:insertion} adds $e$ into $\unfrz^B_k$ for running threads $T_k$ from higher to lower indices, until $e$ is marked covered. Hence, if $e$ is inserted into $\unfrz^B_i$, then it is also inserted into $\unfrz^B_j$.

For case (ii), since $T_j$ is suspended during the lifetime of $T_i$ and lower thread cannot affect $\unfrz^B_j$, the event can only be caused by adversarial deletion. When an element is deleted, \Cref{alg:deletion} removes it from the unfrozen set of all running threads.
\eat{
When $T_i$ is activated, its instance is initialized inside the set of unfrozen elements of the current active thread.
The possible updates that can change the unfrozen elements by different threads are as follows.
\begin{enumerate}
    \item
    If an unfrozen element is deleted, it is removed from the unfrozen set $\unfrz^B_k$ of
    all running threads $T_k$ containing it (either becomes frozen or completely removed from the instance $U^B_k$).
    
    \item
    For an insertion $e$, the algorithm considers the running threads from higher to lower indices.
    If an upper thread covers the new element $e$, it is marked covered and is not inserted into the unfrozen set of any lower threads.
    Hence, if $e$ is inserted into $\unfrz^B_k$ for some running thread $T_k$, it has to be inserted into the unfrozen set of all other running threads above $T_k$.

    \item
    If an element $e$ becomes frozen by a critical operation (without adversarial updates), this operation must have happened in the unique active thread.
    So, $e$ moved from $\unfrz_k^B$ to $\frz_k^B$ for the lowest running thread $T_k$.
\end{enumerate}
In all of these cases, it is straightforward to see that the observation remains correct after the corresponding updates.
}
\end{proof}

\begin{observation}\label{inv:unfrznk-act-alive-Rk-UFk}
    While $T_k$ is running, we have that
    $$ \unfrz_k^B \subseteq \alive^F_{\leq k} \subseteq U^F_{\leq k} .$$
\end{observation}

\begin{proof}
We prove the first relation, and the second relation follows by definition.
When $T_k$ is activated, $\unfrz^B_k = U^B_k\subseteq \alive^F_{\leq k}$. It suffices to show the following during the lifetime of $T_k$: (i) When an element is added to $\unfrz^B_k$, it is also added to $\alive^F_{\le k}$; (ii) When an element is removed from $\alive^F_{\le k}$, it is also removed from  $\unfrz^B_k$.

We observe that all phases of $T_i$ cannot unfreeze a frozen element, and the event can only be caused by adversarial insertion. For an insertion of element $e$, \Cref{alg:insertion} assigns $\ell^F(e)=i_e$, and may add $e$ into $\unfrz^B_k$ only if $i_e\le k$. So, claim (i) holds.

During the lifetime of $T_k$, an element can be removed from $\alive^F$ or change foreground levels in two cases: due to an adversarial deletion, or when a lower thread $T_i$ terminates. In the former case, \Cref{alg:deletion} removes $e$ from both $\unfrz^B_k$ and $\alive^F_{\leq k}$. In the latter case, assume for contradiction that $e\in \unfrz^B_k\cap \alive^F_{\le k}$ before the termination of $T_i$ and is removed from $\alive^F_{\le k}$ after that.
If $\ell^F(e)> i$ before the termination of $T_i$, then \Cref{alg:terminate} does not affect $e$ in the foreground solution. Otherwise, $\ell^F(e)\le i$ before the termination of $T_i$. Then, we have $e\in \alive^F_{\le i}\subseteq U^B_i\cup \supp^B_i$ by \Cref{obs:alive-sub-U+frozen}. For elements in both $U^B_i$ and $\supp^B_i$, \Cref{alg:terminate} of $T_i$ assigns $\ell^F(e)\le i+1 \le k$ and does not remove $e$ from $\alive^F$. So, $e\in\alive^F_{\le k}$ after the termination of $T_i$, a contradiction.
\end{proof}
\eat{
When $T_k$ was activated, $\unfrz^B_k = U^B_k \subseteq \alive^F_{\leq k}$.
Throughout the lifetime of $T_k$;
when an element $e$ is inserted by the adversary and satisfies $\ell^F(e) = i_e > k$ (and hence does not enter $\alive^F_{\leq k}$), it would not be inserted into $U^B_k$ (as well as $\unfrz^B_k$).
When an element $e$ is removed by the adversary, the algorithm either freezes it or removes it from the unfrozen set. So, it will be removed from both $\unfrz^B_k$ and $\alive^F_{\leq k}$.

Consider a lower-level threads $T_{i}$ (for $i < k$) that is activated and terminated while $T_k$ was running.
Let $e \in \unfrz^B_k$.
If $\ell^F(e) > i$, $T_i$ does not touch $e$.
Now, assume $\ell^F(e) \leq i$, that is alive by induction hypothesis.
According to \Cref{obs:alive-sub-U+frozen}, we have $e \in U^B_i \cup \supp^B_i$.
If $e \in \supp^B_i$, step 1 of terminating $T_i$ increases the foreground level of $e$ to $i+1$.
If $e \in U^B_i$, step 2 updates its foreground solution to $\ell^B_i(e) \in [0, i+1]$.
In both cases, $e$ remains alive and $\ell^F(e) \leq i+1 \leq k$.
So, $\unfrz^B_{k} \subseteq \alive^F_{\leq k}$ holds at all times.
$\alive^F_{\leq k} \subseteq U^F_{\leq k}$ follows directly from the definition.
}

\subsection{Structure of Background Coverages}

\begin{claim}\label{obs:cov-sub-UFk}
    Throughout the lifetime of a thread $T_k$, each set $s \in \calC^B_k$ has coverage $\cov^B_k(s) \subseteq U^F_{\leq k}$.
\end{claim}

\begin{proof}
    At the activation of $T_k$, $\calC^B_k$ is empty and the statement is trivial. It suffices to show the following during the lifetime of $T_k$: (i) When an element $e$ enters $\cov^B_k(s)$, we have $e\in U^F_k$; (ii) An element $e\in \cov^B_k(s)$ cannot be removed from $U^F_k$.
    
    An element $e$ can enter $\cov^B_k(s)$ of some $s\in \calC^B_k$ in two cases: when $T_k$ selects a new greedy set, or due to an adversarial insertion. In the former case, \Cref{alg:main-body} chooses $e\in \unfrz^B_k$, which implies $e\in U^F_{\le k}$ by \Cref{inv:unfrznk-act-alive-Rk-UFk}. In the latter case, $e$ is also added to $U^F_{\leq k}$ by \Cref{alg:insertion}.

    During the lifetime of $T_k$, the only situation that can remove elements from $U^F$ or change foreground levels is the termination of a lower thread $T_i$. (We note that adversarial deletion cannot cause these.)
    Since $e\in\cov^B_k(s)$ at the termination of $T_i$, we have $e\in \frz^B_k$. If $e\in U^F_{\le i}$, by \Cref{obs:frozen-sub-supp} $e\in \supp^B_i$, and \Cref{alg:terminate} assigns a foreground level of $i+1 \leq k$, which cannot remove $e$ from $U^F_{\le k}$. If $e\notin U^F_{\le i}$, then the termination of $T_i$ does not affect $e$ in the foreground solution.

\end{proof}

\eat{
    Assume that $e$ enters $\cov^B_k(s)$ at some time when $T_k$ is running.
    If $e$ was present at activation of $T_k$, then it belonged to $\unfrz^B_k \subseteq \alive^F_{\leq k}$.
    If it was inserted later, our algorithm inserts it into $T_k$ only if $i_e \leq k$.
    Adversarial deletion does not change $\ell^F(e)$, and termination of lower-level threads $T_i$ can assign a foreground level of at most $i+1 \leq k$ and can not remove $e$ from the foreground since it is already covered by $s \in \cov^B_k$ in an upper-level thread ($k > i$).
    Hence, $e$ must belong to $U^F_{\leq k}$.
}

\begin{observation}\label{obs:cov-back-same-level}
    When a thread $T_k$ terminates, for each $s \in \calC^B_k$, all the elements $e \in \cov^B_k(s)$ have the same level $\ell^B_k(e) = \ell^B_k(s)$.
\end{observation}

\begin{proof}
    When a set $s$ is inserted to $\calC^B_k$ by catch-up greedy, the elements of $\cov^B_k(s)$ will be frozen in the future and receive a level $\ell^B_k(e) = \ell^B_k(s)$.
    If an adversarial deletion happens before $e \in \cov^B_k(s)$ becomes frozen, the algorithm assigns $\ell^B_k(e) \gets \ell^B_k(s)$.
    When an adversarial insertion $e$ happens that causes inserting $s_e$ into $\calC^B_k$, we have that $\cov^B_k(s_e)$ is singleton $\{e\}$ and $\ell^B_k(e) = \ell^B_k(s_e)$.
\end{proof}

\eat{
\begin{observation}\label{obs:supp-disjoint-cov}
    Throughout the lifetime of any thread $T_k$, we have
    $$ \supp^B_k \cap \left( \bigcup_{s \in \calC^B_k} \cov^B_k(s) \right) = \emptyset .$$
\end{observation}

\begin{proof}
    When $T_k$ is activated, all elements in $\supp^B_{k}$ are frozen by upper-level threads and do not enter $U^B_k$.
    So, they can not belong to any $\cov^B_k(s)$ for any $s \in \calC^B_k$.
    If an element $e$ enters $\supp^B_k$ during the preprocessing, it is removed from $\unfrz^B_k$ and the catch-up greedy in the rebuild phase can not cover it.
    Any adversarial insertion $e$ that enters $\supp^B_k$ is not added to $U^B_k$ and can not become covered by $\cov^B_k(s)$ for a set $s \in \calC^B_k$.
    If an adversarial deletion $e$ enters $\supp^B_k$, it is removed from $U^B_k$ by our algorithm.
    No other event moves an element from $\supp^B_k$ into $\unfrz^B_k$ which completes the proof.
\end{proof}
}

\subsection{Disjoint Coverages}
In this section, we establish the basic property that all sets in a hierarchical partial covering have disjoint coverages.

\begin{lemma}\label{claim:disjoint-back}
    Throughout the algorithm, the sets in $\calC^B$ (from all running threads) have mutually disjoint coverages.
\end{lemma}
\begin{proof}
    
We observe that the coverages of sets in $\calC^B$ cannot expand once initialized. So, it suffices to show that whenever some $\cov^B_k(s)$ is initialized, it is disjoint from coverages of all existing sets in $\calC^B$. There are two cases:
\begin{enumerate}
    \item Adversarial insertion (\Cref{alg:insertion}) adds a set $s_e$ into $\calC^B_k$ with singleton coverage $\cov^B_k(s_e) = \{e\}$. Since $e$ is an inserted element, it is disjoint from existing coverages.
    \item Rebuild phase of $T_k$ (\Cref{alg:main-body}) selects a greedy set $s$. In this case, $\cov^B_k(s)$ is initialized only with unfrozen elements in $\unfrz^B_k$. 
    We claim the following property holds whenever an active thread $T_k$ selects a greedy set:
    \begin{equation}\label{eq:frozen-coverage-property}
        \forall s'\in \bigcup_{k'\ge k} \calC^B_{k'}, \cov^B_{k'}(s')\cap \unfrz^B_k = \emptyset,
    \end{equation}
    so that $\cov^B_k(s)$ is disjoint from existing coverages (there is no lower threads when $T_k$ is active).
\end{enumerate}

It remains to prove the claim.
For any fixed thread $T_k$, the preprocessing phase (\Cref{alg:preprocessing}) explicitly freezes all elements in existing coverages. So, property~$(\ref{eq:frozen-coverage-property})$ holds at the end of preprocessing phase terminates (before $T_k$ selects the first greedy set).
We again observe that the coverages of sets in $\calC^B$ cannot expand once initialized, and that an frozen element in $\frz^B_k$ cannot become unfrozen during $T_k$. So, the property can only be violated when a new set $s'$ is added to $\cup_{k'\ge k} \calC^B_{k'}$ during $T_k$. There are two cases:
\begin{enumerate}
    \item $s'$ is a singleton set added due to adversarial insertion. Then, the inserted element is marked `covered' in \Cref{alg:insertion} at a level $k'\ge k$, and is not added to $\unfrz^B_k$. So, adversarial insertions do not affect property~$(\ref{eq:frozen-coverage-property})$.
    \item $s'$ is a greedy set added by \Cref{alg:main-body}. Since higher thread are suspended while $T_k$ is running, $s'$ must be added by $T_k$. According to \Cref{alg:main-body}, all elements in $\cov^B_k(s')$ must be frozen (either by rebuild phase of $T_k$ or by preprocessing phase of lower threads) before $T_k$ could select the next greedy set. That is, property~$(\ref{eq:frozen-coverage-property})$ is recovered before $T_k$ selects the next greedy set.
\end{enumerate}

\end{proof}

\begin{claim}\label{obs:level-equity}
    For each $s\in \calC^F$ and each $e\in cov^F(s)$, $\ell^F(e) = \ell^F(s)$. 
\end{claim}
\begin{proof}
    A set $s$ can be added into $\calC^F$ either by a switch at termination of a thread, or due to adversarial insertion. These two events assign initial levels to sets added into $\calC^F$ and elements in the coverages. In the former case, elements in coverage of a switched set $s$ has same level as $s$ by \Cref{obs:cov-back-same-level}. In the latter case, \Cref{alg:insertion} initializes their levels to be equal.
    
    The foreground levels of sets cannot change after initialized. The only situation that a foreground levels of elements may change is when termination of $T_k$ raises elements in $\supp^B_k$. Therefore, $\ell^F(e)$ is monotone nondecreasing, and we have established a weaker statement:
    \begin{equation}\label{eq:level-equity-weak}
        \text{For each }s\in \calC^F\text{ and each }e\in cov^F(s), \ell^F(e) \ge \ell^F(s).
    \end{equation}
    In order to prove the stronger claim, it remains to show that after the termination of $T_k$, $\supp^B_k$ is disjoint from all foreground coverages. The existing sets $s\in \calC^F$ that remain after the switch have $\ell^F(s) \ge k$, which implies any $e\in \cov^F(s)$ has $\ell^F(e)\ge k$ by property~(\ref{eq:level-equity-weak}).
    By \Cref{obs:frozen-sub-supp}, $\supp^B_k\subseteq U^F_{\le k}$, i.e., elements in $\supp^B_k$ have foreground level $\le k$ before the switch. So, $\supp^B_k$ is disjoint from coverages of existing sets that remain after switch.
\end{proof}

\begin{lemma}\label{claim:disjoint-fore}
    Throughout the algorithm, the sets in $\calC^F$ have mutually disjoint coverages.
\end{lemma}
\begin{proof}
    A set $s$ can be added into $\calC^F$ either by a switch at termination of a thread, or due to adversarial insertion. 
    In both cases, $\cov^F(s)$ is decided when $s$ is added into $\calC^F$, and $\cov^F(s)$ cannot expand after that.
    So, it suffices to show that whenever some sets are added to $\calC^F$, their coverages are mutually disjoint and disjoint from existing sets in $\calC^F$.
    
    For a set $s$ added due to adversarial insertion, its coverage is just the inserted element, which is disjoint from existing coverages.
    Next, consider the switch at termination of a thread $T_k$. By \Cref{claim:disjoint-back}, all sets added by the switch have disjoint coverages. 
    By \Cref{obs:cov-sub-UFk} and \Cref{obs:level-equity}, the coverage $\cov^B_k(s^\new)$ of a new set $s^\new \in \calC^B_k$ is disjoint from the coverage $\cov^F(s^\old)$ of an old set $s^\old \in \calC^F$ since their elements have disjoint foreground levels before the switch.
\end{proof}

\subsection{Properties of Passive Levels}

\begin{observation}\label{obs:passive-threshold}
    Fix a thread $T_k$ and an index $j \geq k+1$.
    Immediately before the termination of $T_k$, any element $e \in U^B_k$ satisfies
    \begin{equation}\label{eq:pF>j-iff-pB>j}
        \pell^B_k(e) > j \iff \pell^F(e) > j.
    \end{equation}
\end{observation}

\begin{proof}
    We show this by induction on the index of threads.
    During the preprocessing, elements receive $\pell^B_k(e) \gets \max\{\pell^F(e), k+1\}$.
    Since $j \geq k+1$, this does not affect \Cref{eq:pF>j-iff-pB>j}.
    
    For an adversarial insertion of element $e$, if \Cref{alg:insertion} adds $e$ to $U^B_k$, then it assigns $\pell^B_k(e) \in \{k+1, g_k, i_e\}$; all these values are at most $k+1 \leq j$.
    For an adversarial deletion, if $e$ remains in $U^B_k$, it receives $\pell^B_k(e) \gets \ell^B_k(e)$ that is at most $k+1 \leq j$, and  the foreground passive level of $e$ is also updated to $\pell^F(e) \gets \ell^F(e) \leq k \leq j$. So, \Cref{eq:pF>j-iff-pB>j} is not affected by adversarial updates.

    At termination of lower-level threads $T_i, i<k,$ step 1 of termination phase takes the maximum between $i+1 \leq k < j$ and $\pell^F(e)$ that does not effect \Cref{eq:pF>j-iff-pB>j}, and step 2 preserves \Cref{eq:pF>j-iff-pB>j} by induction on the thread $T_i$.
\end{proof}

\begin{observation}\label{claim-Tk-not-change-UFj}
    Consider the termination of a thread $T_k$ that switches its buffer solution with the foreground.
    Then, for any $j \geq k+1$, we have the following:
    \begin{enumerate}
        \item 
        The set of $j$-active elements w.r.t.~$(\ell^F,\pell^F)$ does not change before and after the switch.
        
        \item 
        The set of $j$-passive elements w.r.t.~$(\ell^F,\pell^F)$ can only decrease.
    \end{enumerate}
\end{observation}

\begin{proof}
    Consider the two steps of the termination phase of $T_k$.
    At step 1, we let $\ell^F(e) \gets k+1$ and $\pell^F(e) \gets \max\{\pell^F(e), k+1\}$ for elements $e \in \supp^B_{k}$.
    So, $\ell^F(e) \leq j$ and $\pell^F(e) > j$ are preserved and $e$ can not leave or enter $\act^F_{\leq j}$ after this step.
    At step 2, if $e \in U^B_k$, we have $\ell^B_k(e) \leq k+1 \leq j$. Combined with \Cref{obs:passive-threshold}, we conclude that $e$ can not leave or enter $\act^F_{\leq j}$.
    If $e \notin U^B_k$ and $e$ is alive, \Cref{obs:alive-sub-U+frozen} concludes that $e \in \supp^B_k$ which means $e$ has already been handled by step 1.
    Finally, if $e \notin U^B_k$ and $e$ is dead, it has equal level and passive level and can not be active.
    
    Property 2 easily follows since no new element enter $U^F_{\leq j}$ (by \Cref{obs:cov-sub-UFk}), the set $\act^F_{\leq j}$ does not change, and $U^F_{\leq j}$ is partitioned into $\act^F_{\leq j}$ and $\pas^F_{\leq j}$.
\end{proof}

\section{Worst-Case Recourse Analysis}\label{sec:worst-case-recourse}

In this section, we analyze the worst-case recourse of our algorithm, showing \Cref{lem:main-recourse}.
The main ingredient in bounding the recourse is that the coverages of sets maintained by our algorithm are disjoint.
As a result, every deleted or frozen element will affect at most one foreground and one background set in the output of the algorithm.

\begin{lemma}\label{lem:main-recourse}
    At any time step, the worst-case recourse of our algorithm is $O(\sigma/\varepsilon) = O(\log^2 n/ \varepsilon^4)$.
\end{lemma}

\begin{proof}[Proof sketch]
    Recall that the output of our algorithm is $\calC^F + \calC^B$ at any point in time.
    We have the following two facts: 1) every potential update to the output $\calC^F + \calC^B$ of our algorithm is either associated with a critical operation or is associated with a direct adversarial update, and 2) each critical operation and adversarial update can cause at most $O(1)$ updates to $\calC^F + \calC^B$.
    Since in each time step, the number of critical operations performed by the algorithm is bounded by $O(\sigma/\varepsilon)$ and there is only one adversarial update, the recourse of $\calC^F + \calC^B$ would be bounded by $O(\sigma/\varepsilon)$.
\end{proof}

The rest of the section is devoted to a formal proof of \Cref{lem:main-recourse}.
We start by bounding the recourse incurred by the algorithm after each operation.

\medskip
\noindent
\textbf{Adversarial Insertion/Deletion.}
For adversarial insertion, \Cref{alg:insertion} can insert at most one set into our solution $\calC^F + \calC^B$. This incurs at most one recourse.

For adversarial deletions of an element $e$, \Cref{alg:deletion} may remove sets from $\calC^F$ or $\calC^B$ whose coverages contain $e$.
By \Cref{claim:disjoint-back} and \Cref{claim:disjoint-fore}, there is at most one set in $\calC^F$ and one set in $\calC^B$ such that $e$ belongs to the coverage of those sets. So, at most one potential set $s \in \calC^F$ and one potential set $s \in \calC^B$ can be removed, and the recourse is at most two.

\medskip
\noindent
\textbf{Critical Operations.}
Each scanned element $e$ in the preprocessing phase of a thread $T_k$ either becomes frozen or remains unfrozen.
If it becomes frozen, there is already a unique set $s$ in the upper-level background solution: either chosen by catch-up greedy in the rebuild of an upper-level thread, or a singleton set $s$ directly added to $\calC^B$ after handling the adversarial insertion.
So, this freezing procedure does not insert any new set into $\calC^B$.
Moreover, after this freezing, at most one set $s \in \calC^F$ satisfying $e \in \cov^F(s)$ can be removed from $\calC^F$.
The recourse is then bounded by $1$.

During the rebuild phase, if the frozen element $e$ is the first frozen element in $\cov^B_k(s)$ for the selected set $s \in \calC^B_k$, it means that we have just inserted $s$ into $\calC^B$. 
Similarly, we have at most one deletion from $\calC^F$.
So, the recourse is bounded by $2$.

\medskip
\noindent
\textbf{Activation/Termination.}
Activating a thread does not incur any recourse.
Terminating a thread also does not incur any recourse, because the output of our algorithm is $\calC^F + \calC^B$ at any time and terminating while terminating $T_k$, we just move some sets from $\calC^B$ to $\calC^F$.

\medskip
\noindent
\textbf{Final Recourse.}
According to the description of the algorithm, any time step is partitioned into at most $\sigma + O(L) = O(L^2/\varepsilon)$ time units.
The additional $O(L)$ term comes from the last step of \Cref{alg:update} that terminates at most $O(L)$ threads that are in their tails.
In each time unit, we perform at most $20/\varepsilon = O(1/\varepsilon)$ critical operations, including both preprocessing and rebuild phases.
Each critical operation incurs at most $O(1)$ recourse according to the above analysis.
As a result, the total worst-case recourse incurred by the algorithm at each time step is bounded by
$$ O((L^2/\varepsilon) \cdot (1/\varepsilon)) = O(\log_{1+\varepsilon}^2 n /\varepsilon^2) = O(\log^2 n / \varepsilon^4). $$
This concludes proof of \Cref{lem:main-recourse}.

\section{A Key Lemma: Bounding the Length of Threads}\label{sec:key-lemma}

In this section, we provide \Cref{lem:key2} that bounds the length of threads.
This lemma is significant while analyzing the approximation ratio of the foreground and background solution.
Intuitively, while the adversary inserts/deletes elements, the solutions maintained by the algorithm can violate tidiness in \Cref{inv:level}.
This lemma ensures that the solution is updated frequently so that tidiness can be recovered before the solution becomes too dirty.

\begin{lemma}[Remaining Length of a Running Thread]\label{lem:key2}
    Suppose that a thread $T_r$ is running at time unit $t$, either suspended or active.
    Then, $T_r$ terminates before time unit 
    \begin{equation*}
    t + 100L^2\left( \bigl|(\unfrz_r^B)^t\bigr| + \frac{1}{\varepsilon}\right).
    \end{equation*}
    Moreover, if $T_r$ is active at $t$, it terminates no later than time unit $t + 200L^2\bigl|(\unfrz_r^B)^t\bigr|$.
\end{lemma}

The rest of this section is devoted to proving \Cref{lem:key2}.
Throughout the proof, we use $t$ to denote the time unit $t$ at the statement of \Cref{lem:key2}, and denote by $t_\text{end}$ the time unit at which $T_r$ terminates.\footnote{Since it is not trivial that $T_r$ terminates, we also consider the possibility that $t_\text{end} = \infty$.
But, we will bound $t_\text{end} - t$, that proves $T_r$ will terminate and $t_\text{end} = \infty$ can not happen. More precisely, the analysis in this section works for any time $t_{\text{end}}$ that the thread $T_r$ is still running at $t_\text{end}$. We do not use the property that $T_r$ will terminate at $t_\text{end}$.}

\subsection{Bounding Growth of Domain Sizes}

For two time units $t_1 \leq t_2$, let $\ADV[t_1, t_2]$ denote the multiset of adversarial insertions and deletions that happen after time unit $t_1$ and no later than time unit $t_2$.
If the same element $e$ is updated by the adversary many times, we include it multiple times in $\ADV[t_1, t_2]$.
The function $\ADV[\cdot,\cdot]$ satisfies $|\ADV[t_1, t_3]| = |\ADV[t_1, t_2]| + |\ADV[t_2, t_3]|$ for each $t_1 \leq t_2 \leq t_3$.
As long as the thread pool remains nonempty during the interval $[t_1, t_2]$, the algorithm performs at least $\sigma$ time units between two consecutive adversarial updates.
Hence, 
\begin{equation}
    |\ADV[t_1, t_2]|
    \le
    \left\lceil\frac{t_2-t_1}{\sigma}\right\rceil
    \le
    \frac{t_2-t_1}{\sigma}+1.
    \label{eq:adv-speed}
\end{equation}

\begin{observation}\label{claim:size-act-pas}
    If during time units $[t^\old, t^\new]$ no thread $T_i$ is terminated for $i \geq k$, then, we have 
    \begin{align*}
        \left||(\act^F_{\leq k})^{t^\new}| - |(\act^F_{\leq k})^{t^\old}|\right| &\leq |\ADV[t^{\mathrm{old}},t^{\mathrm{new}}]| \\
        |(\pas^F_{\leq k})^{t^\new}| - |(\pas^F_{\leq k})^{t^\old}| &\leq |\ADV[t^{\mathrm{old}},t^{\mathrm{new}}]| \\
        |(U^F_{\leq k})^{t^\new}| - |(U^F_{\leq k})^{t^\old}| &\leq |\ADV[t^{\mathrm{old}},t^{\mathrm{new}}]|
    \end{align*}
    Note that the inequalities for $\pas^F_{\leq k}$ and $U^F_{\leq k}$ are one-sided while the inequality for $\act^F_{\leq k}$ is two-sided.
    Moreover, if a thread $T_j$ is suspended during these time units $[t^\old, t^\new]$, we have
    $$ \left||(\unfrz^B_{j})^{t^\new}| - |(\unfrz^B_{j})^{t^\old}|\right| \leq |\ADV[t^{\mathrm{old}},t^{\mathrm{new}}]|. $$
\end{observation}

\begin{proof}
The foreground level and passive level of elements can only change because of termination of a thread and adversarial updates.
\begin{enumerate}
    \item By assumption, no thread with index at least $k$ terminates during the interval.
    When a thread $T_i$ with $i<k$ terminates, \Cref{claim-Tk-not-change-UFj} shows that $|\act^F_{\leq k}|$ does not change and $|\pas^F_{\leq k}|$ can only decrease. 
    Consequently, $|U^F_{\leq k}| = |\act^F_{\leq k}| + |\pas^F_{\leq k}|$ can only decrease.

    \item 
    Each adversarial insertion or deletion can change each quantity $|\act^F_{\leq k}|, |\pas^F_{\leq k}|$, and $|U^F_{\leq k}|$ by at most one.
    So, the overall difference caused by adversarial updates is at most $|\ADV[t^{\mathrm{old}},t^{\mathrm{new}}]|$.
\end{enumerate}
The first part of the observation follows.

For the second part, we note that $T_j$ does not perform any critical operation while it is suspended, and lower-level threads cannot change $\unfrz^B_j$.
An adversarial update can change quantity $|\unfrz_j^B|$ by at most one.
Therefore, the size of $\unfrz_j^B$ can change by at most $|\ADV[t^{\mathrm{old}},t^{\mathrm{new}}]|$.
\end{proof}

\subsection{A Certificate at the Start of Each Thread}

\begin{claim}\label{claim:activation-certificate}
    When a thread $T_i$ is activated, we have that $|\pas^F_{\leq i}| \geq (\varepsilon/2) \cdot |\unfrz^B_{i}|$.
\end{claim}

\begin{proof}
    According to the activation criteria of $T_i$, we have two cases: either the entire foreground level $i$ becomes $\varepsilon$-dirty, or the unfrozen part of foreground level $i$ becomes $\varepsilon$-dirty.
    
    In the first case, we have $|\pas^F_{\leq i}| \geq \varepsilon \cdot |\act^F_{\leq i}|$.
    Since $U^F_{\leq i} = \act^F_{\leq i} \cup \pas^F_{\leq i}$, we have that
    $$ |U^F_{\leq i}| = |\act^F_{\leq i}| + |\pas^F_{\leq i}| \leq (1/\varepsilon) \cdot |\pas^F_{\leq i}| + |\pas^F_{\leq i}| \leq (2/\varepsilon) \cdot |\pas^F_{\leq i}|.$$
    This concludes
    $$ |\pas^F_{\leq i}| \geq (\varepsilon/2) \cdot |U^F_{\leq i}| \geq (\varepsilon/2) \cdot|U^B_i| \geq (\varepsilon/2) \cdot|\unfrz_i^B|. $$
    The second and third inequalities follow from the initialization of the sets $U^B_i$ and $\unfrz^B_i$ at the time of activating $T_i$.

    In the second case, $T_i$ has a parent thread $T_j$, and $|\pas^F_{\leq i} \cap \unfrz^B_{j}| > \varepsilon \cdot |\act^F_{\leq i} \cap \unfrz^B_{j}|$.
    Hence,
    \begin{align*}
        |U^F_{\leq i} \cap \unfrz^B_j| &= |\act^F_{\leq i} \cap \unfrz^B_j| + |\pas^F_{\leq i} \cap \unfrz^B_j| \\
        &\leq (1/\varepsilon) \cdot |\pas^F_{\leq i} \cap \unfrz^B_j| + |\pas^F_{\leq i} \cap \unfrz^B_j| \\
        &\leq (2/\varepsilon) \cdot |\pas^F_{\leq i} \cap \unfrz^B_j|.
    \end{align*}
    So,
    $$ |\pas^F_{\leq i}| \geq |\pas^F_{\leq i} \cap \unfrz^B_j| \geq (\varepsilon/2) \cdot |U^F_{\leq i} \cap \unfrz^B_j| \geq (\varepsilon/2) \cdot |\unfrz^B_{i}|. $$
    The last inequality follows from the definition of $ \unfrz^B_i = U^B_{i} \gets \alive^F_{\leq {i}} \cap \unfrz^B_j$ at the time of activating $T_i$.
\end{proof}

\subsection{Contribution of Elements to Activating Threads}\label{sec:e-block}

Recall from \Cref{alg:add-new-threads} that activating a new thread is caused by growth of passive elements in corresponding domains.
In this section, we bound the contribution of an element $e$ to the size of passive domains, which is useful in bounding the activation of lower thread $T_i, i < r$.

We start by specifying the relevant time intervals called \textbf{$e$-blocks}.
For any element $e$, we refer to the period starting immediately after the insertion of $e$ until immediately before the deletion of $e$ as an W$e$-block.
Moreover, we refer to the period starting immediately after deletion of $e$ until the time that $e$ is completely removed from all objects of our algorithm as an $e$-block as well.
If the end point of these $e$-blocks does not exist, we define it as $\infty$.
Recall that when an element $e$ is deleted and re-inserted by the adversary, we consider the new insertion of $e$ as a new version of this element and that does not conflict with the previous version of $e$.

We further restrict each $e$-block to the period from $t$ to $t_\mathrm{end}$.
In other words, if the first $e$-block hitting $[t, t_\text{end}]$ starts before $t$, we redefine its starting time unit as $t$; if the last $e$-block hitting $[t, t_\text{end}]$ ends after $t_\text{end}$, we redefine its end time unit as $t_\text{end}$.
(If an $e$-block is disjoint from $[t, t_\text{end}]$, then its restricted $e$-block is empty.)
From this point onward in this section, when we refer to an $e$-block, we consider its restricted version that belongs to $[t, t_\mathrm{end}]$.

The following claims bound the contribution of an element $e$ in activating different threads $T_i$ for a fixed index $i \in [0, r-1]$ throughout any $e$-block.

\begin{claim}\label{claim:increase-passive}
    Consider an $e$-block and a thread $T_k$ that was activated and terminated during the $e$-block.
    Then immediately after terminating $T_k$, either $e$ is removed from the foreground, or it remains in the foreground and satisfies $\pell^F_{\text{after}}(e) \geq \max\{ \pell^F_{\text{before}}(e), k+1\}$, where $\pell^F_{\text{before}}(e)$ and $\pell^F_{\text{after}}(e)$ are the foreground passive level of $e$ just before and just after terminating $T_k$, respectively.
\end{claim}

\begin{proof}
    If $\ell^F(e) \geq k+1$ when $T_k$ is activated, then $e$ is not touched by $T_k$ and all descendant threads below $T_k$.
    Moreover, $\pell^F(e) \geq \ell^F(e) \geq k+1$, so the claim follows.

    Now, assume $\ell^F(e) \leq k$ at activation. We now have the following three cases.
    \begin{enumerate}
        \item 
        If $e \in \supp^B_k$ when $T_k$ terminates, then step 1 of terminating $T_k$ will update the foreground passive level of $e$ by $\pell^F_{\text{after}}(e) \gets \max\{\pell^F_{\text{before}}(e), k+1\}$ exactly as desired.

        \item 
        If $e \in U^B_k \setminus \supp^B_k$ when $T_k$ terminates, step 2 of terminating $T_k$ copies $\pell^B_k(e)$ into the foreground.
        $e$ is not updated by the adversary during the lifetime of $T_k$, and hence $\pell^F_\text{after}(e) = \pell^B_k(e) \geq k+1$ at preprocessing.
        If $\pell^F_\text{before}(e) > \pell^B_k(e)$, \Cref{obs:passive-threshold} (applied for $j = \pell^B_k(e)$) concludes $\pell^B_k(e) > j = \pell^B_k(e)$ that is a contradiction.
        So, $\pell^F_\text{before}(e) \leq \pell^B_k(e) = \pell^F_\text{after}(e)$.

        \item 
        Finally, if $e \notin U^B_k \cup \supp^B_k$, \Cref{obs:alive-sub-U+frozen} concludes that $e$ is not alive.
        So, either $e$ was already removed from the foreground, or will be removed by step 2 of terminating $T_k$.
    \end{enumerate}
    In all cases above, the desired statement holds.
\end{proof}

\begin{corollary}\label{cor:no-outside-to-inside}
    Consider an $e$-block and a threshold $i \in [0, L]$.
    If a thread $T_k$ is activated and terminated inside the $e$-block, its termination can not move $e$ from outside $\pas^F_{\leq i}$ into $\pas^F_{\leq i}$.
\end{corollary}

\begin{proof}
    If $i \geq k+1$, then \Cref{claim-Tk-not-change-UFj} concludes that termination of $T_k$ can only decrease $\pas^F_{\leq i}$.
    If $i \leq k$, \Cref{claim:increase-passive} concludes that either $e$ is removed from the foreground, or its passive level is at least $k+1 > i$ after the termination.
    So, it can not enter $\pas^F_{\leq i}$.
\end{proof}

\begin{claim}\label{clm:passive-clearing}
Fix an index $i \in [0, r-1]$ and an $e$-block.
Assume that there are $s$ many threads $T_{j_1}, T_{j_2}, \ldots, T_{j_s}$ running at the beginning of this $e$-block for $0 \leq j_1 < j_2 < \cdots < j_s = r$. (Recall that $T_r$ is running throughout $[t,t_\text{end}]$. We ignore running threads above $T_r$ in this argument.)
Then, throughout this $e$-block, there are at most $s+1$ different threads $T_i$ (with the fixed index $i$) such that $e \in \pas^F_{\leq i}$ at the time of activating $T_i$.
\end{claim}

\begin{proof}
According to the definition, $e \in \pas^F_{\leq i}$ iff $\pell^F(e) \leq i$.
During an $e$-block, the foreground passive level of $e$ can change only when a thread is terminated.
According to \Cref{cor:no-outside-to-inside}, during this $e$-block, the only threads that can bring $e$ from outside $\pas^F_{\leq i}$ into $\pas^F_{\leq i}$ after their termination are $T_{j_1}, T_{j_2},\ldots, T_{j_{s-1}}$.

Consider any thread $T_i$ such that $T_i$ is activated during the $e$-block, and $e \in \pas^F_{\leq i}$ at the activation of $T_i$.
Then, when $T_i$ terminates, $e$ will exit $\pas^F_{\leq i}$ according to \Cref{claim:increase-passive}.

Hence, there are at most $(s-1) + 1 + 1 = s + 1$ many threads $T_i$ in this $e$-block seeing $e \in \pas^F_{\leq i}$ at the time of activation.
The two extra terms account for the potential initial membership $e \in \pas^F_{\leq i}$ at the beginning of the $e$-block and a possible $T_i$ already running when the block begins.
\end{proof}

\subsection{Bounding Time Units at Which a Thread Is Active}

For any thread $T_i$ and time unit $t'$ during its execution, let $\len^{\text{active}}_{t' \to \mathrm{end}}(T_i)$ denote the number of time units after $t'$ during which $T_i$ itself is active.
Time units spent on lower threads are not included.
If $t'$ is the time that $T_i$ is activated, or $t'=t$ when $T_i$ was already running at $t$, we omit the subscript $t' \to \text{end}$ and write $\len^{\text{active}}(T_i)$.
In other words, $\len^{\text{active}}(T_i)$ denotes the number of time units throughout $[t,t_\text{end}]$ that $T_i$ is active.

\begin{claim}\label{eq:one-thread}
    Consider a thread $T_i$ and a time unit $t'$ during its execution.
    If $t_{\mathrm{end}}(T_i)$ denote the time at which this particular thread terminates, then we have
    \begin{equation*}
        \len^{\text{active}}_{t'\to\mathrm{end}}(T_i)
        \le
        2\left(
            |(\unfrz_i^B)^{t'}|
            +|\ADV[{t'},t_{\mathrm{end}}(T_i)]|
        \right).
    \end{equation*}
\end{claim}

\begin{proof}
    At time unit ${t'}$, there are $|(\unfrz_i^B)^{t'}|$ unfrozen elements in the
    buffer of $T_i$. 
    Each such element requires at most two critical operations: one preprocessing scan (that might freeze it), and one freezing operation during the rebuild phase (if it was not frozen during the preprocessing).
    Every element inserted after ${t'}$ can similarly create at most two additional operations for $T_i$.
    There are at most $|\ADV[{t'},t_{\mathrm{end}}(T_i)]|$ such insertions.
    Deletions only decrease the remaining work.
    Therefore the number of time units during which $T_i$ itself is active is bounded by $2\left(|(\unfrz_i^B)^{t'}|+|\ADV[{t'},t_{\mathrm{end}}(T_i)]|\right)$.
    Completing the tail of a thread in one time unit can only decrease this quantity.
\end{proof}

\begin{corollary}\label{cor:bound-one-Ti}
    Consider a thread $T_i$ for some $i \in [0, r]$.
    We have that
    \begin{align*}
    \Len^{\text{active}}(T_i)
    &\leq 2(\bigl|(\unfrz_r^B)^t\bigr| + |\ADV[t,t_{\text{end}}]|).
\end{align*}
\end{corollary}

\begin{proof}
Let $t'$ be the time that $T_i$ is activated, or $t' = t$ if $T_i$ was already running at $t$.
According to \Cref{eq:nested-unfrozen} (both $T_i$ and $T_k$ are running at time $t'$) and the fact that the unfrozen set of $T_k$ can grow only when the adversary inserts an element, we have that
$ \bigl|(\unfrz_i^B)^{t'}\bigr| \le \bigl|(\unfrz_r^B)^{t'}\bigr| \le \bigl|(\unfrz_r^B)^t\bigr| + |\ADV[t,t']|$.
Assume that $T_i$ terminates at $t_{i,\text{end}} \leq t_\text{end}$.
Applying \Cref{eq:one-thread} on $T_i$ at time $t'$, and using $t_{i,\text{end}} \leq t_{\mathrm{end}}$ and the definition of $\ADV[\cdot, \cdot]$, we obtain
\begin{align*}
    \Len^{\text{active}}(T_i)
    &\leq
    2\left(
        \bigl|(\unfrz_i^B)^{t'}\bigr|
        +|\ADV[t',t_{i,\text{end}}]|
    \right) \\
    &\leq
    2\left(
        \bigl|(\unfrz_r^B)^t\bigr| + |\ADV[t,t']| + |\ADV[t',t_{\text{end}}]|
    \right) \\
    &\leq 2(\bigl|(\unfrz_r^B)^t\bigr| + |\ADV[t,t_{\text{end}}]|).
\end{align*}
\end{proof}

\subsection{Sensitive vs Non-Sensitive Threads}

For any time unit $t' \in [t, t_\text{end}]$, define $I(t')$ to be the set of elements $e$ such that $e$ has not gone through any adversarial updates throughout $[t, t']$.
In other words, the initial $e$-block in $[t, t_\text{end}]$ contains $[t,t']$.
If a thread $T_i$ is activated at $t' \in [t, t_\text{end}]$, we refer to $T_i$ as \textit{sensitive} if $I(t') \cap (\pas^F_{\leq i})^{t'} \neq \emptyset$.
If a thread $T_i$ is already running at $t$, we also call this thread sensitive.

Intuitively, a thread $T_i$ is sensitive if an element $e$ outside of $\ADV[t,t_\text{end}]$ has contributed to its activation and we can not easily charge the length of $T_i$ to $\ADV[t, t_\text{end}]$.

We bound the total active length of sensitive and non-sensitive threads of a fixed level $i$ separately.
We bound the length of sensitive threads by bounding the number of such threads and using \Cref{eq:one-thread} on each of them.
For non-sensitive threads, we charge their active length to $\ADV[t,t_\text{end}]$.

\subsection{Bounding the Length of Sensitive Threads at a Fixed Level $i$}

Throughout this section, we fix an index $i \in [0, r]$.
When we refer to some thread $T_i$, it will specifically refer to this fixed value of $i$.

\medskip
\noindent
\textbf{Bounding the Number of Sensitive Threads.}
First, we bound the total number of sensitive threads $T_i$ at level $i$ by $O(L)$.
The intuitive reason is that if a thread $T_i$ is activated and terminated, it will clean problematic elements $e \in \ADV[t,t_\text{end}]$.
If another thread $T_i$ is activated later and the same problematic element $e$ contributes to activation of $T_i$, i.e., $e \in \pas^F_{\leq i}$, then the passive level of $e$ must have dropped to $\leq i$.
Since we are within the initial $e$-block, this can happen only when one of the initially running thread $T_j$ at $t$ is terminated that can reduce the passive level of $e$; there are at most $r$ such threads.
We formalize this explanation below.

Let $R^t_{\leq r}$ be the set of running threads $T_j$ only for indices $j \in [0, r]$ at $t$.
We have $s: = |R^t_{\leq r}| \leq r+1 \leq L+1$.
Fix an element $e$.
\Cref{cor:no-outside-to-inside} shows that during this $e$-block, a membership $e \in \pas^F_{\leq i}$ can be an initial membership at $t$, or can be caused by termination of one of the threads in $R^t_{\leq k}$.
Now, assume that $t_1, \ldots, t_{s}$ are the times of terminating threads in $R^t_{\leq r}$ in chronological order and let $t_0 = t$.
We have $t = t_0 \leq t_1 \leq \cdots \leq t_s=t_\text{end}$.
For convenience, we use the interval $[t_q,t_{q+1}]$ for each $q \in [0, s-1]$ that starts immediately after terminating the lower-level thread and ends immediately before terminating the upper-level thread.

\begin{claim}\label{claim:only-first-is-sensitive}
    Between any two consecutive times $t_0, \ldots, t_s$, there is at most one thread $T_i$ that is sensitive.
    Moreover, the very first thread $T_i$ (if it exists) activated in $[t_q,t_{q+1}]$ can be sensitive, and other threads of the same index $i$ activated during $[t_q, t_{q+1}]$ are non-sensitive.
    Consequently, the number of sensitive threads $T_i$ throughout $[t,t_\text{end}]$ is at most $L+2$.
\end{claim}

\begin{proof}
    If there is no thread $T_i$ that is activated during $[t_q, t_{q+1}]$, the claim holds for this time interval.
    Otherwise, the first thread $T_i$ activated during $[t_q,t_{q+1}]$ denoted by $T_i^{(1)}$ can be either sensitive or non-sensitive.
    We only need to show that the rest of the threads $T_i$ of the same index $i$ activated during $[t_q,t_{q+1}]$ are non-sensitive.
    Assume that $T_i^{(1)}$ is activated at $t'$.
    According to \Cref{claim:increase-passive}, for any element $e \in (\pas^F_{\leq i})^{t'} \cap I(t')$, we have:
    \begin{enumerate}
        \item if $e$ is not updated by the adversary while $T_i^{(1)}$ is running, then $e$ will receive a foreground passive level of at least $i+1$ when $T_i^{(1)}$ terminates, and therefore leaves $\pas^F_{\leq i}$.
        Before $t_{q+1}$, $e$ can not return to $\pas^F_{\leq i}$ according to \Cref{cor:no-outside-to-inside}.

        \item if $e$ is updated by the adversary, then $e$ can not make any of the further threads $T_i$ sensitive.
    \end{enumerate}
    As a result, after the termination of $T_{i}^{(1)}$ and before $t_{q+1}$, no element $e$ can make any of the further threads $T_i$ sensitive during $[t_q,t_{q+1}]$.
    Finally, there are at most $s+1 \leq L+2$ sensitive threads $T_i$ throughout $[t,t_\text{end}]$.
\end{proof}

\medskip
\noindent
\textbf{Bounding the Total Active Work of Sensitive Threads at Level $i$.}
Now, we are ready to bound the total time units spent on sensitive threads $T_i$ of a fixed level $i$ in the following.
Let $\mathrm{Sen}_i[t,t_\text{end}]$ be the set of all sensitive threads $T_i$ throughout $[t,t_\text{end}]$.

\begin{claim}\label{calim:bound-sensitive}
    We have that
    $$ \sum_{T_i \in \text{Sen}_i[t,t_\text{end}]} \Len^{\text{active}}(T_i)
    \leq 6L(\bigl|(\unfrz_k^B)^t\bigr| + |\ADV[t,t_{\text{end}}]|). $$
\end{claim}

\begin{proof}
For every $T_i \in \mathrm{Sen}_i[t,t_\text{end}] $, according to \Cref{cor:bound-one-Ti}, we have
$$ \Len^{\text{active}}(T_i) \leq 2(\bigl|(\unfrz_k^B)^t\bigr| + |\ADV[t,t_{\text{end}}]|). $$
The claim follows since $|\mathrm{Sen}_i[t,t_\text{end}]| \leq L+2 \leq 3L$ according to \Cref{claim:only-first-is-sensitive}.
\end{proof}

\subsection{Bounding the Length of Non-Sensitive Threads at a Fixed Level $i$}

We bound the total work performed by non-sensitive threads $T_i$ at each fixed level $i \in [0,r]$ during $[t,t_{\mathrm{end}}]$.
Let $\text{Non-Sen}_i[t,t_\text{end}]$ be the set of all non-sensitive threads $T_i$ throughout $[t,t_\text{end}]$.
For each $T_i \in \text{Non-Sen}_i[t,t_\text{end}]$, denote by $t_{\text{start}}(T_i)$ and $t_\text{end}(T_i)$ the time of activating and terminating $T_i$, respectively.

\begin{claim}\label{eq:pass-sum}
We have
    \begin{equation*}
    \sum_{T_i \in \text{Non-Sen}_i[t,t_\text{end}]}|(\pas^F_{\le i})^{t_\text{start}(T_i)}|
    \leq (r+2) \cdot |\ADV[t,t_{\text{end}}]|.
    \end{equation*}
\end{claim}

\begin{proof}
    This claim is trivial for $i=r$ since there is only one thread $T_r$ running throughout $[t,t_\text{end}]$ and it must be sensitive.
    Now, assume $i \in [0, r-1]$.
    Consider an element $e \in (\pas^F_{\le i})^{t_\text{start}(T_i)}$ for some $T_i \in \text{Non-Sen}_i[t,t_\text{end}]$, and the unique $e$-block to which $t_\text{start}(T_i)$ belongs.
    This $e$-block can not start at $t$, i.e., its beginning must be an adversarial update on $e$ because we assumed $T_i$ is a non-sensitive thread.
    As a result, each element $e \in (\pas^F_{\le i})^{t_\text{start}(T_i)}$ for some $T_i \in \text{Non-Sen}_i[t,t_\text{end}]$ identifies a unique $e$-block that starts at a unique $e \in \ADV[t,t_\text{end}]$ after $t$.
    We charge the element $e \in (\pas^F_{\le i})^{t_\text{start}(T_i)}$ to this unique adversarial update $e \in \ADV[t,t_\text{end}]$.
    According to \Cref{clm:passive-clearing}, each adversarial update in $\ADV[t,t_\text{end}]$ can belong to at most $r+2$ many different $(\pas^F_{\le i})^{t_\text{start}(T_i)}$.
    This charging argument completes the proof.
\end{proof}

\begin{claim}\label{claim:bound-T2-Ta}
    We have
    $$ \sum_{T_i \in \text{Non-Sen}_i[t,t_\text{end}]}
    \len^{\text{active}}(T_i) \leq \frac{15L}{\varepsilon}|\ADV[t,t_{\text{end}}]|. $$
\end{claim}

\begin{proof}
Similar to the proof of \Cref{eq:pass-sum} above, the claim is trivial for $i=r$ since there is no non-sensitive thread $T_r$.
Now, assume $i \in [0, r-1]$.
We have
\begin{align*}
    \sum_{T_i \in \text{Non-Sen}_i[t,t_\text{end}]}
    \len^{\text{active}}(T_i)
    &\leq
    \sum_{T_i \in \text{Non-Sen}_i[t,t_\text{end}]} 2\left(|(\unfrz_i^B)^{t_{\text{start}}(T_i)}| + |\ADV[{t_{\text{start}}(T_i)},{t_{\text{end}}(T_i)}]| \right) \\
    &\leq \sum_{T_i \in \text{Non-Sen}_i[t,t_\text{end}]}
    2\left(\frac{2}{\varepsilon}|(\pas_{\leq i}^F)^{t_{\text{start}}(T_i)}| + |\ADV[{t_{\text{start}}(T_i)},{t_{\text{end}}(T_i)}]|
    \right) \\
    &\leq
    2\left(\frac{2(r+2)}{\varepsilon}|\ADV[t,t_{\text{end}}]|+|\ADV[t,t_{\text{end}}]|\right) \\
    &\le
    \frac{15L}{\varepsilon}|\ADV[t,t_{\text{end}}]|.
\end{align*}
The first inequality follows from applying \Cref{eq:one-thread} to each $T_i \in \text{Non-Sen}_i[t,t_\text{end}]$.
The second inequality follows from \Cref{claim:activation-certificate}.
The third inequality follows from \Cref{eq:pass-sum} and the fact that $[{t_{\text{start}}(T_i)},{t_{\text{end}}(T_i)}]$ are disjoint among different threads with the same index $i$.
\end{proof}

\subsection{Concluding the Proof of \Cref{lem:key2}}

We now combine the above bounds for sensitive threads and non-sensitive threads of a fixed index $i$.

\begin{claim}\label{claim:total-bound-Ti}
    For each index $i \in [0, r]$, the total number of time units at which a thread $T_i$ is active throughout $[t,t_\text{end}]$ is bounded by $25L\left(\bigl|(\unfrz_r^B)^t\bigr| + \frac{1}{\varepsilon}|\ADV[t,t_{\text{end}}]|\right)$.
\end{claim}

\begin{proof}
    Every thread $T_i$ throughout $[t,t_\text{end}]$ is either sensitive or non-sensitive. 
    The claim now follows from summing up the bounds for sensitive and non-sensitive threads as in Claims \ref{calim:bound-sensitive} and \ref{claim:bound-T2-Ta};
    $$ 6L(\bigl|(\unfrz_r^B)^t\bigr| + |\ADV[t,t_{\text{end}}]|) + \frac{15L}{\varepsilon}|\ADV[t,t_{\text{end}}]| \leq 25L\left(\bigl|(\unfrz_r^B)^t\bigr| + \frac{1}{\varepsilon}|\ADV[t,t_{\text{end}}]|\right). \qedhere$$
\end{proof}

Throughout $[t, t_\text{end}]$, every active thread has an index in $[0,r]$.
Moreover, every time unit in $[t,t_{\mathrm{end}}]$ is spent on exactly one active thread.
Using \Cref{claim:total-bound-Ti} over all indices $i \in [0,r]$ gives
\begin{equation}
    t_\text{end} - t
    \leq
    25L(L+1)\left( \bigl|(\unfrz_r^B)^t\bigr|+\frac{1}{\varepsilon}|\ADV[t,t_{\text{end}}]| \right).
    \label{eq:suspended-total-corrected}
\end{equation}
The thread pool remains nonempty throughout $[t,t_{\mathrm{end}}]$.
Hence, \Cref{eq:adv-speed} gives $|\ADV[t,t_{\text{end}}]| \leq (t_\text{end} - t)/\sigma + 1$.
Substituting this bound into \Cref{eq:suspended-total-corrected}, we have
\begin{equation*}
    t_\text{end} - t
    \le
    25L(L+1)\bigl|(\unfrz_r^B)^t\bigr|
    +\frac{25L(L+1)}{\varepsilon\sigma}(t_\text{end} - t)
    +\frac{25L(L+1)}{\varepsilon}.
    \label{eq:suspended-absorb-corrected}
\end{equation*}
Since $\sigma = c_\sigma L^2/\varepsilon$ for $c_\sigma = 1000$, the coefficient of $(t_\text{end} - t)$ is bounded by $ \frac{25L(L+1)}{\varepsilon\sigma} \leq \frac{1}{2}$.
It follows from the above equation that
\begin{equation*}
    t_\text{end} - t
    \leq 100L^2\left( \bigl|(\unfrz_r^B)^t\bigr| + \frac{1}{\varepsilon}\right).
\end{equation*}
This completes the proof of the first part of the lemma.
For the second part, assume that $T_r$ is active at $t$.
If $\bigl|(\unfrz_r^B)^t\bigr| > 10/\varepsilon$, then $t_\text{end} - t < 200L^2\bigl|(\unfrz_r^B)^t\bigr|$.
If $1 \leq \bigl|(\unfrz_r^B)^t\bigr| \leq 10/\varepsilon$, then $T_r$ is active and in its tail, consequently, it terminates within one time unit.
Finally, if $\bigl|(\unfrz_r^B)^t\bigr|=0$, the thread terminates immediately.
This completes the proof of the second part of lemma.

\section{Approximation Ratio of the Foreground Solution}\label{sec:approximation-foreground}

In this section, we bound the cost of the foreground sets in $\calC^F$ by \Cref{full:lem:approx-fore}.
As the main goal of the algorithm is to keep a hierarchical partial covering $(\ell^F,\pell^F,\calC^F,\cov^F)$ of $U^F$ that satisfies \Cref{inv:level}, we show that this indeed happens.
Hence, the cost of the sets in $\calC^F$ will be bounded according to \Cref{lem:inv->approx}.
In \Cref{sec:proof-pro1-fore,sec:stability-fore,sec:tidy-fore,sec:proof-pro4-fore}, we show Properties \ref{prop1} to \ref{prop4} of \Cref{inv:level} respectively.
For Property \ref{prop2}, we show strong stability.
This completes the analysis of the approximation ratio of the foreground solution.

\begin{lemma}\label{full:lem:approx-fore}
    At the end of any time unit $t$, the cost of sets in $\calC^F$ is bounded by an $O(\log n)$ approximation of the cost of the minimum weighted set-cover on the alive elements at $t$.
    In particular, this bound holds at the end of processing every adversarial update.
\end{lemma}

\medskip
\noindent
\textbf{Notation.}
Throughout this section, when we talk about the termination of a thread $T_k$, we use superscripts $+$ and $-$ to denote the status of the objects immediately after and immediately before terminating $T_k$, respectively.

For each thread $T_k$, we use $\switch^B_k := ((U^B_k)^- \setminus (\supp^B_k)^-) \cap (U^F_{\leq k})^-$ immediately before terminating $T_k$.
Elements of $\switch^B_k$ are precisely the elements for which we copy their level $\ell^B_k$ and passive levels $\pell^B_k$ into the foreground according to step 2 of terminating $T_k$.
For each $i \in [0, k]$, we denote by $(\switch^B_k)_{\leq i}^\text{active}$, $(\switch^B_k)_{\leq i}^\text{passive}$, and $(\switch^B_k)_{\leq i}$ the elements in $\switch^B_k$ that are $i$-active, $i$-passive, and have level at most $i$ w.r.t.~$(\ell^B_k,\pell^B_k)$, respectively.

Since step 1 increases the foreground level of elements in $\supp^B_k$ to $k+1$, and step 2 removes elements of $U^F_{\leq k} \setminus (U^B_k \cup \supp^B_k)$ from the foreground, we have $(U^F_{\leq i})^+ = (\switch^B_k)_{\leq i}$ for each $i \in [0, k]$.
Consequently, $(\act^F_{\leq i})^+ = (\switch^B_k)_{\leq i}^\text{active}$ and $(\pas^F_{\leq i})^+ = (\switch^B_k)_{\leq i}^\text{passive}$.

\subsection{Property \ref{prop1} of \Cref{inv:level} for the Foreground Solution (Level Consistency)}\label{sec:proof-pro1-fore}

In this section, we show Property \ref{prop1} of \cref{inv:level} for $(U^F, \ell^F, \pell^F, \calC^F, \cov^F)$.

The foreground levels and passive levels are updated after either an adversarial update or termination of a thread.
We show that in both of these scenarios, Property \ref{prop1} continues to hold.

\medskip
\noindent
\textbf{Adversarial Updates.}
After each adversarial insertion/deletion of element $e$, the algorithm assigns $\pell^F(e) \gets \ell^F(e)$, and property \ref{prop1} remains satisfied for the foreground solution.

\medskip
\noindent
\textbf{Terminating $T_k$.}
If an element $e \in \supp^B_k$ is handled by step 1 of terminating $T_k$, our algorithm defines $(\ell^F(e))^+ \gets k+1$ and $(\pell^F(e))^+ \gets  \max\{(\pell^F(e))^-, k+1\}$.
Hence, $(\ell^F(e))^+ \leq (\pell^F(e))^+$ still holds.
For deleted elements, by induction, we have $(\pell^F(e))^- = (\ell^F(e))^-$.
Moreover, \Cref{obs:frozen-sub-supp} concludes that $(\ell^F(e))^- \leq k$.
As a result, $\max\{(\pell^F(e))^-, k+1\} = k+1$, and we have $(\pell^F(e))^+ = (\ell^F(e))^+ = k+1$.
Elements $e$ handled by step 2 are either removed from the foreground, or their buffer level and passive level are switched to the foreground, i.e., $(\ell^F(e))^+ \gets \ell^B_k(e)$ and $(\pell^F(e))^+ \gets \pell^B_k(e)$.
It remains to show the following.

\begin{observation}
    Immediately before terminating $T_k$, for each element $e \in U^B_k$, we have $\ell^B_k(e) \leq \pell^B_k(e)$. In particular, if $e$ is dead, we have $\ell^B_k(e) = \pell^B_k(e)$.
\end{observation}

\begin{proof}
During the preprocessing of $T_k$, scanned elements receive $\pell^B_k(e) = \max\{\pell^F(e), k+1\}$ that dominates both pointers $p_k$ and $g_k$.
So, if $e$ becomes frozen in either the preprocessing or rebuild phase, its assigned level $\ell^B_k(e)$ is no larger than $\pell^B_k(e)$.

Insertions $e$ during the preprocessing receive $\pell^B_k(e) \gets k+1$.
During the rebuild phase, insertions covered immediately by a singleton receive equal level and passive levels, and insertions that enter the unfrozen set receive passive level equal to $g_k$ and later receive a level equal to $g_k$ that is nonincreasing.
Finally, deletions either remove the element from the buffer of $T_k$ or assign $ \pell^B_k (e) \gets \ell^B_k(e)$.
\end{proof}

\subsection{Property \ref{prop2} of \Cref{inv:level} for the Foreground Solution (Strong $\varepsilon$-Stability)}\label{sec:stability-fore}

In this section, we show that $(\ell^F, \pell^F)$ is strongly $\varepsilon$-stable at any time unit.
We start by showing stability of a switched buffer solution.

\begin{claim}\label{claim:Switch-stable}
    When $T_k$ terminates, the buffer levels $(\ell^B_k, \pell^B_k)$ restricted to $\switch^B_k$ are strongly $\varepsilon$-stable at all levels $i \in [0, k]$.
\end{claim}

\begin{proof}
    Fix an index $i \in [0,k]$.
    If the greedy pointer $g_k$ never becomes at most $i$, then there is no active element of level $\ell^B_k(e) = i$ inside $\switch^B_k$.
    Now, consider the first greedy selection $s^\star$ that makes $g_k \leq i$, and define $X$ to be the set of unfrozen elements by $T_k$ at this time $t^\old$.
    We show that any $i$-active element in $\switch^B_k$ immediately before the termination must belong to $X$.
    This concludes the following for all sets $s \in \calS$.
    $$ |(\switch^B_k)_{\leq i}^{\text{active}} \cap s|/c_s \leq |X \cap s|/c_s \leq |X \cap {s^\star}|/c_{s^\star} < (1+\varepsilon)^{g_k + 1} \leq (1+\varepsilon)^{i+1}. $$
    It remains to show $(\switch^B_k)^\text{active}_{\leq i} \subseteq X$.
    Elements frozen by greedy before $t^\old$ have received a level $ >i $, and frozen elements during the preprocessing that are supported do not belong to $\switch^B_k$.
    Insertions covered by a singleton set are passive, and insertions after $t^\old$ added to the unfrozen set $\unfrz^B_k$ receive a passive level $g_k \leq i$ and are not $i$-active.
    Deletions can not create active elements.
\end{proof}

Now, we show that $(U^F, \ell^F, \pell^F, \calC^F, \cov^F)$ satisfies Property \ref{prop2} of \Cref{inv:level}.
The foreground levels and passive levels are updated after either an adversarial update or termination of a thread.
We show that after both of these updates, Property \ref{prop2} remains satisfied.

\medskip
\noindent
\textbf{Adversarial Updates.}
When an element is inserted or deleted by the adversary, we assign $\pell^F(e) \gets \ell^F(e)$, and it can not be active.
So, the stability is not violated after such change, because for all $j \in [0, L]$, the set $\act^F_{\leq j}$ does not expand.

\medskip
\noindent
\textbf{Termination of a thread $T_k$.}
For any level $j \in [0,k]$, the $\varepsilon$-stability of foreground level $j$ after terminating $T_k$ follows from \Cref{claim:Switch-stable} and the fact that immediately after terminating $T_k$, we have $(U^F_{\leq j})^+ = (\switch^B_k)_{\leq j}$.
Now, fix a level $j \in [k+1, L]$ and a set $s \in \calS$.
We must show that $|(\act^F_{\leq j})^+ \cap s|/c_s < (1+\varepsilon)^{j+1}$ after terminating $T_k$.
It is sufficient to show that the set $\act^F_{\leq j}$ does not expand.
This follows directly from \Cref{claim-Tk-not-change-UFj}.
In conclusion, the stability remains valid for all levels $j \in [0, L]$ after terminating $T_k$.

\subsection{Property \ref{prop3} of \Cref{inv:level} for the Foreground Solution
  ($O(\varepsilon)$-Tidiness)}
\label{sec:tidy-fore}

In this section, we show that $(U^F, \ell^F, \pell^F, \calC^F, \cov^F)$ satisfies Property \ref{prop3} of \Cref{inv:level}, i.e., $(\ell^F, \pell^F)$ is $O(\varepsilon)$-tidy at any time unit.
For a level $k\in[0,L]$ and a time unit $t$, we refer to $|(\pas^F_{\leq k})^t|/|(\act^F_{\leq k})^t|$ as the \textit{dirtiness} of level
$k$ at time unit $t$.

\medskip
\noindent
\textbf{Proof Strategy.}
We prove that the dirtiness of $(\ell^F, \pell^F)$ always remains below $8\varepsilon$ at the end of each time unit.
In order to do that, consider a time unit $t$ at which the foreground solution just becomes $\varepsilon$-dirty at some level $k \in [0, L]$.
We show that before $(\ell^F, \pell^F)$ becomes $(8\varepsilon)$-dirty at some time unit after $t$, it should become $\varepsilon$-tidy again by the algorithm.
This means that during any two time units at which the foreground solution is $\varepsilon$-tidy, the dirtiness of this solution always remains at most $8\varepsilon$ during the intermediary time units, i.e., is always $(8\varepsilon)$-tidy.

\medskip
\noindent
\textbf{Roadmap.}
In \Cref{sec:tidiness-buffer}, we start by showing that when a thread $T_k$ terminates, it will update the foreground solution of levels at most $k$ to a tidy solution. This fact will be used throughout the analysis.
Then, we consider a time $t$ that the foreground becomes $\varepsilon$-dirty.
We show in \Cref{sec:do-not-become-too-dirty}, we show that when foreground becomes $\varepsilon$-dirty, it can not suddenly become too dirty. More specifically, if that happens, then the algorithm immediately makes it tidy.
Next, according to the thread scheduler, the algorithm considers activating a thread $T_k$ because level $k$ became $\varepsilon$-dirty.
There are two reasons that can block this: 1) either an upper-level thread is in its tail. In this case we show that level $k$ of foreground becomes tidy after just one time unit, and 2) there are some lower-level threads blocking $T_k$ from becoming activated. In this case, we show in \Cref{sec:lower-terminate-soon} that all these lower-level threads will terminate before level $k$ is too dirty.
Eventually, when all these lower-level threads are terminated, the algorithm eventually considers activating $T_k$, and we show in \Cref{sec:level-k-become-clean} that level $k$ becomes tidy again soon.
Finally, we conclude the tidiness of the foreground solution throughout the time units that it was $\varepsilon$-dirty in \Cref{sec:concluding-tidiness-fore}.

\subsubsection{Tidiness of a Buffer Solution at Its Termination}\label{sec:tidiness-buffer}
\begin{observation}\label{inv:pell>pk}
    Consider the snapshot of a thread $T_k$ at the first time that the greedy pointer $g_k$ becomes less than or equal to some $i \in [0, k]$ (if it does not exist, define the snapshot just before terminating $T_k$).
    Any element $e \in U^B_k$ that is alive in the snapshot and remains alive until $T_k$ terminates satisfies $\pell^B_k(e) \geq i+1$.
\end{observation}

\begin{proof}
Assume that $\tau$ is the time of the snapshot.
During the preprocessing, existing elements receive $\pell^B_k(e) \gets \max\{\pell^F(e), k+1\} \geq i+1$.
Adversarial insertions during the preprocessing also receive $\pell^B(e) \gets k+1$.
An insertion $e$ during the rebuild phase before $\tau$ either receives $\pell^B_k(e) \gets i_e \geq g_k \geq i+1$ (if covered by singleton), or receive $\pell^B_k(e) \gets g_k \geq i+1$.
Since $e$ remains alive, its passive level cannot decrease until $T_k$ terminates.
\end{proof}

\begin{claim}
\label{clm:buffer-tidiness}
When a thread $T_k$ terminates, the buffer levels $(\ell_k^B,\pell_k^B)$ restricted to $\switch^B_k$ are $(\varepsilon/4)$-tidy at every level $i \in [0,k]$.
Consequently, $(U^F_{\leq i})^+$ is $(\varepsilon/4)$-tidy at any level $i \in [0, k]$.
\end{claim}

\begin{proof}
Fix a level $i \in [0,k]$.
If the greedy pointer $g_k$ never becomes at most $i$, then no element in $\switch^B_k$ receives a level $\ell^B_k$ at most $i$, and there is nothing to prove.
If $g_k$ drops $\leq i$ during the tail of $T_k$, then $T_k$ terminates in the same time unit and there is no $i$-passive element in $\switch^B_k$.
Now, assume that $g_k$ becomes at most $i$ for the first time at a normal (non-tail) time unit $t^{\old}$, and let $t^{\new}$ be the time unit at which $T_k$ terminates.
Since at most one element got frozen at $t^\old$, we have $|(\unfrz^B_k)^{t^\old}| \geq 10/\varepsilon - 1 \geq 9/\varepsilon$.
According to \Cref{inv:pell>pk} and the fact that every element in $(\unfrz_k^B)^{t^{\old}}$ that is not deleted during $[t^\old, t^\new]$ receives a buffer level $\ell^B_k$ at most $i$, we have
\begin{equation}
\label{eq:buffer-passive-active}
    \begin{aligned}
    |(\switch_k^B)_{\leq i}^{\text{passive}}| &\leq |\ADV[t^\old, t^\new]| \\
    \text{ and }
    |(\switch_k^B)_{\leq i}^{\text{active}}| &\geq |(\unfrz^B_k)^{t^\old}|-|\ADV[t^\old, t^\new]|.
    \end{aligned}
\end{equation}
According to \Cref{lem:key2} for $T_k$ at $t^\old$, we have that 
\begin{align*}
    |\ADV[t^\old, t^\new]| &\leq \frac{t^\new - t^\old}{\sigma} + 1
    \leq \frac{100L^2 \cdot \left(|(\unfrz_k^B)^{t^{\old}}| + 1/\varepsilon\right)}{c_\sigma L^2/\varepsilon}+1
      \\
      &=\frac{\varepsilon}{10} |(\unfrz_k^B)^{t^{\mathrm{old}}}|+\frac{11}{10}
      \leq \frac{2\varepsilon |(\unfrz_k^B)^{t^{\mathrm{old}}}|}{9}.
\end{align*}
Here, we used $|(\unfrz_k^B)^{t^{\mathrm{old}}}| \geq 9/\varepsilon$ and $c_\sigma=1000$.
Combining this bound with \Cref{eq:buffer-passive-active}, we get
$$ \frac{|(\pas^F_{\leq i})^+|}{|(\act^F_{\leq i})^+|} = \frac{|(\switch_k^B)_{\leq i}^{\text{passive}}|}{|(\switch_k^B)_{\leq i}^{\text{active}}|} \leq \frac{(2\varepsilon/9) |(\unfrz_k^B)^{t^{\mathrm{old}}}|}{|(\unfrz_k^B)^{t^{\mathrm{old}}}|-(2\varepsilon/9) |(\unfrz_k^B)^{t^{\mathrm{old}}}|} \leq \frac{\varepsilon}{4} . \qedhere$$
\end{proof}

\subsubsection{Foreground Can not Suddenly Become Too Dirty}\label{sec:do-not-become-too-dirty}

We now consider a time unit at which a level $k$ becomes $\varepsilon$-dirty.
The only operation that can make a previously $\varepsilon$-tidy level dirty is an adversarial insertion or deletion.
Indeed, the termination of a lower-level thread keeps $\act^F_{\leq k}$ unchanged and can only decrease $\pas^F_{\leq k}$ according to \Cref{claim-Tk-not-change-UFj}, and the termination of a thread whose index is at least $k$ makes the level $(\varepsilon/4)$-tidy according to \Cref{clm:buffer-tidiness}.

\begin{claim}
\label{clm:foreground-sudden-dirtiness}
Consider an adversarial update after time unit $t-1$.
Suppose that level $k$ becomes $\varepsilon$-dirty just after this adversarial update.
\begin{enumerate}
    \item If level $k$ suddenly becomes $(2\varepsilon)$-dirty (just after the adversarial update and before the algorithm performs any operations in the current time unit $t$), the algorithm makes it  $(\varepsilon/4)$-tidy by the end of the current time unit $t$.
    In particular it is always $(2\varepsilon)$-tidy at the end of $t$.
    
    \item If level $k$ remains $\varepsilon$-dirty at the end of $t$, then there are at least $1/\varepsilon$ many $k$-active elements at the end of $t$. 
\end{enumerate}
\end{claim}

\begin{proof}
Let $A_\text{before}$ and $P_\text{before}$ be the numbers of $k$-active and $k$-passive elements immediately before the adversarial update that makes level $k$ dirty.
Since level $k$ was $\varepsilon$-tidy before this update, we have $P_\text{before}\leq \varepsilon A_\text{before}$.
Let $A$ and $P$ be the corresponding numbers immediately after the adversarial update and before the algorithm performs any critical operation.
One update gives $|P - P_\text{before} |\leq 1$ and $|A - A_\text{before}| \leq 1$.

We start with part 1 of the claim.
If $P\leq 2\varepsilon A$, then level $k$ is still $(2\varepsilon)$-tidy and there is nothing to prove.  Otherwise,
$$ 2\varepsilon(A_\text{before} - 1) \leq 2\varepsilon A < P \leq P_\text{before} + 1 \leq \varepsilon A_\text{before} + 1,$$
which concludes
$A_\text{before} \leq 1/\varepsilon + 2 \leq 2/\varepsilon$.
It follows that $$ |U^F_{\leq k}| = A + P \leq A_\text{before} + 1 + P_\text{before} + 1 \leq (1+\varepsilon)A_\text{before}+2 < 10/\varepsilon$$ immediately after the adversarial update.
Any thread of index at most $k$ that was running immediately before this adversarial update had its unfrozen set inside $U^F_{\leq k}$ by Observations \ref{eq:nested-unfrozen} and \ref{inv:unfrznk-act-alive-Rk-UFk}.
So, it was in its tail, and according to the tail rule, it was completed before this adversarial update.
As a result, no thread of index at most $k$ blocks the cleaning of level $k$.
The algorithm then activates necessary threads until it activates a thread $T_j$ with $j \geq k$ that is in its tail (potentially $T_k$ itself).
This thread terminates in the current time unit, which makes level $k$ $(\varepsilon/4)$-tidy by \Cref{clm:buffer-tidiness}.

To see part 2 of the claim, if level $k$ remains $\varepsilon$-dirty, then no thread of level at least $k$ has terminated by the end of $t$.
Termination of a lower-level thread does not change the number of $k$-active elements according to \Cref{claim-Tk-not-change-UFj}.
As a result, $A$ is also equal to the number of $k$-active elements at the end of $t$.
Now, for the sake of contradiction, assume that $A < 1/\varepsilon$.
We have $A_\text{before} \leq 1/\varepsilon + 1 \leq 2/\varepsilon$ and, similar to the above argument, we conclude that the algorithm makes level $k$ $(\varepsilon/4)$-tidy, which is in contradiction with the assumption that level $k$ remains $\varepsilon$-dirty.
\end{proof}

\subsubsection{Lower-Level Threads Terminate Soon}\label{sec:lower-terminate-soon}

Fix a time unit $t$ at which level $k$ has just become $\varepsilon$-dirty.
If it becomes $\varepsilon$-tidy at the end of $t$, there is nothing left to prove.
For the rest of the analysis, we assume that it remains $\varepsilon$-dirty at the end of $t$.
Hence, according to part 2 of \Cref{clm:foreground-sudden-dirtiness}, we have that
\begin{equation}\label{eq:large-act}
    |(\act^F_{\leq k})^t| \geq 1/\varepsilon.
\end{equation}
Moreover, according to part 1 of \cref{clm:foreground-sudden-dirtiness}, we have
\begin{equation}
\label{eq:foreground-universe-at-dirty-time}
    |(U^F_{\leq k})^t|
    =|(\act^F_{\leq k})^t|+|(\pas^F_{\leq k})^t|
    \leq (1+2\varepsilon)|(\act^F_{\leq k})^t|
    \leq 2|(\act^F_{\leq k})^t|.
\end{equation}

Consider all the threads $T_{i_1},T_{i_2},\ldots,T_{i_r}$ that are running at time unit $t$ for $0\leq i_1<i_2<\cdots<i_r\leq k$.

\begin{claim}
\label{clm:lower-threads-terminate}
All the threads $T_{i_1},T_{i_2},\ldots,T_{i_r}$ terminate before time unit
$t+300L^2|(\act^F_{\leq k})^t|$.
\end{claim}

\begin{proof}
If there is no running thread of index at most $k$ (i.e., $r=0$), the claim is immediate.
Otherwise, consider the highest one, $T_{i_r}$.
When $T_{i_r}$ terminates, all the lower-level threads $T_{i_1},\ldots,T_{i_{r-1}}$ have already terminated.
So, it remains to bound the time at which $T_{i_r}$ terminates.
By \Cref{inv:unfrznk-act-alive-Rk-UFk} and
\Cref{eq:foreground-universe-at-dirty-time}, $|(\unfrz_{i_r}^B)^t|\leq |(U^F_{\leq i_r})^t| \leq |(U^F_{\leq k})^t|\leq 2|(\act^F_{\leq k})^t|$.
According to \Cref{lem:key2} for $T_{i_r}$ at $t$, its remaining length is
at most
$$ 100L^2\left(|(\unfrz_{i_r}^B)^t|+\frac{1}{\varepsilon}\right) \leq 100L^2\left(2|(\act^F_{\leq k})^t|+\frac{1}{\varepsilon}\right) \leq 300L^2|(\act^F_{\leq k})^t|. $$
The last inequality follows from \Cref{eq:large-act}.
\end{proof}

\medskip
\noindent
\textbf{Bounding the Tidiness Until Lower-Level Threads Terminate.}
Let $t^{\mathrm{new}}$ be the first time unit at which all the threads listed in \Cref{clm:lower-threads-terminate} have terminated.
If a thread of index at least $k$ terminates by time unit $t^{\mathrm{new}}$, then \Cref{clm:buffer-tidiness} makes level $k$ $(\varepsilon/4)$-tidy and the proof is complete.
Hence, assume that this
does not happen.
We next bound the number of adversarial updates during
$[t,t^{\mathrm{new}}]$.
\begin{align}\label{eq:updates-before-lower-termination}
    |\ADV[t,t^{\mathrm{new}}]|
    \leq \frac{t^\new - t}{\sigma}+1 \leq \frac{300L^2|(\act^F_{\leq k})^t|}{\sigma}+1
      =\frac{300}{c_\sigma}\varepsilon |(\act^F_{\leq k})^t|+1
      \leq 2\varepsilon |(\act^F_{\leq k})^t|.
\end{align}
The last inequality follows from $c_\sigma=1000$ and \Cref{eq:large-act}.
Finally, for every $t'\in[t,t^{\mathrm{new}}]$, \Cref{claim:size-act-pas}, part 1 of \Cref{clm:foreground-sudden-dirtiness}, and \Cref{eq:updates-before-lower-termination} give
\begin{align*}
    \frac{|(\pas^F_{\leq k})^{t'}|}{|(\act^F_{\leq k})^{t'}|}
    \leq
    \frac{|(\pas^F_{\leq k})^t|+|\ADV[t,t^{\mathrm{new}}]|}{|(\act^F_{\leq k})^t|-|\ADV[t,t^{\mathrm{new}}]|} 
    \leq \frac{2\varepsilon |(\act^F_{\leq k})^t|+2\varepsilon |(\act^F_{\leq k})^t|}{|(\act^F_{\leq k})^t|-2\varepsilon |(\act^F_{\leq k})^t|}
     =\frac{4\varepsilon}{1-2\varepsilon}
     \leq 8\varepsilon.
\end{align*}
Thus level $k$ remains $(8\varepsilon)$-tidy while the lower-level threads
are running.

\subsubsection{The Algorithm Cleans Level $k$}\label{sec:level-k-become-clean}

If level $k$ becomes $\varepsilon$-tidy at time unit $t^{\new}$, there is nothing left to prove.
For the rest of the analysis, assume that level $k$ is still $\varepsilon$-dirty at $t^{\new}$.

\begin{claim}
\label{clm:cleaning-thread-terminates}
Level $k$ of foreground becomes $\varepsilon$-tidy no later than time unit $t^{\new} + 400L^2|(\act^F_{\leq k})^t|$.
\end{claim}

\begin{proof}
At time unit $t^{\new}$, there is no running thread of index at most $k$.
The algorithm starts activating new threads after $t^\new$ or its budget is finished, so it activates necessary threads after the next adversarial update.
In both cases, the number $N$ of unfrozen elements of $T_k$ at the activation time (either immediately, or after the next adversarial update) is bounded by
$$N \leq |(U^F_{\leq k})^t| + |\ADV[t,t^\new]| + 1 \leq 2|(\act^F_{\leq k})^t| + 2\varepsilon |(\act^F_{\leq k})^t| + \varepsilon|(\act^F_{\leq k})^t| \leq 3|(\act^F_{\leq k})^t|$$ according to Equations (\ref{eq:large-act}), (\ref{eq:foreground-universe-at-dirty-time}), and  (\ref{eq:updates-before-lower-termination}).
Now, since level $k$ is dirty, either $T_k$ itself becomes activated, or there is an upper-level thread $T_j$ with $j>k$ that is inside its tail.
This thread terminates in one time unit, and its termination makes level $k$
$(\varepsilon/4)$-tidy by \Cref{clm:buffer-tidiness}.
If $T_k$ itself is activated, \Cref{lem:key2} shows that it terminates in at most $100L^2(N + 1/\varepsilon) \leq 400L^2|(\act^F_{\leq k})^t|$ time units.
Finally, its termination makes level $k$ $(\varepsilon/4)$-tidy according to \Cref{clm:buffer-tidiness}.
\end{proof}

\subsubsection{Concluding the Tidiness of the Foreground Solution}\label{sec:concluding-tidiness-fore}

Let $t^{\mathrm{clean}}$ be the first time unit after $t$ at which a thread of index at least $k$ terminates and makes level $k$ $(\varepsilon/4)$-tidy.
\Cref{clm:cleaning-thread-terminates} guarantees that this time unit exists.  
\Cref{clm:lower-threads-terminate} and
\Cref{clm:cleaning-thread-terminates} give
$$ t^{\mathrm{clean}}-t\leq 300L^2|(\act^F_{\leq k})^t|+400L^2|(\act^F_{\leq k})^t|=700L^2|(\act^F_{\leq k})^t|. $$
We now have
\begin{equation}\label{eq:updates-until-cleaning}
\begin{aligned}
    |\ADV[t,t^{\mathrm{clean}}]|
    &\leq
    \frac{t^\mathrm{clean} - t}{\sigma} + 1 \leq 
    \frac{700L^2|(\act^F_{\leq k})^t|}{\sigma}+1 \\
      &=\frac{700}{c_\sigma}\varepsilon |(\act^F_{\leq k})^t|+1
      \leq 2\varepsilon |(\act^F_{\leq k})^t|.
\end{aligned}
\end{equation}
The last inequality used $c_\sigma = 1000$ and \Cref{eq:large-act}.

\medskip
\noindent
\textbf{Bounding the Dirtiness During $[t,t^\mathrm{clean}]$.}
Consider any time unit $t'\in[t,t^{\mathrm{clean}})$.
By the choice of $t^{\mathrm{clean}}$, no thread of index at least $k$ terminates before $t^{\mathrm{clean}}$.
Hence, \Cref{claim:size-act-pas}, part 1 of \Cref{clm:foreground-sudden-dirtiness}, and \Cref{eq:updates-until-cleaning} give
\begin{align*}
    \frac{|(\pas^F_{\leq k})^{t'}|}{|(\act^F_{\leq k})^{t'}|}
    \leq
    \frac{|(\pas^F_{\leq k})^t|+|\ADV[t,t^{\mathrm{clean}}]|}{|(\act^F_{\leq k})^t|-|\ADV[t,t^{\mathrm{clean}}]|}
    \leq \frac{2\varepsilon |(\act^F_{\leq k})^t|+2\varepsilon |(\act^F_{\leq k})^t|}{|(\act^F_{\leq k})^t|-2\varepsilon |(\act^F_{\leq k})^t|} =\frac{4\varepsilon}{1-2\varepsilon}
     \leq 8\varepsilon.
\end{align*}
At time unit $t^{\mathrm{clean}}$, level $k$ must have become
$\varepsilon$-tidy no later than $t^\mathrm{clean}$ by \Cref{clm:cleaning-thread-terminates}.
We can now repeat the same argument the next time that level $k$ becomes $\varepsilon$-dirty.
Before this happens, its dirtiness is at most $\varepsilon$, and after this happens,
the analysis in this section shows that its dirtiness remains at most $8\varepsilon$ until it becomes $\varepsilon$-tidy again.
Since the argument holds for every level $k \in [0,L]$, the foreground solution is always $(8\varepsilon)$-tidy. This proves Property \ref{prop3} of \Cref{inv:level} for the foreground solution.

\subsection{Property \ref{prop4} of \Cref{inv:level} for the Foreground Solution (Coverage Size)}\label{sec:proof-pro4-fore}

In this section, we show Property \ref{prop4} of \cref{inv:level} for $(U^F, \ell^F, \pell^F, \calC^F, \cov^F)$.

Sets are either added to the foreground because of a buffer switch at termination of a thread, or they are directly added to $\calC^F$ after an adversarial insertion.

Whenever a set $s$ is inserted into the buffer solution $\calC^B_k$ by the greedy selection, we have $\ell^B_k(s) \leq \lfloor\log_{1+\varepsilon}(|\cov^B_k(s)|/c_{s})\rfloor\}$.
If a set $s_e$ is inserted with a singleton $\cov^B_k(s_e) = \{e\}$ after adversarial insertion, we also have $\ell^B_k(s_e) = i_e = \lfloor \log_{1+\varepsilon}(1/c_{s_e})\rfloor$.
For the rest of the execution of $T_k$, the level $\ell^B_k(s)$ and coverage $\cov^B_k(s)$ do not change.
Hence, after $T_k$ switches its buffer solution to the foreground, we have that $\ell^F(s) \leq  \lfloor\log_{1+\varepsilon}(|\cov^F(s)|/c_{s})\rfloor$.
Moreover, \Cref{obs:level-equity} shows that for each $e \in \cov^F(s)$, we have $\ell^F(e) = \ell^F(s)$.
Finally, \Cref{claim:disjoint-fore} shows that the foreground coverages are disjoint.

If a set $s_e$ is directly inserted with a singleton $\cov^F(s_e) = \{e\}$ into the foreground after an adversarial insertion, we also have $\ell^F(e) = \ell^F(s_e) = i_e = \lfloor \log_{1+\varepsilon}(1/c_{s_e})\rfloor$.

\section{Approximation Ratio of the Background Solution}
\label{sec:background-approximation}

In this section, we bound the cost of the sets maintained by the running threads (i.e., sets in $\calC^B$) by \Cref{lem:background-approximation} below.
In \Cref{sec:background-extension}, we define a solution $(U^B,\ell^B,\pell^B,\calC^B,\cov^B)$ referred to as the \textit{extended background solution} at a fixed time unit $t$.
In the extended background solution, the collection $\calC^B$ and its coverages are exactly those maintained by the algorithm, while the universe and levels are \textbf{only for the sake of analysis} and not maintained by the algorithm.
In particular, the synthetic level $\ell^B(e)$ of a frozen element $e \in \frz^B_k$ is not necessarily equal to its buffer level $\ell_k^B(e)$.
The main goal here is to construct such a solution that satisfies \Cref{inv:level}, and bound the cost $\calC^B$ according to \Cref{lem:inv->approx}.
We show that the extended background solution satisfies the properties of \Cref{inv:level}.
More precisely, in \Cref{sec:background-consistency,sec:background-stability,sec:background-tidiness,sec:background-coverage}, we show level consistency, $\varepsilon$-stability, $(20\varepsilon)$-tidiness, and coverage size invariants, respectively.

\begin{lemma}\label{lem:background-approximation}
    At the end of any time unit $t$, the cost of the background sets in $\calC^B$ is bounded by an $O(\log n)$ approximation of the cost of the minimum weighted set cover on the alive elements at $t$.
    In particular, this bound holds at the end of processing every adversarial update.
\end{lemma}

In the rest of the section, we use $t$ to denote a fixed time unit at the statement of \Cref{lem:background-approximation}.

\subsection{Extended Background Solution}
\label{sec:background-extension}

In this section, we precisely define the extended background solution $(U^B,\ell^B,\pell^B,\calC^B,\cov^B)$.
Let us emphasize that all the constructions in this section is only for the sake of analysis, and the algorithm does not keep track of this solution.
First, we describe a dynamic procedure in \Cref{sec:background-critical-events} that is needed for our construction of $(U^B,\ell^B,\pell^B,\calC^B,\cov^B)$.
Then, in \Cref{sec:background-levels}, we define $\cov^B$ and $\ell^B$.
We continue by defining passive levels $\pell^B$ in \Cref{sec:background-passive-levels}.
Then, we finalize the universe $U^B$ in \Cref{sec:background-universe}.
At the end, we provide some useful properties of this solution $(U^B,\ell^B,\pell^B,\calC^B,\cov^B)$ in \Cref{sec:background-basic-properties} that are used throughout the analysis.

\medskip
\noindent
\textbf{Critical Threads.}
Let $T_{k_1},\ldots,T_{k_r}$, for $L \geq k_1 > \cdots > k_r \geq 0$, be exactly the threads running at the fixed time unit $t$.
Throughout this section, we refer to these threads as \textit{critical}.
\footnote{This definition is for the sake of analysis at time unit $t$, and has nothing to do with critical operations of threads.}
We remark that $T_{k_i}$ is the parent thread of $T_{k_{i+1}}$ for each $0\le i\le r-1$ by \Cref{claim:parent-thread-structure}.

If $r=0$, the background solution $\calC^B=\emptyset$, and \Cref{lem:background-approximation} is trivial since the cost of $\calC^B$ is $0$.
In the rest of the section, assume $r \geq 1$.

\medskip
\noindent
\textbf{Event Snapshots.}
Throughout this section, we use $\tau$ to refer to the snapshot of the status of the algorithm that can lie between two completed time units.
For instance, when the catch-up greedy chooses a set $s^\star$ in the rebuild phase of a thread, we use the snapshot just after selecting $s^\star$ but before any other freezing operation.
When a new thread is activated, we use the snapshot immediately after initialization.
According to our convention, $t$ refers to the end of the corresponding time unit, and so it is taken before the next call to \Cref{alg:activate}.
As a result, at least one time unit has been completed since the activation of every critical thread.

\subsubsection{Critical Events Corresponding to the Current Thread Pool}
\label{sec:background-critical-events}

\begin{observation}\label{obs:background-pointers}
    If two threads $T_k, T_j, k<j$ are running at time unit $t'$, then $p_k \le p_j$.
\end{observation}
\begin{proof}
    We prove a restricted statement with a additional condition: $T_j$ is the parent thread of $T_k$. The general statement follows by applying the restricted statement on all running threads at time unit $t$ between $T_k$ and $T_j$, and connecting them with \Cref{claim:parent-thread-structure}.

    At the activation of $T_k$, \Cref{alg:activate} initializes $p_k \le p_j$. From that to $t'$, $T_k$ is running and $T_j$ is suspended. $p_k$ is nonincreasing during the lifetime of $T_k$, and $p_j$ does not change while $T_j$ is suspended. We concluded that $p_k\le p_j$ at $t'$.
\end{proof}

\eat{
\begin{observation}\label{obs:background-pointers}
    Just before $T_{k_1}$ is activated, the thread pool was empty and $p_{k_1} = k_1+1$.
    Moreover, for each $i \in [2, r]$, immediately before $T_{k_i}$ is activated, $T_{k_{i-1}}$ was the active thread and we have $p_{k_{i}} \leq p_{k_{i-1}}$ at that time.
    Consequently, $p_{k_a} \leq p_{k_b}$ for $1 \leq b < a \leq r$ whenever both $T_{k_a}$ and $T_{k_b}$ are active.
\end{observation}

\begin{proof}
    Non of the threads above $T_{k_i}$ can terminate before $T_{k_i}$ does.
    Since we assumed that $T_{k_i}$ is critical, i.e., is running at $t$, all running threads above $T_{k_i}$ at the time of activating $T_{k_i}$ are also critical.
    This concludes that $T_{k_1}$ was activated when the thread pool was empty, and $T_{k_{i-1}}$ must be the unique active thread just before activating  $T_{k_i}$ according to the definition of indices $k_1 > k_2 > \cdots > k_r$.
    When $T_{k_i}$ is activated, the initialization $p_{k_i} \gets \min\{p_{k_{i-1}}, k_i+1\}$ concludes that $p_{k_i} \leq p_{k_{i-1}}$. Since the synchronization pointer of each thread remains non-increasing and the synchronization pointer of a suspended thread does not change, we conclude the last part of the observation.
\end{proof}
}

\noindent
\textbf{Universal Synchronization Pointer.}
Starting from the activation of $T_{k_1}$ until the current time unit $t$, we define $p^{\uni}$ as the synchronization pointer $p_k$ of the lowest critical thread $T_k$ that is running.
This definition does not involve non-critical threads that are activated and then terminated before $t$.
Initially at the activation of $T_{k_1}$, the thread pool is empty by \Cref{claim:parent-thread-structure}, and we have $p^{\uni}=k_1+1$.
By \Cref{obs:background-pointers}, $p^{\uni}$ remains non-increasing.
A decrease of $p^{\uni}$ can be caused by one of the following two events; correspondingly, we classify such a value drop of $p^{\uni}$ as two types:
\begin{itemize}
    \item \textit{Drop by activation:} A critical thread $T_k$ is activated and its initialization strictly decreases $p^{\uni}$ to $k+1$. For consistency, the activation of $T_{k_1}$ is also considered a drop by activation.
    \item \textit{Drop by greedy:} \Cref{alg:main-body} of a critical thread $T_k$ selects a greedy set $s^\star$, and assigns a level strictly less that $p_{\uni}$ to $s^\star$. This level is then used to update $g_k$ and $p_k$. The new value of $p^\uni$ equals
    \begin{equation}\label{eq:background-greedy-drop}
        \left\lfloor\log_{1+\varepsilon}
        \left(\max_{s\in\calS}\frac{|s\cap\unfrz_k^B|}{c_s}\right)\right\rfloor,
    \end{equation}
    where the unfrozen set is evaluated immediately before this selection.
\end{itemize}

\medskip
\noindent
\textbf{Critical Events.}
For each $q\in[0,L]$, if $p^{\uni}$ ever becomes at most $q$ before $t$, let $\tau^\star(q)$ be the first event at which this happens, and let $T_{j^\star(q)}$ be the critical thread responsible for this event.
More precisely, $\tau^\star(q)$ is the snapshot of the time immediately after a greedy selection of $T_{j^\star(q)}$ if we have a drop by greedy, and it is the snapshot immediately after activating $T_{j^\star(q)}$ if we have a drop by activation.
Define $X^\star(q)$ as the initial domain $U^B_{j^\star(q)}$ if this is a drop by activation, and the unfrozen set $\unfrz^B_{j^\star(q)}$ immediately after the greedy selection if this is a drop by greedy.
If $p^\uni$ decreases directly from $q_1$ to $q_2$, then for all $q \in [q_2,q_1-1]$, the snapshots $\tau^\star(q)$, indices $j^\star(q)$, and sets $X^\star(q)$ coincide.
If the value of $p^\uni$ never becomes at most $q$, we consider $\tau^\star(q)$, $j^\star(q)$, and $X^\star(q)$ undefined.

\subsubsection{Constructing the Extended Background Solution: Coverages and Levels}
\label{sec:background-levels}

Our definition of extended background solution keeps the sets and coverages of buffer solutions of critical threads. Formally,
$$ \calC^B:=\bigcup_{a=1}^r(\calC^B_{k_a})^t,
    \qquad
    \cov^B(s):=(\cov^B_{k_a}(s))^t
    \quad\text{for each copy }s\in(\calC^B_{k_a})^t.
$$
Here, the union is taken over multisets. We recall that \Cref{claim:disjoint-back} guarantees disjoint coverages, even for multiple copies of the same set.

\noindent
\textbf{Levels of Frozen Elements.}
For each element $e$ frozen by some critical thread $T_{k_j}$, consider the snapshot $t(e)$ just after $e$ gets frozen.
Define
\begin{equation}\label{eq:background-frozen-level}
    \ell^B(e):=(p_{k_j})^{t(e)}.
\end{equation}
This definition includes freezing by greedy in the rebuild phase (\Cref{alg:main-body}), freezing by a singleton after an adversarial insertion (\Cref{alg:insertion}), and freezing after an adversarial deletion due to belonging to the coverage of a set.
The last case incurs an additional complexity since it may change the thread freezing an element---if the deleted element $e$ is covered by an upper thread $T_i$ but frozen by a lower thread $T_j$, \Cref{alg:deletion} may remove $e$ from the frozen set of $T_j$ and insert $e$ into the frozen set of an upper thread $T_i$.
In this case, we do not change the defined level $\ell^B(e)$ and keep it as defined at the first time when $e$ got frozen by the critical thread $T_{k_j}$.
This is a main reason why (\ref{eq:background-frozen-level}) uses the synchronization pointer  $p_{k_j}$ rather than the actual buffer level $\ell^B_{k_j}(e)$ assigned by the algorithm.

\medskip
\noindent
\textbf{Levels of Unfrozen Elements.}
Let
$\frz^t_\text{all} := \bigcup_{j=1}^r(\frz^B_{k_j})^t $.
For $e \in (\unfrz^B_{k_1})^t \setminus \frz^t_{\text{all}}$, we define the level $\ell^B(e)$ as the synchronization pointer of the lowest critical set containing it at $t$.
More precisely, let $j(e)$ be the largest index $j \in [1,r]$ (i.e., the lowest critical thread $T_{k_j}$) such that $e \in (\unfrz^B_{k_j})^t$, and define
\begin{equation}\label{eq:background-unfrozen-level}
    \ell^B(e):=(p_{k_{j(e)}})^t.
\end{equation}
Thus, we have defined levels $\ell^B(e)$ for all elements in $\frz^t_{\text{all}} \cup (\unfrz^B_{k_1})^t$.
However, we might not include all of them in $U^B$.
Instead, we will choose a specific subset of these elements to form $U^B$ for the sake of \Cref{inv:level}.
We will specify the definition of $U^B$ after defining the passive levels for the extended background solution.

\subsubsection{Constructing the Extended Background Solution: Passive Levels}
\label{sec:background-passive-levels}

We define an auxiliary label, active or passive, by following the critical threads from the activation of $T_{k_1}$ until $t$. The label is updated by the following rules.
\begin{enumerate}
    \item Initially, at the time of activating $T_{k_1}$, for each $e \in U^B_{k_1}$, we assign an active label to $e$ if $e \in \act^F_{\leq k_1}$, and a passive label otherwise.
    
    \item When a drop by activation happens at the time of activating a critical thread $T_{k_a}$, consider its newly initialized instance $U_{k_a}^B$. 
    We update the label of an element $e \in U^B_{k_a}$ to active if it belongs to $\act^F_{\leq {k_a}}$, and passive otherwise.
    
    \item When a drop by greedy happens in the rebuild phase of a critical thread $T_{k_a}$, we update the label of every element $e \in \unfrz_{k_a}^B$ to active.
    
    \item Every adversarial insertions $e$ starts with a passive label.
    Every deleted element $e$ becomes permanently passive, and none of the other rules apply to it.
    Recall that reinsertion creates a brand new version of the element.
\end{enumerate}
An activation or greedy selection that does not strictly decrease $p^{\uni}$ does not update any labels.
Events in noncritical threads have no direct effect on labels.
Still, changes in the foreground solution caused by noncritical threads may indirectly affect later decisions for labels.

\begin{observation}
    When an element $e$ becomes frozen by a critical thread, its label is fixed thereafter, except that a subsequent deletion makes it passive.
\end{observation}

\begin{proof}
It suffices to prove that a drop by activation or a drop by greedy cannot change the label of an element $e$ that has been frozen by any running thread; the other rules for initialization and adversarial updates cannot violate the statement.

Suppose a drop by activation happens at the activation of critical thread $T_{k_i}$; its parent thread is $T_{k_{i-1}}$ by \Cref{claim:parent-thread-structure}. This affects labels of elements in $U^B_{k_i}\subseteq \unfrz^B_{k_{i-1}}$. By \Cref{eq:nested-unfrozen}, these elements cannot be frozen by any running threads at the activation.

Suppose a drop by greedy happens when a critical thread $T_{k_i}$ is active. This affects labels of elements in $\unfrz^B_{k_i}$. Again by \Cref{eq:nested-unfrozen}, these elements cannot be frozen by any running threads.
\end{proof}
\eat{
At a drop by activation while activating $T_{k_a}$, any element whose label can potentially change (elements of $U^B_{k_a}$) are unfrozen by upper threads.
All the existing upper threads at that time are critical threads by \Cref{claim:parent-thread-structure}, and the initialization of $U^B_{k_a}$ and 
\Cref{eq:nested-unfrozen} conclude that none of these elements are frozen by these existing critical threads.

At a drop by greedy in the rebuild of $T_{k_a}$, the potential elements whose labels can change belong to $\unfrz^B_{k_a}$.
Similar to above, \Cref{obs:background-pointers} and 
\Cref{eq:nested-unfrozen} concludes the observation.
}

\medskip
\noindent
\textbf{Defining Passive Levels.}
We consider the final label of elements at $t$ and define
\begin{equation}\label{eq:background-passive-level}
    \pell^B(e):=
    \begin{cases}
        L+1,&\text{if the final label of $e$ is active},\\
        \ell^B(e),&\text{if the final label of $e$ is passive}.
    \end{cases}
\end{equation}

\subsubsection{Constructing the Extended Background Solution: The Universe}
\label{sec:background-universe}

Let $\cov(\calC^B) := \bigcup_{s\in\calC^B}\cov^B(s)$ be the set of all elements in the current background coverages. The extended background universe is defined as follows;
\begin{equation}\label{eq:background-universe}
    U^B:= \frz^t_{\text{all}} \cup \cov(\calC^B) \cup
    \left\{e\in (U^B_{k_1})^t \setminus \frz^t_\text{all}\mid
    \text{$e$ has an active label at $t$, i.e., $\pell^B(e)= L+1$}
    \right\}.
\end{equation}
Each $e \in \cov(\calC^B) \setminus \frz^t_\text{all}$ is unfrozen in the thread owning its coverage, and hence belongs to $(\unfrz^B_{k_1})^t \subseteq U^B_{k_1}$ by \Cref{eq:nested-unfrozen}.
Thus, its level and passive level is defined by \Cref{eq:background-unfrozen-level,eq:background-passive-level}.

The universe includes all frozen elements and all elements in the coverage of a background set that are yet unfrozen, even if they are passive.
We remark that only frozen elements and active unfrozen elements may not cover all coverages.
Finally, we include active unfrozen elements for the sake of tidiness.

\subsubsection{Properties of the Extended Background Solution}
\label{sec:background-basic-properties}

In this section, we provide some properties of the extended background solution. In particular, we characterize elements that receive an synthetic background level $\ell^B$ of at most $q \in [0, L]$.
This will be useful for showing \Cref{inv:level} for the extended background solution.
Recall $\tau^\star(q)$, $j^\star(q)$, and $X^\star(q)$ defined in \Cref{sec:background-critical-events}.

\begin{observation}\label{obs:background-crossing-empty}
    For any $q \in [0, L]$, if $\tau^\star(q)$ does not exist, then we have $U^B_{\leq q} = \emptyset$.
\end{observation}

\begin{proof}
    At any time, the synchronization pointer of an already activated critical thread is at least the universal pointer $p^\uni$.
    Thus, if $p^\uni$ never reaches $q$, then every level assigned by \Cref{eq:background-frozen-level,eq:background-unfrozen-level} is greater than $q$,
    and no element $e$ has $\ell^B(e)\le q$.
\end{proof}

\begin{observation}\label{obs:background-crossing-1}
    For any $q \in [0, L]$, if $\tau^\star(q)$ exists, then each element $e \in X^\star(q)$ is alive and unfrozen by all critical threads at $\tau^\star(q)$. Moreover, if such an element $e$ remains alive at time $t$, then $\ell^B(e)\le q$ at time $t$.
\end{observation}

\begin{proof}
    If $\tau^\star(q)$ is a drop by activation, then \Cref{alg:activate} initializes $X^\star(q) = U^B_{j^\star(q)}$ to contain only alive elements unfrozen by the current active thread (or all alive elements at the activation of $T_{k_1}$), which are unfrozen by all running threads by \Cref{eq:nested-unfrozen}.
    If $\tau^\star(q)$ is a drop by greedy, then $X^\star(q)$ also contains only unfrozen by the current active thread, which are alive by \Cref{inv:unfrznk-act-alive-Rk-UFk} and unfrozen by all running threads by \Cref{eq:nested-unfrozen}.
    
    Next, assume that $e \in X^\star(q)$ remains alive until $t$.
    This element $e$ can become frozen only by $T_{j^\star(q)}$ or a descendant critical thread, because upper threads are suspended, and their freezing operation on existing elements can only be caused by adversarial deletion, which does not happen to $e$.
    Hence, if $e$ becomes frozen by a critical thread, the assigned pointer to $e$ according to \Cref{eq:background-frozen-level} is at most $q$. 
    If $e$ is not frozen by any critical thread until $t$, then it remains in $(\unfrz_{j^\star(q)}^B)^t$. So, the lowest critical thread containing it has pointer at most $q$, which concludes $\ell^B(e) \leq q$ according to \Cref{eq:background-unfrozen-level}.
\end{proof}

\begin{observation}\label{obs:background-crossing-2}
    For any $q \in [0, L]$ and any $e\in U^B_{\le q}$, if $\tau^\star(q)$ exists and $e$ has not undergo an adversarial update from $\tau^\star(q)$ to $t$, then $e \in X^\star(q)$.
\end{observation}

\begin{proof}
    The element $e$ can not be frozen by a critical thread before $\tau^\star(q)$ as otherwise, its synthetic level $\ell^B(e)$ would be greater than $q$ according to \Cref{eq:background-frozen-level} and the definition of $\tau^\star(q)$.
    According to \Cref{inv:unfrznk-act-alive-Rk-UFk}, dead elements do not belong to the unfrozen set of any thread.
    So, if $e$ was dead before $\tau^\star(q)$, then it must be frozen by a critical thread before $\tau^\star(q)$ and $\ell^B(e)$ would be greater than $q$.
    Hence, $e$ is alive and unfrozen by all critical threads at $\tau^\star(q)$.
    
    If the foreground level of $e$ is at most $j^\star(q)$, then \Cref{obs:alive-sub-U+frozen,obs:frozen-sub-supp} imply that $e \in U_{j^\star(q)}^B \setminus \supp_{j^\star(q)}^B$.
    Then in both drop by activation and greedy scenarios, since $e$ is not frozen, it belongs to $X^\star(q)$.
    It remains to consider the case that $e$ has foreground level at least $j^\star(q) + 1$ at $\tau^\star(q)$.
    All subsequent newly activated threads have index at most $j^\star(q)$ until $t$, and their terminations only modify foreground elements at levels at most their indices.
    This means that $e$ can not enter their instances.
    Upper critical threads remain suspended and their synchronization pointers at $\tau^\star(q)$ are greater than $q$.
    Consequently, if $e$ is assigned an analysis level $\ell^B(e)$ at all, it should be greater than $q$.
\end{proof}

\begin{observation}\label{obs:background-crossing-3}
    Let $q \in [0, L]$ such that $\tau^\star(q)$ exists.
    If an element $e$ is alive at $\tau^\star(q)$ and remains alive until $t$, its foreground passive level $\pell^F(e)$ can not decrease during this interval.
\end{observation}

\begin{proof}
    Every thread running at $\tau^\star(q)$ will not terminate before $t$, since the active thread $T_{j^\star(q)}$ at $\tau^\star(q)$ is critical.
    Thus, every thread that terminates in this interval must be activated after $\tau^\star(q)$.
    For an element that remains alive, each such thread is activated and terminated during the same $e$-block.
    By \Cref{claim:increase-passive}, the termination of such threads can not decrease the foreground passive level of $e$.
\end{proof}

\subsection{Property \ref{prop1} of \Cref{inv:level} for the Extended Background Solution (Level Consistency)}\label{sec:background-consistency}

According to our definition of the passive level of elements in the extended background solution by \Cref{eq:background-passive-level}, each passive level $\pell^B(e)$ is either equal to the level $\ell^B(e)$ or equal to $L+1$.
Hence, $\pell^B(e) \geq \ell^B(e)$ for all $e \in U^B$.
Moreover, every dead element $e$ has a passive label in our construction (see \Cref{sec:background-passive-levels}), so $\pell^B(e) = \ell^B(e)$. 
This proves Property \ref{prop1} of \Cref{inv:level} for the extended background solution $(U^B,\ell^B,\pell^B,\calC^B)$.

\subsection{Property \ref{prop2} of \Cref{inv:level} for the Extended Background Solution (Weak $\varepsilon$-Stability)}
\label{sec:background-stability}

In this section, we show that $(\ell^B,\pell^B)$ is weakly $\varepsilon$-stable, i.e., the extended background solution $(U^B,\ell^B,\pell^B,\calC^B,\cov^B)$ satisfies Property \ref{prop2} of \Cref{inv:level}.
The following claim identifies the elements that can be active at an exact synthetic level.

\begin{claim}\label{claim:background-active-cohort}
    Let $q \in [0,L]$ such that $\tau^\star(q)$ exists.
    For each element $e\in \act^B_{=q}$, we have the following:
    \begin{enumerate}
        \item $e$ remains alive until $t$.
        \item $e\in X^\star(q)$.
        \item $e$ has an active label immediately after the corresponding drop at $\tau^\star(q)$.
    \end{enumerate}
\end{claim}

\begin{proof}
    For the first statement, since $e\in \act^B_{=q}$ has an active final label, $e$ cannot be deleted and assigned a permanent passive label.

    Assume for contradiction that $e$ is inserted after $\tau^\star(q)$. Then, $e$ starts with a passive label.
    To become active, $e$ must belong to the unfrozen snapshot of a later strict drop on $p^\uni$.
    If the new value of $p^\uni$ after the subsequent drop is $d < q$, \Cref{obs:background-crossing-1} applied with threshold $d$ gives $\ell^B(e) \leq d < q$, which contradicts $e\in \act^B_{=q}$.
    Therefore, $e$ exists at $\tau^\star(q)$ and remains alive until $t$.
    \Cref{obs:background-crossing-2} concludes $e \in X^\star(q)$.
    
    Finally, if its label immediately after $\tau^\star(q)$ were passive, the same argument at the later drop that makes it active would again give $\ell^B(e) < q$ that contradicts $e \in \act^B_{=q}$.
\end{proof}

We are now ready to prove the weak stability of $(U^B,\ell^B,\pell^B,\calC^B)$.
Fix a $q \in [0,L]$ and $s \in \calS$.
We must show that
$|\act^B_{=q} \cap s| \leq (1+\varepsilon)^{q+1} c_s$.
If $\tau^\star(q)$ does not exist, \Cref{obs:background-crossing-empty} shows that $|\act^B_{=q} \cap s| = 0$.
For the rest of the analysis assume that $\tau^\star(q)$ exists.
We analyze two types of drop at $\tau^\star(q)$ in the following.

\medskip
\noindent
\textbf{Drop by Greedy.}
Let $d \leq q$ be the new value of $p^\uni$ after the drop at $\tau^\star(q)$.
By \Cref{eq:background-greedy-drop} and \Cref{claim:background-active-cohort}, we have
$$ |\act^B_{=q} \cap s| \leq |X^\star(q) \cap s| < (1+\varepsilon)^{d+1} c_s \leq (1+\varepsilon)^{q+1} c_s. $$

\medskip
\noindent
\textbf{Drop by Activation.}
$T_{j^\star(q)}$ is activated that reduced $p^\uni$ to $j^\star(q) + 1 \leq q$.
Here, \Cref{claim:background-active-cohort} gives $\act^B_{=q} \subseteq X^\star(q)$. More over, $ X^\star(q) = U^B_{j^\star(q)} \subseteq \alive^F_{\leq j^\star(q)}$ at the activation of $T_{j^\star(q)}$.
Therefore, $\act^B_{=q} \subseteq (\act^F_{\leq j^\star(q)})^{\tau^\star(q)}$.
According to the strong $\varepsilon$-stability of the foreground solution proved in \Cref{sec:stability-fore}, we conclude 
$$ |\act^B_{=q} \cap s| \leq \left|(\act^F_{\leq j^\star(q)})^{\tau^\star(q)} \cap s\right| < (1+\varepsilon)^{j^\star(q)+1} c_s \leq (1+\varepsilon)^{q+1} c_s. $$

\subsection{Property \ref{prop3} of \Cref{inv:level} for the Extended Background Solution ($O(\varepsilon)$-Tidiness)}
\label{sec:background-tidiness}

In this section, we show that $(\ell^B, \pell^B)$ is $O(\varepsilon)$-tidy at $t$.
More precisely, $(U^B, \ell^B, \pell^B, \calC^B, \cov^B)$ satisfies Property \ref{prop3} of \Cref{inv:level} for $\delta = O(\varepsilon)$.

\medskip
\noindent
\textbf{Proof Strategy.}
Fix a level $q \in [0, L]$.
After a drop by greedy, all elements in $X^\star(q)$ are marked active.
For a drop by activation, we show an important property: the tidiness of unfrozen elements at the time of activation.
Hence, at $\tau^\star(q)$, a large fraction of elements in $X^\star(q)$ are active.
We also show that the number of adversarial updates after $\tau^\star(q)$ (in both drop by activation and greedy) until $t$ is a small fraction of the size of $X^\star(q)$.
These properties conclude that after $\tau^\star(q)$ until $t$, a large fraction of elements in $X^\star(q)$ remain active.
Combined with the characterization of elements $e$ with $\ell^B(e)\le q$ in \Cref{sec:background-basic-properties}, we conclude the tidiness of the extended background solution.

We now give two important properties, and defer their proofs to \Cref{sec:background-activation-tidiness} and \Cref{sec:background-event-updates}, respectively.

\begin{claim}[Tidiness at Activation]\label{claim:background-activation-tidy}
    Consider the instant immediately before a thread $T_k$ is activated. Let $T_j$ be its parent thread, or let $j=L+1$ if the thread pool is empty. (Define $\unfrz^B_{L+1} := \alive^F$.)
    Let $A := |\unfrz_j^B\cap\act^F_{\leq k}|$ and $P := |\unfrz_j^B\cap\pas^F_{\leq k}|$.
    We then have $P\leq 8\varepsilon A+3$.
    Moreover, if the newly activated thread satisfies $|U_k^B| > 10/\varepsilon$, then $P \leq 9\varepsilon A$.
\end{claim}

\begin{claim}\label{claim:background-event-updates}
    For each $q \in [0, L]$ that $\tau^\star(q)$ is defined, we have
    $$ |X^\star(q)| \geq 10/\varepsilon \quad \text{and} \quad |\ADV[\tau^\star(q),t]| \leq (2\varepsilon/9)|X^\star(q)|.$$
\end{claim}

\subsubsection{Identifying a Large Fraction of Active Elements}

We analyze a drop by greedy and a drop by activation separately.

\medskip
\noindent
\textbf{Drop by Greedy.}
Suppose that $\tau^\star(q)$ is a drop by greedy in $T_{j^\star(q)}$.
We have $q \leq j^\star(q)$, $p_{j^\star(q)} \leq j^\star(q) + 1$, and $X^\star(q)=\unfrz^B_{j^\star(q)}$ at $\tau^\star(q)$.
Define $X^{\mathrm{bad}}:=X^\star(q) \cap \pas^F_{\leq q-1}$ and $X^{\mathrm{good}} := X^\star(q) \setminus X^{\mathrm{bad}}$ at $\tau^\star(q)$.

\begin{claim}\label{claim:background-greedy-good}
    We have $|X^{\mathrm{bad}}| \leq \varepsilon |X^{\mathrm{good}}|$. Moreover, every element of $X^{\mathrm{good}}$ that remains alive until $t$ belongs to $\act^B_{\leq q}$.
\end{claim}

\begin{proof}
    Since $|X^\star(q)| \geq 10/\varepsilon$ (by \Cref{claim:background-event-updates}), the drop by greedy occurs in a normal time unit.
    Moreover, \Cref{alg:add-new-threads} has just returned without activating a lower thread.
    As a result, for $q \geq 1$, its criteria for level $q-1$ gives
    $$ |X^{\mathrm{bad}}| = |X^\star(q) \cap \pas^F_{\leq q-1}|
    \leq \varepsilon |X^\star(q) \cap \act^F_{\leq q-1}| \leq \varepsilon |X^{\mathrm{good}}|, $$
    at $\tau^\star(q)$.
    For $q = 0$, we also have the above inequality since  $\pas^F_{\le q-1}=\emptyset$ and $|X^{\mathrm{bad}}| = 0$.

    Now, fix an element $e \in X^{\mathrm{good}}$ that remains alive until $t$. 
    Foreground level consistency implies $\pell^F(e) \geq q$ at $\tau^\star(q)$, as otherwise, both its foreground level and passive level would be at most $q-1$, which means $e \in X^{\mathrm{bad}}$, a contradiction.
    
    This drop by greedy updates the label of $e$ to active.
    By \Cref{obs:background-crossing-3}, its foreground passive level never decreases before $t$.
    A later drop by activation of $T_h$ has $h + 1 < q$ after $\tau^\star(q)$, which means that if $e$ belongs to the instance of $T_h$, its foreground passive level is greater than $h$ and it is again labeled active.
    A later drop by greedy can only assign an active label to $e$.
    If $e$ becomes frozen by a critical thread, its active label is fixed and does not change since $e$ is not removed until $t$. 
    Therefore $e$ remains active until $t$.
    \Cref{obs:background-crossing-1} gives $\ell^B(e)\leq q$, and \Cref{eq:background-universe} includes it whether or not it has been frozen and/or covered.
    Hence $e \in \act^B_{\leq q}$.
\end{proof}

\medskip
\noindent
\textbf{Drop by Activation.}
Suppose that $\tau^\star(q)$ is a drop by activation that activates $T_{j^\star(q)}$.
We have $j^\star(q) + 1 \leq q$ and $X^\star(q) = U_{j^\star(q)}^B$ at the activation.
Let $X^{\mathrm{bad}} := X^\star(q) \cap \pas^F_{\leq j^\star(q)}$ and $X^{\mathrm{good}} := X^\star(q) \cap \act^F_{\leq j^\star(q)}$ at $\tau^\star(q)$.

\begin{claim}\label{claim:background-activation-good}
    We have $|X^{\mathrm{bad}}| \leq 9\varepsilon |X^{\mathrm{good}}|$.
    Moreover, every element of $X^{\mathrm{good}}$ that remains alive until $t$ belongs to $\act^B_{\leq q}$.
\end{claim}

\begin{proof}
    According to \Cref{claim:background-event-updates}, $|X^\star(q)| > 10/\varepsilon$.
    The inequality $|X^{\mathrm{bad}}| \leq 9\varepsilon |X^{\mathrm{good}}|$ follows from \Cref{claim:background-activation-tidy}, since $X^\star(q)$ is precisely the alive foreground elements of level at most $j^\star(q)$ inside its parent's unfrozen set at activation.

    An element $e \in X^{\mathrm{good}}$ receive an active label at $\tau^\star(q)$ and its foreground passive level is greater than $j^\star(q)$.
    If $e$ remains alive, its foreground passive level remains larger than $j^\star(q)$ by \Cref{obs:background-crossing-3}.
    Every later activation of a critical thread is below $T_{j^\star(q)}$, and consequently can not label $e$ passive if it belongs to the new instance.
    Each drop by greedy also can only label $e$ active.
    \Cref{obs:background-crossing-1} gives its final analysis level at most $q$.
    If $e$ becomes frozen by a critical thread, its label is fixed and does not change since it is not removed.
    Thus \Cref{eq:background-universe} includes it as an active element in $\act^B_{\leq q}$.
\end{proof}

\subsubsection{Concluding the Tidiness}
\label{sec:background-tidiness-conclusion}

We are now ready to show that the extended background solution is $O(\varepsilon)$-tidy.
More precisely, for each $q \in [0, L]$, we show that $|\pas^B_{\leq q}| \leq 20\varepsilon |\act^B_{\leq q}|$.

If $\tau^\star(q)$ does not exist, we have $|\pas^B_{\leq q}| = 0$ by \Cref{obs:background-crossing-empty} and there is nothing left to prove.
Otherwise, consider the sets $X^{\mathrm{bad}}$ and $X^{\mathrm{good}}$ defined in previous section according to the type of drop at $\tau^\star(q)$.
According to \Cref{claim:background-greedy-good,claim:background-activation-good}, for both types we have
\begin{equation}\label{eq:background-passive-active-counts}
    \begin{aligned}
    |X^{\mathrm{bad}}| &\leq 9\varepsilon |X^{\mathrm{good}}|, \\
    |\pas^B_{\leq q}| &\leq |X^{\mathrm{bad}}|+|\ADV[\tau^\star(q),t]|, \\
    |\act^B_{\leq q}| &\geq |X^{\mathrm{good}}|-|\ADV[\tau^\star(q),t]|.
    \end{aligned}
\end{equation}
We explain the last two inequalities explicitly.
An element $e \in \pas^B_{\leq q}$ that undergoes no adversarial update after the snapshot $\tau^\star(q)$ belongs to $X^\star(q)$ by \Cref{obs:background-crossing-2}.
It can not belong to $X^{\mathrm{good}}$, since every surviving good element remains active.
Thus $e \in X^{\mathrm{bad}}$.
All remaining passive elements in $\pas^B_{\leq q}$ undergo at least one adversarial update between $\tau^\star(q)$ and $t$, and the number of such elements is at most $|\ADV[\tau^\star(q),t]|$.
For the last inequality, at most $|\ADV[\tau^\star(q),t]|$ good elements are deleted, and every surviving good element is included in $\act^B_{\leq q}$.

Finally, by \Cref{claim:background-event-updates}, we get
$$ |\ADV[\tau^\star(q),t]| \leq \frac{2\varepsilon}{9}|X^\star(q)| 
\leq \frac{2\varepsilon}{9}(|X^{\mathrm{bad}}| + |X^{\mathrm{good}}|)
\leq \frac{2\varepsilon}{9}(1 + 9\varepsilon) |X^{\mathrm{good}}|
\leq \frac{4\varepsilon}{9} |X^{\mathrm{good}}|, $$
for small $\varepsilon$.
We now obtain the following according to \Cref{eq:background-passive-active-counts}.
$$ \frac{|\pas^B_{\leq q}|}{|\act^B_{\leq q}|}
\leq \frac{(9\varepsilon)|X^{\mathrm{good}}| + (4\varepsilon/9) |X^{\mathrm{good}}|}{|X^{\mathrm{good}}|-(4\varepsilon/9)|X^{\mathrm{good}}|}
< 20 \varepsilon. $$

\subsubsection{Proof of \Cref{claim:background-activation-tidy}}
\label{sec:background-activation-tidiness}

We analyze the foreground elements of level $\leq k$ that are inside the unfrozen set of the active thread whenever its index is greater than $k$.
For an empty thread pool, we follow the alive foreground elements of level at most $k$ instead.
We call these the \emph{residual} elements, and use $A$ and $P$ to denote the number of $k$-active and $k$-passive residual elements.
In this section, we consider all possible updates that can happen in the algorithm before an activation of $T_k$.
We show that in all of them, the invariant $P \leq 8\varepsilon A + 3$ remains satisfied.

\medskip
\noindent
\textbf{Update I: Activations Above $k$.}
Suppose that $T_h$ is activated with parent threat $T_j$ for $j > h > k$. The initialization of $T_h$ and \Cref{inv:unfrznk-act-alive-Rk-UFk} gives $\unfrz_h^B\cap U^F_{\leq k} = \unfrz_j^B\cap U^F_{\leq k}$.
The same equality holds for an activation from an empty thread pool with the stated convention ($j = L+1$, and $\unfrz^B_{L+1} = \alive^F$). Consequently, such an activation preserves both $A$ and $P$.
This also holds for a sequence of immediate activations above $k$.

\medskip
\noindent
\textbf{Update II: Terminations at or Above $k$.}
Suppose that $T_h$ terminates for $h \geq k$ and its parent $T_j$ becomes active.

\begin{observation}
    Any alive $e \in \switch_h^B$ belongs to $\unfrz_j^B$ at the termination of $T_h$.
\end{observation}

\begin{proof}
    An element present in $U_h^B$ at the time of activating $T_h$ belonged to $\unfrz_j^B$.
    If it remains alive, it can not be removed from $\unfrz_j^B$ while $T_h$ is running. This is because while $T_j$ is suspended, only a deletion can remove an existing element from its unfrozen set.
    For an element inserted while $T_h$ is running, the insertion procedure puts it into $U_h^B$ only if no upper thread covers it.
    In this case, it also enters $\unfrz_j^B$.
    If an upper thread covers the insertion, it enters $\supp_h^B$ instead and does not belong to $\switch_h^B$.
\end{proof}

Step 1 of terminating $T_h$ puts all supported elements above level $h$, while Step 2 leaves precisely $(\switch_h^B)_{\leq k}$ in $(U^F_{\leq k})^+$ immediately after termination.
All the active elements of $(U^F_{\leq k})^+$ are alive and therefore belong to $\unfrz_j^B$. Thus every active element of $(\switch_h^B)_{\leq k}$ belongs to $(\unfrz^B_j \cap \act^F_{\leq k})^+$.
\Cref{clm:buffer-tidiness} implies that $P \leq (\varepsilon/4) A$.

If there is no parent $T_j$, i.e., the thread pool becomes empty after terminating $T_h$, the same argument applies to the alive foreground elements of level at most $k$.
This argument also covers consecutive immediate terminations.

\medskip
\noindent
\textbf{Update III: Threads Below $k$.}
Suppose that an active thread of index greater than $k$ activates some $T_h$ such that $h < k$ at time $t^\old$.
Write $A_0$ and $P_0$ for the number of residual active and passive elements, immediately before this activation.
The choice of the largest dirty index in \Cref{alg:add-new-threads} implies $P_0 \leq \varepsilon A_0$, as otherwise, index $k$ would be eligible.
Hence, $ |U_h^B| \leq A_0 + P_0 \leq (1+\varepsilon) A_0 $.

\begin{observation}
    We have $|\ADV[t^\old, t^\new]| \leq \frac{\varepsilon A_0}{4} + 1$.
\end{observation}
\begin{proof}
    Assume that $T_h$ terminates at $t^\new$.
    If $|U_h^B| \leq 10/\varepsilon$, then $T_h$ finishes before the next adversarial update, and we have $\ADV[t^\old, t^\new] \leq 1$.
    Otherwise, consider the first completed time unit after activating $T_h$.
    No adversarial update occurs before this boundary.
    If $T_h$ has not terminated, its unfrozen set has size at most $|U^B_h|$, and \Cref{lem:key2} implies that the total number of time units until $T_h$ terminates is at most $1 + 100L^2(|U^B_h| + 1/\varepsilon)$.
    The speed bound \Cref{eq:adv-speed} therefore gives
    \begin{align*}
        |\ADV[t^\old, t^\new]|
        \leq \frac{1 + 100L^2(|U^B_h| + 1/\varepsilon)}{\sigma} + 1
        = \frac{\varepsilon |U^B_h|}{10} + \frac{11}{10} + \frac{1}{\sigma}
        \leq \frac{\varepsilon |U^B_h|}{5} + 1
         \leq \frac{\varepsilon A_0}{4} + 1.
    \end{align*}
    Here, we used $|U^B_h| > 10/\varepsilon$, $\sigma = 1000L^2/\varepsilon$, and $\varepsilon$ being sufficiently small.
\end{proof}

Throughout the lifetime of $T_h$, its parent thread $T_j$ is suspended, and all terminating threads have indices less than $k$.
The unfrozen set $\unfrz^B_j$ (or $\alive^F$ for an empty thread pool) changes only after adversarial updates.
Moreover, \Cref{claim-Tk-not-change-UFj} preserves the set of $k$-active elements and can only decrease the set of $k$-passive elements at every such termination.
Intersecting with $\unfrz^B_j$, we obtain
\begin{align*}
    P &\leq \varepsilon A_0 + |\ADV[t^\old, t^\new]| \leq \frac{5\varepsilon A_0}{4} + 1, \text{ and} \\
    A &\geq A_0 - |\ADV[t^\old, t^\new]| \geq \left(1-\frac{\varepsilon }{4}\right) A_0 - 1,
\end{align*}
when the parent thread $T_j$ resumes.
Consequently,
$$ P \leq \frac{5\varepsilon}{4} A_0 + 1 
\leq \frac{5\varepsilon}{4-\varepsilon}(A + 1) + 1
\leq \frac{4\varepsilon}{3}A + \frac{4}{3}. $$
There can be at most one further adversarial update before the next call to \Cref{alg:add-new-threads}. Allowing for this adversarial update gives the bound
$$ P \leq \frac{4\varepsilon}{3}(A+1) + \frac{4}{3} + 1 \leq 2\varepsilon A+3. $$

\medskip
\noindent
\textbf{Update IV: Critical Operations Above $k$.}
Immediately before a normal time unit of a thread of index greater than $k$, \Cref{alg:add-new-threads} has returned without activating a lower thread.
In particular, we have $P \leq \varepsilon A$ at level $k$.
A normal time unit freezes at most one element and does not change foreground levels.
Thus, at its end the residual counts satisfy $P \leq \varepsilon (A+1) $ since an active residual element can become frozen.
Allowing at most one adversarial update before the next activation check gives
$$ P \leq \varepsilon (A+2) + 1 \leq 8\varepsilon A + 3, $$
since an active residual element can become passive.
If a freezing operation happens during the tail, at the end of the corresponding time unit, the thread terminated and this case is covered by the termination case.

\medskip
\noindent
\textbf{Update V: An Empty Thread Pool.}
At the end of a completed time unit, according to \Cref{sec:tidy-fore}, the foreground solution is $(8\varepsilon)$-tidy.
Restricting to alive elements removes only passive elements.
If the algorithm instead finishes an update with an empty pool and without spending another time unit, its final unsuccessful call to \Cref{alg:add-new-threads} certifies $\varepsilon$-tidiness.
In either case, one adversarial update followed by the next activation check gives
$$ P \leq 8\varepsilon(A+1) + 1 \leq 8\varepsilon A + 3. $$

\medskip
\noindent
\textbf{Final Conclusion.}
These cases prove $P\leq8\varepsilon A+3$ at every required activation instant.
More precisely, starting from an empty pool, every return to an active index greater than $k$ is either a termination at or above $k$, or the termination of a thread below $k$.
Between two such returns, normal time units start from an $\varepsilon$-tidy residual, and immediate activations above $k$ preserve the residual exactly.
Therefore, none of the additive errors accumulates along an activation chain.
Finally, at activation of $T_k$, we have $|U_k^B| = A + P$.
If $A + P > 10/\varepsilon$, then $(1 + 8\varepsilon) A \geq A + P - 3 > 10/\varepsilon - 3$ concluding $ \varepsilon A > \frac{10 - 3\varepsilon}{1 + 8\varepsilon} > 3. $
Combining this with $P \leq 8\varepsilon A + 3$ proves the final bound $P \leq 9\varepsilon A$.

\subsubsection{Proof of \Cref{claim:background-event-updates}}\label{sec:background-event-updates}

If $\tau^\star(q)$ is a drop by activation and $|X^\star(q)| \leq 10/\varepsilon$, \Cref{alg:add-new-threads} does not activate a lower thread and $T_{j^\star(q)}$ terminates in a unit thread.
This contradicts the fact that with $T_{j^\star(q)}$ is critical and running at $t$.
If $\tau^\star(q)$ is a drop by greedy and $|X^\star(q)| \leq 10/\varepsilon$, this greedy selection belongs to a tail time unit, which also finishes $T_{j^\star(q)}$.
Therefore $|X^\star(q)| > 10/\varepsilon$ in both cases.

Let $t'$ be the first completed time unit after $\tau^\star(q)$.
No adversarial update occurs between $\tau^\star(q)$ and $t'$, and the unfrozen set of $T_{j^\star(q)}$ at $t'$ has size at most $|X^\star(q)|$.
The thread is running at $t'$ because it is critical.
Applying \Cref{lem:key2} at $t'$ bounds the number of time units from $\tau^\star(q)$ until its eventual termination by $1 + 100L^2(|X^\star(q)| + 1/\varepsilon)$.
The thread survives through $t$, so \Cref{eq:adv-speed} gives
$$ |\ADV[\tau^\star(q),t]| \leq \frac{1 + 100L^2(|X^\star(q)| + 1/\varepsilon)}{\sigma} + 1 = \frac{\varepsilon |X^\star(q)|}{10} + \frac{11}{10} + \frac{1}{\sigma}. $$
Since $\varepsilon |X^\star(q)| > 10$ and $1/\sigma = \varepsilon/(1000L^2)$ is sufficiently small, the last expression is strictly smaller than the desired amount $2\varepsilon |X^\star(q)|/9$.

\subsection{Property \ref{prop4} of \Cref{inv:level} for the Extended Background Solution (Coverage Size)}
\label{sec:background-coverage}

In this section, we show that the extended background solution $(U^B,\ell^B,\pell^B,\calC^B,\cov^B)$ satisfies Property \ref{prop4} of \Cref{inv:level}.

We first verify that the synthetic levels cannot exceed the levels assigned to sets in buffer solutions.

\begin{claim}\label{claim:background-level-domination}
    For each critical thread $T_{k_a}$, each $s \in \calC^B_{k_a}$, and each $e \in \cov^B(s)$, we have $\ell^B(e) \leq \ell^B_{k_a}(s)$.
\end{claim}

\begin{proof}
    If $s$ is inserted into $\calC^B_{k_a}$ by \Cref{alg:insertion} due to adversarial insertion, the insertion condition gives $p_{k_a} \leq g_{k_a} \leq i_e=\ell_{k_a}^B(s)$.
    
    The remaining case is that $s$ is inserted into $\calC^B_{k_a}$ by \Cref{alg:main-body} in rebuild phase.
    At the time of selecting $s$, we have $p_{k_a} \leq \ell^B_{k_a}(s)$, and this inequality holds afterwards because $p_{k_a}$ is non-increasing and $\ell^B_{k_a}(s)$ is fixed.
    An element $e \in \cov^B_{k_a}(s)$ is either frozen by $T_{k_a}$, or frozen by a lower-level critical thread, or remains unfrozen until $t$.
    \begin{itemize}
        \item 
        If $e$ becomes frozen by $T_{k_a}$, it receives an analysis level $\ell^B(e)$ at most $\ell^B_{k_a}(s)$.
        
        \item
        If $e$ is frozen during preprocessing of a lower critical thread, then that thread inherited a synchronization pointer at most $p_{k_a}$ by \Cref{obs:background-pointers}, and the level $\ell^B(e)$ defined by \Cref{eq:background-frozen-level} is then at most $\ell^B_{k_a}(s)$ as well.

        \item
        If $e$ has not been frozen by any critical thread, it belongs to $\unfrz^B_{k_a}$.
        Hence, the lowest critical thread containing $e$ as unfrozen is therefore $T_{k_a}$ or a descendant of $T_{k_a}$.
        By \Cref{obs:background-pointers}, \Cref{eq:background-unfrozen-level} again gives $\ell^B(e) \leq p_{k_a} \leq \ell^B_{k_a}(s)$.
        \qedhere
    \end{itemize}
\end{proof}

According to \Cref{eq:background-universe}, the background coverage $\cov^B(s) = \cov^B_{k_a}(s)\subseteq U^B$.
The fact that the coverages are mutually disjoint follows from \Cref{claim:disjoint-back}, since we keep the exact copies and coverages maintained by the algorithm.
It remains to check the coverage-size inequality.
When catch-up greedy inserts $s$ into $\calC_{k_a}^B$, its level satisfies
$$ \ell_{k_a}^B(s) \leq \left\lfloor \log_{1 + \varepsilon} \frac{|\cov_{k_a}^B(s)|}{c_s} \right\rfloor. $$
The same inequality holds for a singleton, since its level is $i_e = \lfloor \log_{1 + \varepsilon}(1/c_{s_e}) \rfloor$.
Since coverages do not change, we conclude by \Cref{claim:background-level-domination} that every $e \in \cov^B(s) = \cov^B_{k_a}(s)$ satisfies
$$ \ell^B(e) \leq \ell_{k_a}^B(s)  \leq \left\lfloor \log_{1+\varepsilon} \frac{|\cov^B_{k_a}(s)|}{c_s} \right\rfloor = \left\lfloor \log_{1+\varepsilon} \frac{|\cov^B(s)|}{c_s} \right\rfloor. $$
This completes the proof of Property \ref{prop4}.

\section{Worst-Case Update Time}\label{sec:implement}

In this section, we describe the details of the implementation of our algorithm that achieves the bound on the worst-case update time as \Cref{lem:worst-case-update-time}.
We start by introducing the main data structures that we need in our implementation in \Cref{sec:DS}.
Then, we continue by bounding the worst-case update time spent on activating, preprocessing, rebuild, and terminating threads in \Cref{sec:activate-time,sec:preprocessing-time,sec:main-body-time,sec:analysis-freeze-implement,sec:terminate-time}, respectively.
Then, in \Cref{sec:adversary-update-time}, we bound the time needed to update the maintained objects by our algorithm directly after an adversarial insertion/deletion (the procedure of  \Cref{alg:insertion,alg:deletion}).
Eventually, in \Cref{sec:worst-case-update-time}, we summarize the main parts and conclude \Cref{lem:worst-case-update-time}.

\begin{lemma}\label{lem:worst-case-update-time}
    There exists an implementation of our algorithm that has a worst-case update time of $\tilde{O}(f)$ per time step.
\end{lemma}

\subsection{Data Structures}\label{sec:DS}

\subsubsection{Maintaining Alive Elements}
For each element $e$, we simply maintain a label as either alive or dead.
For each $j \in [0, L]$, we maintain $\alive^F_{ =j}$ as a union of $L+2$ disjoint sets, where there is a set containing all the elements in $\alive^F_{=j}$ that are unfrozen by all threads and for each $i \in [0, L]$, there is a set that contains the elements of $\alive^F_{=j}$ that are frozen by thread $T_i$.
Each of these sets is stored as a \textbf{doubly linked list}.
We denote this data structure by $\DSA_j$ and denote the collection of all these data structures for all $j \in [0, L]$ by $\DSA$.

\subsubsection{Maintaining Active and Passive Elements}
We need to consider one step further for maintaining active and passive elements as follows.
For each $j \in [0, L]$, we consider the same decomposition of $U^F_{=j}$ into $L+2$ sets as before, i.e., one set for each $i \in [0, L]$ that stores the frozen elements of $U^F_{=j}$ by the thread $T_i$, and one set for elements of $U^F_{=j}$ that are unfrozen by any thread.
Then we decompose each of these sets into $L+2$ subsets where each subset corresponds to a fixed passive level $\pell^F$ between $0$ and $L+1$.
We store each of these subsets in a data structure provided by the following \Cref{thm:union-find}.
We denote this data structure by $\DSL_j$, and denote the collection of all these data structures for all $j \in [0, L]$ by $\DSL$.

\begin{theorem}[\cite{UnionFindDS}]\label{thm:union-find}
    There exists a data structure for maintaining disjoint sets that supports the following operations: 1) create a singleton set containing $x$ in $O(1)$ worst-case time. 2) delete an element $x$ in $O(1)$ worst-case time. 3) merge two sets in $O(1)$ worst-case time. 4) find the set containing a given $x$ in $O(\log n)$ worst-case time.
\end{theorem}

\subsubsection{Greedy Instances}\label{sec:greedy-datastructure}
For each $k \in [0, L]$, in addition to $U^B_k$, we maintain a collection $\calS^B_k$ of sets covering elements of $U^B_k$.
Any set that covers at least one element in $U^B_k$ appears in $\calS^B_k$.
More precisely, we keep a data structure for the set-cover instance $(U^B_k, \calS^B_k)$ of the thread $T_k$ to perform the catch-up greedy inside the rebuild phase of $T_k$.
We simply maintain a set that has the key $|s \cap \unfrz^B_k| / c_s$ for each set $s$ that covers at least one element of $\unfrz^B_k$.
So, during the rebuild phase of $T_k$, we have access to a greedy set in just $\tilde{O}(1)$ time.
Moreover, we maintain $G_k(s) := s \cap \unfrz^B_k$ explicitly for each such set $s$.
We update $G_k(s)$ according to the insertions and deletions from $\unfrz^B_k$.
When a greedy set $s$ is selected during the rebuild phase of $T_k$, we explicitly define $\cov^B_k(s) := G_k(s)$ maintained by our data structure.
We denote this data structure by $\DSG_{k}$.
This is the main part of the implementation that requires the preprocessing phase of a thread.
While scanning elements in the preprocessing, we initialize the instance $(U^B_k, \calS^B_k)$ and have access to the greedy sets and the coverage of sets explicitly during the rebuild phase.
See \Cref{sec:scan-implement} for more details.

\subsubsection{Frozen Elements}\label{sec:frozen-implement}
For each thread $T_k$, while constructing the hierarchical solution for the instance $U^B_{k}$, we construct both data structures equivalent to $\DSA$ and $\DSL$ w.r.t.~levels $\ell^B_k$ and passive levels $\pell^B_k$.
We need this because at the end of $T_k$, while switching the buffer solution of $T_k$ with the foreground solution of levels $\leq k$, we need to have access to appropriate data structures for the new foreground solution.
So, we have two copies of $\frz^B_k$ while constructing it.

The first one maintains the alive elements in $\frz^B_k$, and these alive elements are decomposed into $L+2$ sets.
Here, we only insert elements into the set corresponding to those that are not frozen by any other thread.
Because when $T_k$ terminates and switches its solution to the foreground, for each $i \in [0, k]$ the new alive elements of foreground level $=i$ are not frozen by any other thread, and we have correctly constructed $\DSA_i$.

The second one maintains a similar data structure to $\DSL$ for $\frz^B_k$ w.r.t.~levels $\ell^B_k$ and passive levels $\pell^B_k$.
Similar to the previous case, we have $L+2$ sets.
But the elements are only copied to the set corresponding to elements that are not frozen by any thread (since at the end of $T_k$ after switching the buffer solution to the foreground, these elements are actually not frozen by any thread).
This set is also decomposed into $L+2$ subsets corresponding to passive levels $\pell^B_k$.

We refer to the data structure maintained for $\frz^B_k$ by $\DSF_k$, and we implicitly mean that it contains two copies of $\frz^B_k$ as described above that update $\DSA$ and $\DSL$ after the termination of $T_k$ appropriately. 

Let us also mention that we do not need to maintain different data structures for $\frz^B_k \cap \supp^B_k$ and $\frz^B_k \setminus \supp^B_k$ separately.
The reason is that we can treat elements of $\frz^B_k \cap \supp^B_k$ by Step 2 of terminating $T_k$ instead of Step 1 (see \Cref{remark:step1=step2}).
We elaborate on this while implementing the termination of $T_k$ later.

\subsubsection{Solution Sets}\label{sec:solution-set}

For the collection of sets $\calC^F$, we maintain disjoint subsets that have the ID of each set $s \in \calS$ that belongs to the solution.
Recall that we might add a set $s$ multiple times to $\calC^F$ with different coverages, which means that we have to maintain an ID for each copy of $s$.
Moreover, given any copy of a set $s \in \calC^F$, we have explicit access to the set $\cov^F(s)$.
We also maintain the \textit{residual coverage} defined as $R^F(s) := (\cov^F(s) \cap \alive^F) \setminus (\bigcup_i \frz^B_i)$ for each set $s \in \calC^F$ in the solution.
This residual coverage helps us support the deletion of sets from the solution because we need to identify whether all the elements of the coverage of a set are either frozen or dead, and if that is the case, this set must be removed from the solution set.
We maintain the same data structure for $\calC^B_k$ for each $k \in [0, L]$.
We refer to this data structure by $\DSS$, which keeps track of $\calC^F$ and $\calC^B_k$ for all $k \in [0, L]$ separately.

\subsubsection{Information Provided by These Data Structures}\label{sec:use-DS}

Using this data structure, we can gain information needed in different parts of the algorithm.

\medskip
\noindent
\textbf{Finding the Level and Passive Level of an Element.}
Given an element $e$, to see what is the foreground level and passive level of $e$, we can exhaustively search all the sets inside $\DSL$ to find the unique $j$ where $e$ belongs to $\DSL_{j}$ and find the unique $j'$ such that $e$ belongs to the subset inside $\DSL_{j}$ corresponding to elements of passive foreground level $j'$.
This can be done in $O(L^3 \cdot \log n) = \tilde{O}(1)$ time since there are a total of $O(L^3)$ sets in $\DSL$ and an $O(\log n)$ time search is enough to verify if $e$ belongs to the set.

Note that we can not simply maintain an integer for each element $e$ that stores the level of $e$ because the level of multiple elements can change suddenly at the termination of a thread.
So, we can not update all these integers one by one in a single time step because it violates having small worst-case update time.
This is the main reason that why we need to keep track of levels and passive levels in such a way with $\DSL$.

\medskip
\noindent
\textbf{Finding Alive Elements of Level $\leq k$.}
Given $k \in [0, L]$, we have access to the set $\alive^F_{\leq k}$ in $\tilde{O}(1)$ time as a collection of disjoint sets in $\DSA$.
This is particularly needed when activating a thread $T_k$.
Similarly, we have access to $\alive^F_{\leq k} \cap \frz^B_j$ for any $j > k$, which is needed for activating the thread $T_k$ when $T_j$ is the currently active thread.

\medskip
\noindent
\textbf{Finding the Dirtiness of Foreground.}
Given $k \in [0, L]$, we can find the dirtiness $|\pas^F_{\leq k}| / |\act^F_{\leq k}|$ of the foreground solution at level $k$ by considering the appropriate sets in $\DSL$.
Basically, we can do an exhaustive search over all the sets inside $\DSL_j$ for $j \in [0, k]$, and add up the sizes of appropriate sets.
For instance, in $\DSL_j$, we should iterate over all $L+2$ sets, and for each of them iterate over all subsets corresponding to passive levels.
If the corresponding passive level to the subset is $\leq k$, we should add up the size of the set to $|\pas^F_{\leq k}|$, and if the corresponding passive level is above $k$, we should add up the size of the set to $|\act^F_{\leq k}|$.
This takes only $O(k \cdot L^2) = \tilde{O}(1)$ time since there are this many subsets inside $\DSL_j$.

Similarly, we can find $|\pas^F_{\leq k} \cap \unfrz^B_j|$ and $|\act^F_{\leq k} \cap \unfrz^B_j|$ for the currently active thread $T_k$, by considering appropriate sets in $\DSL$.
More precisely, for each $i \in [0, k]$, we should consider the unique set (among $L+2$ sets in the decomposition of $U^F_{=i}$) that contains elements that are not frozen by any thread.
Then iterate over all subsets corresponding to different passive levels and add up the size of these sets appropriately.

\medskip
\noindent
\textbf{Coverage of Sets.}
We have explicit access to $\cov^F(s)$ for each $s \in \calC^F$ that contains the unfrozen elements that are covered by $s$.
Let us note that this coverage is not necessarily the set $\cov^F(s)$ that we used in the analysis of our algorithm.
We only keep track of the elements that are covered by $\calC^F$ but not frozen by any of the threads.
We use this set to find which sets in the foreground are redundant (all the elements in their coverage are actually being frozen by some thread) and need to be removed from the foreground solution.

\subsection{Time Spent on Activating Threads}\label{sec:activate-time}

\textbf{If Thread Pool Is Empty.}
According to the explanation in \Cref{sec:use-DS}, given an integer $k \in [0, L]$, we have access to $|\pas^F_{\leq k}|/|\act^F_{\leq k}|$ in $\tilde{O}(1)$ time using $\DSL$.
As a result, with a simple search over $k$, we can find the desired $k^\star$ (if it exists).

We have access to $\alive^F_{\leq k^\star}$ with $\DSA$ that is going to be $U^B_{k^\star}$.
Here, we do \textbf{not} scan all the elements of $\alive^F_{\leq k^\star}$ at once, because it would violate the small worst-case update time.
Instead, we scan them slowly and copy each scanned element to a brand new set to maintain $U^B_{k^\star}$.
More precisely, while we are scanning elements of $\alive^F_{\leq k^\star}$ during the \textbf{preprocessing} (performing critical operations), we copy each scanned element into the set $U^B_{k^\star}$.
So, for notational purposes in the algorithm, we can say that we still have access to the entire $U^B_{k^\star}$ at the beginning of $T_{k^\star}$.
But in the implementation, we construct $U^B_{k^\star}$ by copying elements from $\alive^F_{\leq k^\star}$, and while performing this copying operation, we also treat them as a scan in the preprocessing and perform its corresponding operation in the preprocessing (either freezing it or doing nothing).
Hence, at the end of preprocessing, we have access to $U^B_{k^\star}$ and the correct partitioning $\frz^B_k \dot{\cup} \unfrz^B_k$ that are stored in a new part of memory completely disjoint from the data structures $\DSA$ and $\DSL$ that are currently maintained.
The main reason for this implementation is to avoid the new hierarchical solution of $T_k$ interfere with the previous solution stored in $\DSA$ and $\DSL$.

\medskip
\noindent
\textbf{There Is an Active Thread.}
If $T_j$ is the unique active thread, it is trivial to check if $T_j$ is in its tail (we only need the size of $\unfrz^B_j$) in $\tilde{O}(1)$ time.
Now, according to the explanation in \Cref{sec:use-DS}, we have access to $|\pas^F_{\leq k}| / |\act^F_{\leq k}|$ and $|\pas^F_{\leq k} \cap \unfrz^B_{j}| / |\act^F_{\leq k} \cap \unfrz^B_{j}|$ in $\tilde{O}(1)$ time.
So, we can find the desired $k^\star$ quickly.

Then, similar to the previous case, instead of scanning all the elements of $\alive^F_{\leq k^\star} \cap \unfrz^B_{j}$ in a single step, we scan them during the preprocessing and copy the elements into new parts of memory to the set $U^B_{k^\star}$.
Moreover, just at the time of activating $T_{k^\star}$ (before scanning any elements), we have access to $|\unfrz^B_{k^\star}|$ in $\tilde{O}(1)$ time by considering the size of appropriate sets in the data structures $\DSA$ for maintaining $\alive^F_{\leq k^\star} \cap \unfrz^B_{j}$.
This helps us see if this thread $T_{k^\star}$ is in its tail just after activation, which means we should complete it in just one time unit.

\medskip
\noindent
\textbf{Other Objects.}
Initializing pointers $p_{k^\star}$ and $g_{k^\star}$ is trivial.
If the thread pool is empty $\supp^B_{k^\star} = \emptyset$ initially.
If it is not empty, then $\supp^B_{k^\star}$ contains all elements of foreground level at most $k^\star$ that are frozen by some upper-level thread.
We have access to this set via $\DSL$.
We do \textbf{not} copy these elements into a new set to maintain $\supp^B_{k^\star}$ explicitly.
We will explain how to handle and use this set $\supp^B_{k^\star}$ during the other phases of the thread $T_{k^\star}$.

\subsection{Time Spent on Preprocessing of Threads}\label{sec:preprocessing-time}

During the preprocessing, the elements of $U^B_k$ are being scanned (critical operations).
In our implementation, we are actually constructing the set $U^B_k$ during the preprocessing as well.
Recall that while activating the thread $T_k$, we can not instantly initialize $U^B_k$, and we need to scan the appropriate elements (either $\alive^F_{\leq k}$ or $\alive^F_{\leq k} \cap \unfrz^B_j$ for the current active thread $T_j$) and copy those elements to $U^B_k$.
Since during the preprocessing of $T_k$, data structure $\DSA$ can be updated due to activation and termination of lower-level threads, we need to be able to scan the appropriate elements regardless of how the data structure is updated.
The key point is that this is doable because of the update rule of the data structure and the use of a doubly linked list.
In \Cref{sec:scan-implement}, we provide the updates after scanning an element $e$, and in \Cref{sec:detail-scan}, we describe the details of how we should scan elements even if $\DSA$ is being updated.

\subsubsection{Scanning Elements}\label{sec:scan-implement}

For each element $e$ that is scanned, first, we copy $e$ into $U^B_k$.
Then, we find the foreground level of $e$ in $\tilde{O}(1)$ time as exaplained in \Cref{sec:use-DS}, and initialize its passive level $\pell^B_k(e) \gets \max\{\pell^F(e), k+1\}$.
This is needed to add $e$ to the appropriate set in $\DSL$ later when $e$ becomes frozen.
Finally, we check if $e$ is covered by the unique greedy set $s$ coming from an upper-level thread (recall \Cref{alg:preprocessing}).
If this set $s$ is coming from the upper-level thread $T_j$, then we can check if $e \in \cov^B_j(s)$ in $\tilde{O}(1)$ time since $\cov^B_j(s) = G_j(s)$ is explicitly maintained by the corresponding data structure $\DSG_j$.
So, there are the following two cases for the scanned element $e$;
\begin{itemize}
    \item 
If $e \in \cov^B_j(s)$, we must add $e$ into $\frz^B_k$.
We describe the implementation of freezing an element in \Cref{sec:frozen-implement}, which contains both freezing at the preprocessing and the rebuild phase.
According to the implementation of activating $T_k$, we do not maintain the set $\supp^B_k$ explicitly.
Here, although the algorithm adds $e$ to $\supp^B_k$, we do not do this operation since we do not have access to $\supp^B_k$ as an explicit set.
The reason that this is harmless is that the algorithm does not need to know the set $\supp^B_{k}$ and does not use it except at termination.
We will explain how to implement the termination of $T_k$ without having explicit access to $\supp^B_k$ (without adding the frozen elements during the preprocessing into $\supp^B_k$).

\item
If $e \notin \cov^B_j(s)$, we must add $e$ into $\unfrz^B_k$.
We do so by updating the data structure $\DSG_{k}$ as follows: for each set $s' \ni e$, 1) we update $G_k(s')$ by adding $e$ to this set, and 2) update the value $|s' \cap \unfrz^B_k|/c_{s'}$ associated with $s'$ in the data structure.
This can be done in $\tilde{O}(f)$ time since there are at most $f$ sets containing $e$.
\end{itemize}

\subsubsection{Order of Scanning Elements}\label{sec:detail-scan}
Recall that we either have $U^B_k = \alive^F_{\leq k}$ or $U^B_k = \alive^F_{\leq k} \cap \unfrz^B_j$ (for the active thread $T_j$) while activating $T_k$.
We refer to this set of elements as the \textit{appropriate} elements in this section.
The goal is to copy appropriate elements into $U^B_k$ during the preprocessing.
While we are scanning appropriate elements, some other lower-level threads might be activated and terminated, which can change the data structure $\DSA$.
For this reason, we need a proper way of scanning them to avoid rescanning elements and also avoid missing any appropriate element.

We scan appropriate elements from the highest foreground levels to the lowest foreground levels.
So, we iterate over $i=k$ down to $0$, and consider $\DSA_i$ to scan the appropriate elements stored in this data structure.
When we are scanning appropriate elements from $\DSA_i$, the following can happen to the data structure;
\begin{enumerate}
    \item $\DSA_i$ remains unchanged because all the lower-level threads $T_j$ that are activated and terminated while scanning these elements satisfy $j \leq i-2$.

    \item Some new elements are added to $\DSA_i$ because the thread $T_{i-1}$ is activated and terminated, which can introduce new elements of foreground level $i$.
    
    \item $\DSA_i$ is replaced by a brand new data structure because some thread $T_j$ for $j \in [i, k-1]$ is activated and terminated, which updates $\DSA$.
    Note that, in this case, since $T_j$ was constructing its buffer solution in a disjoint part of memory (see \Cref{sec:frozen-implement}), the new $\DSA_i$ and all lower $\DSA_r$ (for $r \in [0, i-1]$) are stored in a complete different part of memory.
\end{enumerate}
In the following, we explain how to proceed with scanning elements if any of these cases happen.

\medskip
\noindent
\textbf{Case 1 Happens.}
If the first case above happens, we have no trouble in scanning elements and copying them into $U^B_k$.
So, after we are done with appropriate elements of foreground level $i$, we continue by scanning appropriate elements in $\DSA_{j}$ for $j = i-1$ down to $0$.
Note that we consider the brand new updated data structures $\DSA_{j}$ while scanning them because they might have been updated after terminating some lower-level threads.

\medskip
\noindent
\textbf{Case 2 Happens.}
If the second case above happens, the elements that now have a new foreground level equal to $i$ are being attached to $\DSA_i$ (we will explain how this attachment happens in the implementation section for terminating a thread).
Since we are maintaining the sets inside $\DSA_i$ as doubly linked lists, it is obvious that we can just continue scanning the elements because the new elements are being attached at the end of corresponding doubly linked lists, which means that we are not rescanning an element and we are not missing any newly inserted element.
This is the main part of the implementation that we need to use linked lists.

After we finish scanning appropriate elements of $\DSA_i$, we continue by scanning appropriate elements of the rest of the data structures $\DSA_{j}$ for $j = i-1$ down to $0$.
Similar to Case 1, we will consider the brand new data structures $\DSA_j$.

\medskip
\noindent
\textbf{Case 3 Happens.}
If the third case happens, we know that all the data structures $\DSA_{j}$ for $j \in [0, i]$ are also replaced by brand new ones.
So, for the rest of scanning elements, we completely ignore the updated data structures and just \textbf{continue scanning elements from the old data structures} $\DSA_j$ for $j \in [0, i]$.
We can do this because 1) we only need to copy elements into $U^B_k$ regardless of what is their current foreground level, and 2) these old data structures are stored in a completely different part of the memory, and the rest of the algorithm does not update them (now the algorithm updates the new data structures if needed).

Since only lower-level threads $T_j$ for $j \in [0, k-1]$ can be activated and terminated while we are in the preprocessing of $T_k$, it is straightforward to see that the only destructive updates that can change $\alive^F_{\leq k}$ as a set are the deletions by the adversary.
So, we only need to consider updating these old data structures whenever the adversary removes an element $e$.
Since this can happen once per time step, it is simple to update these old data structures in just $\tilde{O}(1)$ time per step, although the algorithm does not use them anymore (apart from this scanning).
After the preprocessing, these old data structures will be completely forgotten by the algorithm.

Note that if case 3 happens for the first time while scanning $\DSA_i$, then we ignore distinguishing cases 1,2 and 3 \textbf{for the rest of scanning appropriate elements}.
Because the old data structures are \textbf{not} being updated by the algorithm itself (they are updated only by adversarial deletions).
This means that we can simply scan these old data structures without being worried about these data structures getting updated.

\medskip
\noindent
\textbf{Conclusion.}
The above implementation shows the following; although the data structure $\DSA$ is being updated during the preprocessing of $T_k$, that can completely change the doubly linked lists in $\DSA$, according to the above procedure of scanning appropriate elements, at the end of the preprocessing of $T_k$, the set $U^B_k$ is the correct set that we need as well as its partitioning into $\frz^B_k$ and $\unfrz^B_k$, exactly equal to the same sets that we get at the end of the preprocessing in the algorithm description in \Cref{sec:alg}.

\subsection{Time Spent on the Rebuild Phase of Threads}\label{sec:main-body-time}

During the rebuild phase of the thread $T_k$, we use the data structure $\DSG_{k}$ to find a greedy set in $\tilde{O}(1)$ time.
For the greedy set $s^\star$, we have access to $\cov^B_k(s^\star) \gets G_k(s^\star) = s^\star \cap \unfrz^B_k$ in  $\DSG_{k}$.
Moreover, we can easily update $g_k \gets \min \{ \lfloor \log_{1+\varepsilon}(|G_k(s^\star)|/c_{s^\star})\rfloor, g_k \}$ and $p_k \gets \min\{g_k, p_k\}$.
Now, we start freezing elements of $\cov^B_k(s^\star)$.
The details of the implementation for freezing an elements is provided in \Cref{sec:frozen-implement}.

\subsection{Time Spent on Freezing an Element}\label{sec:analysis-freeze-implement}

Assume an element $e$ is being frozen by thread $T_k$ (either in preprocessing or the rebuild phase) and receives a level $\ell^B_k(e)$ and passive level $\pell^B_k(e)$.
In the following, we explain how different data structures must be updated.

\medskip
\noindent
\textbf{Updating $\DSA$.}
Assume the foreground level of $e$ is $i$, which can be found in $\tilde{O}(1)$ time according to \Cref{sec:use-DS}.
Then, we must consider $\DSA_i$ and move $e$ from the set corresponding to elements that are not frozen by any thread to the set corresponding to elements that are frozen by $T_k$.
This can be done simply in $\tilde{O}(1)$ time.

\medskip
\noindent
\textbf{Updating $\DSL$.}
This is similar to updating $\DSA$ as described above.

\medskip
\noindent
\textbf{Updating $\DSG$.}
We only need to update $\DSG_k$.
For each set $s \in \calS$ that satisfies $e \in G_k(s)$, 1) we update the explicit set $G_k(s)$ maintained in $\DSG_k$ by removing $e$ from this set, and 2) we update the value $|s \cap \unfrz^B_k|/c_{s} = |G_k(s)|/c_s$ associated with $s$ in the data structure.
This can be done in $\tilde{O}(f)$ time since there are at most $f$ sets containing $e$.

\medskip
\noindent
\textbf{Updating $\DSF$.}
When $e$ becomes frozen by $T_k$, i.e., $\frz^B_k \gets \frz^B_k + e$, we must add $e$ to the appropriate sets inside the data structure $\DSF_k$ for maintaining $\frz^B_k$ by considering $\ell^B_k(e)$ and $\pell^B_k(e)$ (recall \Cref{sec:frozen-implement}).

\medskip
\noindent
\textbf{Updating $\DSS$.}
When $e$ is being frozen, we should check if there is a set $s \in \calC^F$ covering $e$ (must be unique if it exists) such that all the elements in $\cov^F(s)$ are either frozen by threads or dead.
If such $s$ exists, we must remove $s$ from the foreground solution.
First, we find $s$ in $\tilde{O}(f)$ time by considering all sets $s \ni e$ and using the data structure in \Cref{sec:solution-set}.
Then, we remove $e$ from the residual foreground coverage $R^F(s) := (\cov^F(s) \cap \alive^F) \setminus (\bigcup_i \frz^B_i)$ that is explicitly maintained by our implementation (this explicit set is only for the implementation to know if all elements of $\cov^F(s)$ are dead or frozen).
Now, we only need to check if this explicitly maintained set $R^F(s)$ becomes empty.
If that is the case, all the elements in the foreground coverage of $s$ are either frozen by some thread or are dead, so we can safely remove $s$ from the foreground solution $\calC^F$.
This only takes $\tilde{O}(1)$ time.

\subsection{Time Spent on Terminating Threads}\label{sec:terminate-time}

Recall the procedure of terminating a thread $T_k$ from \Cref{sec:termination} that has two main steps as follows.
\begin{enumerate}
    \item[] Step 1: increase the foreground level of supported elements to $k+1$. 
    \item[] Step 2: switch the greedy solution of $T_k$ corresponding to levels $\ell^B_k = i$ with the foreground elements of level $\leq k$.
\end{enumerate}
According to \Cref{remark:step1=step2}, we can treat the elements of $U^B_k \cap \supp^B_k$ by step 2 of the termination procedure instead of step 1.
Here, we explain how to update our data structure to perform such updates.
Basically, step 1 is done by simply merging some sets maintained by our data structures.
Step 2 is done by replacing the entire data structures associated with $U^F_{\leq k}$ with the new data structures maintained by $T_k$, and then merging sets corresponding to frozen elements by $T_k$ that have level $\ell^B = k+1$ with appropriate sets in the existing data structures for $U^F_{=k+1}$.
We explain the details in the following.

\medskip
\noindent
\textbf{How} $\supp^B_k - U^B_k$ \textbf{Is Stored.}
The elements $\supp^B_k - U^B_k$ are frozen by some upper-level threads and have a foreground level of at most $k$, as a result, this set is stored in both $\DSA$ and $\DSL$ as a union of at most $\tilde{O}(1)$ sets.
More precisely, the elements of $\supp^B_k - U^B_k$ that have a fixed foreground level $j$ and are frozen by a fixed thread $T_i$, are stored in one set in $\DSA_j$, as well as in $\DSL_j$.

\subsubsection{Updating $\DSA$}

\noindent
\textbf{Handling Elements of} $\supp^B_k -U^B_k$.
For each level $j \in [0, k]$, we do the following;
First, for all $i \in [0, L]$, we consider the linked list corresponding to elements in $\DSA_j$ that are frozen by $T_i$, remove this linked list from $\DSA_j$, and attach it to the end of the linked list in $\DSA_{k+1}$ that corresponds to the elements frozen by $T_i$.
This is equivalent to handling elements of $\supp^B_k -U^B_k$ that are frozen by $T_i$ in Step 1 above.

\medskip
\noindent
\textbf{Handling Elements of} $U^B_k -\supp^B_k$ \textbf{of Level} $\leq k$.
Then, we completely remove the data structure $\DSA_j$ and replace it with the corresponding part of the brand new data structure $\DSF_k$ (the part that is related to elements of level $\ell^B_k = j$).
This is equivalent to handling elements of $U^B_k - \supp^B_k$ that have level $\ell^B_k = j \leq k$ in Step 2 above.
Note that in the brand new data structure $\DSA_j$ after the replacement, the sets corresponding to elements frozen by any thread are completely empty, and all the elements are stored in the set corresponding to elements that are not frozen by any thread.
This is aligned with the algorithm description.
Let us also mention that during the preprocessing of $T_k$, we have copied the appropriate elements into new sets, which implies that the new data structures stored in $\DSF_k$ are in a different part of memory from the old data structure for maintaining $\DSA_{j}$.

\medskip
\noindent
\textbf{Handling New Elements of Level $k+1$.}
Next, for $j = k+1$, we consider the linked list in $\DSF_k$ corresponding to elements of level $\ell^B_{k} = k+1$ and attach this linked list to the data structure $\DSA_{k+1}$ (more precisely to the linked list corresponding to elements that are not frozen by any thread).
This is equivalent to handling all the elements of $\supp^B_k \cap U^B_k$ that receive level $\ell^B_k = k+1$ during the preprocessing and the elements in $U^B_k - \supp^B_k$ that receive level $\ell^B_k = k+1$ during the rebuild phase.

\subsubsection{Updating $\DSL$}

Updating $\DSL$ is pretty much similar to $\DSA$ as described in the previous section.
For each level $j \in [0, k]$, we do the following;
First, for all $i \in [0, L]$, we consider the set in $\DSL_j$ corresponding to elements that are frozen by $T_i$.
This set is further decomposed into $L+1$ subsets corresponding to each fixed passive level $\pell^F$.
Then, we need to merge these subsets into appropriate parts in $\DSL_{k+1}$.
For instance, we should delete the entire set in $\DSL_j$ corresponding to elements frozen by $T_i$ and having passive level $\ell^F = k+10$ and merge it with the set in $\DSL_{k+1}$ corresponding to elements that are frozen by $T_i$ and have passive level $\pell^F = k+10$.
This is equivalent to handling elements of $\supp^B_k - U^B_k$ in Step 1 of termination.

Similar to the previous case, we should delete the data structure $\DSL_j$ for $j \in [0, k]$ and completely replace it with the appropriate part of the brand new data structure $\DSF_k$.
This handles elements of $U^B_k - \supp^B_k$ that receive a level $\ell^B_k \leq k$.

Moreover, we should merge the sets in $\DSF_k$ corresponding to elements of level $\ell^B_k = k+1$ with the appropriate parts of the existing data structure $\DSL_{k+1}$.
This handles all the elements of $\supp^B_k \cap U^B_k$ that receive level $\ell^B_k = k+1$ during the preprocessing and the elements in $U^B_k - \supp^B_k$ that receive level $\ell^B_k = k+1$ during the rebuild phase.

\subsubsection{Running Time}

Since the total number of sets in all these data structures is bounded by $O(L^3) = \tilde{O}(1)$, the total time needed to merge appropriate sets only takes $\tilde{O}(1)$ worst-case time.
This is because the number of merge operations is bounded by $\tilde{O}(1)$, and each of them can be performed in $\tilde{O}(1)$ worst-case time by the maintained data structures.

\subsection{Time Spent on Adversarial Updates}\label{sec:adversary-update-time}

\subsubsection{Adversarial Insertions}
When the adversary inserts an element $e$, finding $s_e$ and $i_e$ can be done in $\tilde{O}(f)$ time by checking all the sets containing $e$.
Now, the algorithm lets $\pell^F(e) = \ell^F(e) \gets i_e$.
Before updating data structures, we need to see if $e$ is going to be frozen by a thread, or if it must become covered by the foreground.

According to \Cref{alg:insertion}, we iterate over the running threads to decide which one should cover $e$.
It is straightforward to check all the if conditions in \Cref{alg:insertion}.
Then, after entering the scope of a specific condition, we can easily update the data structures by adding $e$ to the appropriate sets.

If we need to add $s_e$ to $\calC^B_{k_j}$ with coverage $\cov^B_{k_j}(s_e) = \{e\}$, this update the data structure $\DSS$.
If we need to add $e$ to the frozen set $\frz^B_{k_j}$, we can simply do that and add $e$ to the appropriate sets in all data structures $\DSA$, $\DSL$, and $\DSF$ since we know the level $\ell^B_{k_j}$ and passive level $\pell^B_{k_j}$ of $e$.
If we need to add $e$ to the unfrozen set $\unfrz^B_{k_j}$, we should update $\DSG$ for all sets $s \ni e$, i.e., we should update $G_{k_j}(s) \gets G_{k_j}(s) + \{e\}$ ad well as its key $|G_{k_j}(e)|/c_{s}$.
At the end, if $e$ is not frozen by any thread, we need to cover it by the foreground.
So, we add $s_e$ to $\calC^F$ with coverage $\cov^F(s_e) = \{e\}$ and update $\DSS$.

Moreover, we now know which part of $\DSA$ and $\DSL$ the element $e$ belongs to at the end of this process.
If $e$ is frozen by some thread $T_{k_j}$, then we need to add $e$ to the appropriate part of $\DSA$ and $\DSL$ that corresponds to elements frozen by $T_{k_j}$.
If $e$ is not frozen by any thread, we need to add $e$ to the part of $\DSA$ and $\DSL$ corresponding to elements that are not frozen by any thread.

\subsubsection{Adversarial Deletions}
When the adversary deletes an element $e$, first we find the foreground level and passive level of $e$ in $\tilde{O}(1)$ time as described in \Cref{sec:use-DS}.
Then, we need to reduce its foreground passive level to $\ell^F(e)$ and perform necessary updates for threads.
Recall the procedure of deleting $e$ as described in \Cref{alg:deletion}.

\medskip
\noindent
\textbf{Updating Threads.}
We can simply iterate over all $s \ni e$ and check the data structure $\DSS$ to see whether $s$ belongs to the solution $\calC^B_{k_j}$ maintained by a running thread $T_{k_j}$ and then check if $e \in \cov^B_{k_j}(s)$.
This takes $\tilde{O}(f)$ time using $\DSS$ since there are only $f$ potential sets $s$ covering $e$.
If such a thread $T_{k_j}$ exists, we need to freeze $e$ by $T_{k_j}$ if it is not already frozen by $T_{k_j}$.
This means that we should add $e$ to appropriate sets inside different data structures.
In particular, we should update $\DSF_{k_j}$ by removing $e$ from the appropriate linked list containing $e$ and sets maintained by this data structure, and then reinsert $e$ into the set corresponding to elements of level $\ell^B_{k_j}(s)$ and new passive level $\pell^B_{k_j}(e) \gets \ell^B_{k_j}(s)$.
We should also update $\DSF_{k_i}$ for other running threads $T_{k_i}$ by removing $e$ from the data structures maintained for $U^B_{k_i}$.

\medskip
\noindent
\textbf{Updating $\DSA$ and $\DSL$.}
We simply remove $e$ from $\DSA$ since it is dead now.
We remove $e$ from the set containing $e$ in $\DSL$ and reinsert it into the appropriate set corresponding to elements of passive level equal to the new $\pell^F(e) \gets \ell^F(e)$.
Note that after deleting $e$, the thread freezing $e$ might change to $T_{k_j}$ above, which means that we now need to add $e$ to the appropriate parts of $\DSA$ and $\DSL$ that correspond to the elements frozen by $T_{k_j}$.
These updates are associated with the fact that the set $\supp^B_{k_i} - U^B_{k_i}$ is maintained as a union of disjoint sets corresponding to different levels, passive levels, and the threads freezing them, that we need to perform the termination of threads.

\medskip
\noindent
\textbf{Updating $\DSS$.}
We check if there is a set $s$ in the foreground solution $\calC^F$ that contains $e$ in its residual coverage $R^F(s)$ maintained by $\DSS$.
If that is the case, we remove it from this residual coverage, which updates $\DSS$.
Then, if $R^F(s)$ becomes empty, we should remove $s$ from $\calC^F$.
Finally, if the thread $T_{k_j}$ covering $e$ exists, we should also update $\DSS$ by removing $e$ from $R^B_{k_j}(s)$ and then remove $s \in \calC^B_{k_j}$ if $R^B_{k_j}(s)$ becomes empty.

\medskip
\noindent
\textbf{Updating $\DSG$.}
If $e \in \unfrz^B_k$ for some running thread $T_k$, we need to update $\DSG_{k}$ since the greedy sets do not need to cover $e$ anymore.
So, we should remove $e$ from $G_k(s)$ for all $\leq f$ potential sets $s \ni e$, as well as their corresponding key $|G_k(s)|/c_s$.
This can be done in $\tilde{O}(f)$ time by considering all sets containing $e$.

\subsection{Final Worst-Case Update Time}\label{sec:worst-case-update-time}

According to the implementation provided in this section, we have the following;
\begin{itemize}
    \item The algorithm needs $\tilde{O}(1)$ time to activate/terminate a thread.

    \item The algorithm needs $\tilde{O}(f)$ time to handle a direct adversarial insertion/deletion.

    \item The algorithm needs $\tilde{O}(f)$ time to perform each critical operation.
\end{itemize}
All of these specified times include the worst-case time needed to update all the data structures maintained by the algorithm.
The algorithm performs at most $\sigma + O(L)$ time units between any two consecutive adversarial updates according to \Cref{alg:update}.
Each time unit contains at most $L$ activations of different threads, at most $20/\varepsilon$ critical operations, and at most $1$ termination of a thread.
As a result, the total worst-case time needed for each time unit is bounded by $\tilde{O}(L + f) = \tilde{O}(f)$.
Finally, over the maximum number of $\sigma + O(L) = O(L^2/\varepsilon) = \tilde{O}(1)$ time units per time step, we conclude that the worst-case update time of our algorithm is bounded by $\tilde{O}(f)$, proving \Cref{lem:worst-case-update-time}.

\newpage

\subsection{AI Use}

AI was used for verifying the correctness of proofs and for minor copy-editing. AI was not used for obtaining any result. The authors are responsible for all contents of the paper.

\bibliographystyle{alpha}
\bibliography{references}

@article{UnionFindDS,
author = {Alstrup, Stephen and Thorup, Mikkel and G{\o}rtz, Inge Li and Rauhe, Theis and Zwick, Uri},
title = {Union-Find with Constant Time Deletions},
year = {2014},
issue_date = {October 2014},
publisher = {Association for Computing Machinery},
address = {New York, NY, USA},
volume = {11},
number = {1},
issn = {1549-6325},
url = {https://doi.org/10.1145/2636922},
doi = {10.1145/2636922},
journal = {ACM Trans. Algorithms},
month = aug,
articleno = {6},
numpages = {28}
}

@article{SolomonU25,
  author       = {Shay Solomon and
                  Amitai Uzrad},
  title        = {Dynamic Set Cover with Worst-Case Recourse},
  journal      = {CoRR},
  volume       = {abs/2511.07354},
  year         = {2025},
  url          = {https://doi.org/10.48550/arXiv.2511.07354},
  doi          = {10.48550/ARXIV.2511.07354},
  eprinttype   = {arXiv},
  eprint       = {2511.07354},
  bibsource    = {dblp computer science bibliography, https://dblp.org}
}

@inproceedings{BhattacharyaCP26,
  author       = {Sayan Bhattacharya and
                  Ruoxu Cen and
                  Debmalya Panigrahi},
  editor       = {Aditya Bhaskara and
                  Artur Czumaj},
  title        = {Fully Dynamic Set Cover: Worst-Case Recourse and Update Time},
  booktitle    = {Proceedings of the 58th Annual {ACM} Symposium on Theory of Computing,
                  {STOC} 2026, Salt Lake City, UT, USA, June 22-26, 2026},
  pages        = {910--921},
  publisher    = {{ACM}},
  year         = {2026},
  url          = {https://doi.org/10.1145/3798129.3800805},
  doi          = {10.1145/3798129.3800805},
  bibsource    = {dblp computer science bibliography, https://dblp.org}
}

@inproceedings{AssadiS21,
  author       = {Sepehr Assadi and
                  Shay Solomon},
  title        = {Fully Dynamic Set Cover via Hypergraph Maximal Matching: An Optimal
                  Approximation Through a Local Approach},
  booktitle    = {29th Annual European Symposium on Algorithms (ESA)},
  series       = {LIPIcs},
  volume       = {204},
  pages        = {8:1--8:18},
  publisher    = {Schloss Dagstuhl - Leibniz-Zentrum f{\"{u}}r Informatik},
  year         = {2021},
}

@inproceedings{AbboudAGPS19,
  author       = {Amir Abboud and
                  Raghavendra Addanki and
                  Fabrizio Grandoni and
                  Debmalya Panigrahi and
                  Barna Saha},
  title        = {Dynamic set cover: improved algorithms and lower bounds},
  booktitle    = {Proceedings of the 51st Annual {ACM} {SIGACT} Symposium on Theory
                  of Computing (STOC)},
  pages        = {114--125},
  publisher    = {{ACM}},
  year         = {2019},
}

@inproceedings{BukovSZ25,
  author       = {Anton Bukov and
                  Shay Solomon and
                  Tianyi Zhang},
  editor       = {Yossi Azar and
                  Debmalya Panigrahi},
  title        = {Nearly Optimal Dynamic Set Cover: Breaking the Quadratic-in-\emph{f}
                  Time Barrier},
  booktitle    = {Proceedings of the 2025 Annual {ACM-SIAM} Symposium on Discrete Algorithms (SODA)},
  pages        = {824--863},
  publisher    = {{SIAM}},
  year         = {2025},
}

@inproceedings{BhattacharyaHNW21,
  author       = {Sayan Bhattacharya and
                  Monika Henzinger and
                  Danupon Nanongkai and
                  Xiaowei Wu},
  editor       = {D{\'{a}}niel Marx},
  title        = {Dynamic Set Cover: Improved Amortized and Worst-Case Update Time},
  booktitle    = {Proceedings of the 2021 {ACM-SIAM} Symposium on Discrete Algorithms (SODA)},
  pages        = {2537--2549},
  publisher    = {{SIAM}},
  year         = {2021},
}

@inproceedings{BhattacharyaHN19,
  author       = {Sayan Bhattacharya and
                  Monika Henzinger and
                  Danupon Nanongkai},
  editor       = {David Zuckerman},
  title        = {A New Deterministic Algorithm for Dynamic Set Cover},
  booktitle    = {60th {IEEE} Annual Symposium on Foundations of Computer Science (FOCS)},
  pages        = {406--423},
  publisher    = {{IEEE} Computer Society},
  year         = {2019},
}

@inproceedings{BhattacharyaCH17,
  author       = {Sayan Bhattacharya and
                  Deeparnab Chakrabarty and
                  Monika Henzinger},
  editor       = {Friedrich Eisenbrand and
                  Jochen K{\"{o}}nemann},
  title        = {Deterministic Fully Dynamic Approximate Vertex Cover and Fractional
                  Matching in {O(1)} Amortized Update Time},
  booktitle    = {Integer Programming and Combinatorial Optimization - 19th International
                  Conference (IPCO)},
  series       = {Lecture Notes in Computer Science},
  volume       = {10328},
  pages        = {86--98},
  year = {2017},
}

@inproceedings{BhattacharyaHI15,
  author       = {Sayan Bhattacharya and
                  Monika Henzinger and
                  Giuseppe F. Italiano},
  title        = {Design of Dynamic Algorithms via Primal-Dual Method},
  booktitle    = {Automata, Languages, and Programming - 42nd International Colloquium,
                  {ICALP} 2015, Kyoto, Japan, July 6-10, 2015, Proceedings, Part {I}},
  series       = {Lecture Notes in Computer Science},
  volume       = {9134},
  pages        = {206--218},
    year        = {2015}
}

@inproceedings{GuptaKKP17,
  author       = {Anupam Gupta and
                  Ravishankar Krishnaswamy and
                  Amit Kumar and
                  Debmalya Panigrahi},
  editor       = {Hamed Hatami and
                  Pierre McKenzie and
                  Valerie King},
  title        = {Online and dynamic algorithms for set cover},
  booktitle    = {Proceedings of the 49th Annual {ACM} {SIGACT} Symposium on Theory
                  of Computing, {STOC} 2017, Montreal, QC, Canada, June 19-23, 2017},
  pages        = {537--550},
  year = {2017}
}

@inproceedings{SolomonU23,
  author       = {Shay Solomon and
                  Amitai Uzrad},
  editor       = {Barna Saha and
                  Rocco A. Servedio},
  title        = {Dynamic ((1+{\(\epsilon\)}) ln n)-Approximation Algorithms for Minimum
                  Set Cover and Dominating Set},
  booktitle    = {Proceedings of the 55th Annual {ACM} Symposium on Theory of Computing,
                  {STOC} 2023, Orlando, FL, USA, June 20-23, 2023},
  pages        = {1187--1200},
  publisher    = {{ACM}},
  year         = {2023},
}

@inproceedings{SolomonUZ24,
  author       = {Shay Solomon and
                  Amitai Uzrad and
                  Tianyi Zhang},
  title        = {A Lossless Deamortization for Dynamic Greedy Set Cover},
  booktitle    = {65th {IEEE} Annual Symposium on Foundations of Computer Science, {FOCS}
                  2024, Chicago, IL, USA, October 27-30, 2024},
  pages        = {264--290},
  publisher    = {{IEEE}},
  year         = {2024},
}

\setcounter{savedsection}{\value{section}}
\begingroup
  \setcounter{section}{\value{savedappendix}}
  \renewcommand{\thesection}{\Alph{section}}
  \ifdefined\theHsection
    \renewcommand{\theHsection}{appendix.\Alph{section}}
  \fi

\section{Proof of \Cref{lem:inv->approx}}\label{sec:proof-inv->approx}

The proof of \Cref{lem:inv->approx} is based on a simple dual fitting argument.
We define the set of active and passive elements (without referring to any level $k \in [0, L]$) by $\act := \{e \in U \mid \ell(e) < \pell(e) \}$ and $\pas := \{e \in U \mid \ell(e) = \pell(e)\}$ respectively.
For each variable $e \in U$ whose level $\ell(e)$ is $k$,
if $e$ belong to $\act_{= k}$, we define the dual variable $x(e) := (1+\varepsilon)^{-k}$;
otherwise (we must have $e \in \pas_{\leq k}$), we define $x(e) = 0$.
We also define an extended dual variable $\widetilde{x}(e) = (1+\eps)^{-\ell(e)}$ (for both active and passive elements).

We start by bounding the sum of dual variables for each set in the solution.
For any set $s \in \calS$ and level $k \in [0, L]$, we have
    \begin{align*}
        \sum_{e \in U_{=k} \cap s} x(e) &\leq \sum_{e \in (\act_{=k}) \cap s} x(e) \leq (1+\varepsilon)^{-k} \cdot |(\act_{=k}) \cap s|.
    \end{align*}
    The first inequality follows since $U_{=k}$ is partitioned into $ \act_{=k} \cup \pas_{=k}$ and we defined dual values $x(e) = 0$ for $e \in \pas_{=k}$.
    The second inequality follows from our definition of dual values.

Using $ |(\act_{=k}) \cap s| \le (1+\eps)^{k+1}\cdot c_s$ form property \ref{prop2} of \Cref{inv:level} and the trivial bound $|(\act_{=k}) \cap s| \le n$, we have that
    \begin{equation*}
    \sum_{e \in (U_{=k}) \cap s} x(e) \leq \min\{(1+\varepsilon) \cdot c_s,  n\cdot (1+\eps)^{-k}\}.
    \end{equation*}
In particular, when $k < \log_{1+\eps}\frac{1}{c_s} - 1$, we have $|(\act_{=k}) \cap s| \le (1+\eps)^{k+1}\cdot c_s < 1$ and the bound becomes 0.
Therefore, for every set $s \in \calS$,
\begin{align*}
    \sum_{e \in U \cap s} x(e) &= \sum_{k=0}^L \ \sum_{e \in (U_{=k}) \cap s} x(e) 
    \leq \sum_{\log_{1+\eps}\frac{1}{c_s} - 1 \le k < \log_{1+\eps}\frac{n}{c_s}} (1+\varepsilon) \cdot c_s
    + \sum_{\log_{1+\eps}\frac{n}{c_s} \le k \le L}n\cdot (1+\eps)^{-k}\\
    &\le (2+\log_{1+\eps} n)(1+\eps)\cdot c_s  + n\cdot \frac{(1+\eps)^{-\lceil\log_{1+\eps}\frac{n}{c_s}\rceil}}{1-(1+\eps)^{-1}} 
    \le O(\log n)\cdot c_s
\end{align*}
Hence, the variables $x'(e) := x(e)/O(\log n)$ form a feasible packing for the dual LP of the set cover instance $(U, \calS)$.
This is also true for the set cover instance $(\alive, \calS)$ where $\alive \subseteq U$ is the set of alive elements in $U$.
As a result, 
\begin{equation}\label{eq:primal-dual-foreground}
    \sum_{e \in \alive} x(e) \leq O(\log n) \cdot \OPT(\alive,\calS),
\end{equation}
where $\OPT(\alive,\calS)$ denotes the optimum cost of the minimum set cover on the instance $(\alive, \calS)$.

\begin{claim}\label{claim:dual-fitting-tidy}
    We have 
    $\sum_{e \in U} \widetilde{x}(e) \leq (1+\delta) \cdot \sum_{e \in \act} x(e)$.
\end{claim}

\begin{proof}
    Recall that $\widetilde{x}(e)=x(e)=(1+\eps)^{-\ell(e)}$ for active elements, while for passive elements $\widetilde{x}(e)\ge x(e) = 0$. So, it suffices to show that $\sum_{e\in\pas}\widetilde{x}(e) \le \delta\cdot \sum_{e\in \act} x(e)$.
    We first take the sums by levels.
    \begin{align*}
        \sum_{e\in \pas} \widetilde{x}(e)
        &= \sum_{k=0}^L \sum_{e\in \pas_{=k}} \widetilde{x}(e)
        = \sum_{k=0}^L (1+\eps)^{-k}\cdot |\pas_{=k}|\\
        \sum_{e\in \act} x(e)
        &= \sum_{k=0}^L \sum_{e\in \act_{=k}} x(e)
        = \sum_{k=0}^L (1+\eps)^{-k}\cdot |\act_{=k}|
    \end{align*}
    To apply the tidy property, we use prefix sums to convert $|\pas_{=k}|$ and $|\act_{=k}|$ to $|\pas_{\le k}|$ and $|\act_{\le k}|$. Let $\alpha_j = (1+\eps)^{-j}-(1+\eps)^{-(j+1)}$ for $j\in[0, L-1]$, and $\alpha_j=(1+\eps)^{-L}$ for $j=L$, so that all coefficients $\alpha_j$ are positive and $(1+\eps)^{-k} = \sum_{j=k}^L \alpha_j$.
    Then,
    \begin{align*}
    \sum_{e\in \pas} \widetilde{x}(e) 
    &= \sum_{k=0}^L  \sum_{j=k}^L \alpha_j\cdot |\pas_{=k}|
    = \sum_{j=0}^L \alpha_j\sum_{k=0}^j |\pas_{=k}|
    \leq \sum_{j=0}^L \alpha_j\cdot |\pas_{\le j}|
    \leq \sum_{j=0}^L \delta\alpha_j\cdot |\act_{\le j}|,\\
    \sum_{e\in \act} x(e)
    &= \sum_{k=0}^L  \sum_{j=k}^L \alpha_j\cdot |\act_{=k}|
    = \sum_{j=0}^L \alpha_j\sum_{k=0}^j |\act_{=k}|
    \geq \sum_{j=0}^L \alpha_j\cdot |\act_{\le j}|.
    \end{align*}
    The desired property follows by comparing the above two inequalities.
\end{proof}

\noindent
Finally, we have
\begin{align*}
    \sum_{s \in \calC} c_s 
    &= \sum_{s \in \calC} |\cov(s)| \cdot \frac{c_s}{|\cov(s)|}
    \leq \sum_{s \in \calC} |\cov(s)| \cdot (1+\varepsilon)^{-\ell(s) + 1}
    \leq \sum_{s \in \calC} \sum_{e \in \cov(s)} (1+\varepsilon) \cdot \widetilde{x}(e) \\
    &\leq (1+\varepsilon) \cdot \sum_{e \in U} \widetilde{x}(e)
    \leq (1+\delta)(1+\varepsilon) \cdot \sum_{e \in \alive} x(e)
    \leq O(\log n) \cdot \OPT(\alive,\calS).
\end{align*}
The first inequality follows from the coverage size invariant $\ell(s) \le \lfloor \log_{1+\varepsilon} (|\cov(s)|/c_s) \rfloor$.
The second inequality follows from the definition of $\widetilde{x}(e) = (1+\varepsilon)^{-\ell(e)}$ and $\ell(e) = \ell(s)$ for $e \in \cov(s)$.
The third inequality follows from the fact that the coverage of the sets $s \in \calC$ are disjoint and dual variables $x(e)$ are nonnegative for all $e \in U$ outside the coverages.
The fourth inequality follows from \Cref{claim:dual-fitting-tidy} and the fact that $\act \subseteq \alive$ (by Property \ref{prop1} of \Cref{inv:level}).
The fifth inequality follows from \Cref{eq:primal-dual-foreground}.
This shows that the cost of the sets in $\calC$ is an $O(\log n)$-approximation of the optimal cost on the instance $(\alive, \calS)$.

  \setcounter{savedappendix}{\value{section}}
\endgroup
\setcounter{section}{\value{savedsection}}

\end{document}